\pdfoutput=1
\documentclass{aa}

\usepackage{txfonts}
\usepackage{graphicx}
\usepackage{xcolor}
\usepackage{orcidlink}
\usepackage{hyperref}
\hypersetup{hidelinks}

\newcommand{\gdr}{\textit{Gaia}~DR4}
\newcommand{\gaia}{\textit{Gaia}}
\newcommand{\mas}{\ensuremath{\,\mathrm{mas}}}
\newcommand{\masyr}{\ensuremath{\,\mathrm{mas\,yr^{-1}}}}
\newcommand{\dra}{\Delta\alpha^{*}}
\newcommand{\dde}{\Delta\delta}

\begin{document}

\title{It takes two to broaden: Close pairs and false planets in \gdr{} epoch images}
\subtitle{Relative astrometry and flux ratios below 250\mas}
\titlerunning{Close pairs and false planets in \gdr{} epoch images}

\author{Thomas Marquart\inst{1}\,\orcidlink{0000-0002-2244-9920}}
\authorrunning{T.\ Marquart}

\institute{Department of Physics and Astronomy, Uppsala University,
  Box 524, SE-751\,20 Uppsala, Sweden \\
  \email{thomas.marquart@astro.uu.se}}

\date{Received ...; accepted ...}

\abstract{
An unresolved binary looks broader when \gaia{} scans along the line joining the two stars than when it scans
across it. The epoch images in \gaia{} Data Release 4 (DR4) let us measure this broadening directly.
DR4 resolves few binaries closer than 0.15\arcsec{}, and photocentre motion alone gives neither separation nor flux ratio.
At a few hundred parsecs this leaves a gap across the peak of the separation distribution of solar-type binaries.
Since DR4 does not include the line spread function (LSF), we derive one from single stars, allowing for changes with charge and time.
We fit all images of each source together to measure the separation, position angle, flux ratio and relative motion of the pair.
Among 353\,837 targets brighter than $G=13$ whose astrometry and image shape suggest a companion,
we detect 208\,524 pairs at 40--250 milliarcseconds (mas) and a further 14\,792 at smaller separations.
Tests on stars with small astrometric orbits suggest a false-discovery rate below 1\,\% in the main sample
and about 4\,\% below 40\mas. Median position differences are 3.5\mas{} for 468 speckle measurements,
2.1\mas{} for 13 of 14 visual orbits and 0.5\mas{} for 71 pairs resolved by DR4.
A random control sample shows that the selection keeps 72\,\% of the pairs we can detect at 40--200\mas,
but misses many nearly equal pairs and most of those at 200--250\mas.
We extend the method to fainter stars to test DR4 planet candidates. Where the expected orbit is wide enough,
about 59\,\% of candidates around red stars are stellar binaries, compared with 2.4\,\% around brighter, bluer stars.
Combining the images with DR4 astrometric orbits gives well-determined relative orbits and total masses for 355 pairs.
We release the catalogue, LSF, fits, epoch images and code to reproduce our results.}


\maketitle
\nolinenumbers

\section{Introduction}
\label{sec:intro}

At 200\,pc a binary with a projected separation of 20\,au subtends 0.10\arcsec.
The separation distribution for solar-type binaries is broad, roughly log-normal, and peaks at a few tens
of au \citep{DuquennoyMayor1991,Raghavan2010,MoeDiStefano2017}. Several properties of binaries change
across this peak. Pairs of nearly equal mass (``twins'') are most common at short periods
\citep{MoeDiStefano2017}, though some persist beyond 1000\,au \citep{ElBadry2019}. Close binaries are
much more frequent at low metallicity \citep{Moe2019}. This anticorrelation weakens around
100--250\,au \citep{ElBadryRix2019}. At $10^3$--$10^4$\,au the binary fraction peaks near solar
metallicity \citep{Hwang2021}. These trends are read as the signatures of two formation channels,
disc fragmentation with migration at small separations and core fragmentation at large ones
\citep{TokovininMoe2020,Offner2023}.

\gaia{} has transformed the statistics on either side of this range \citep{ElBadry2024}. On the wide
side, the catalogue of more than a million pairs drawn from Early Data Release 3
\citep{ElBadry2021} becomes incomplete below 1.5--2\arcsec{} \citep{Fabricius2021}.
Data Release 4 (DR4) is much more complete at small separations \citep{Fabricius2026,Hernandez2026}.
In the main catalogue \citet{Ziegler2026} recover half of the companions seen in high-resolution
imaging at 0.18\arcsec{} for nearly equal stars and at 0.27\arcsec{} for a contrast of 3\,mag.
Below 0.15\arcsec{} they recover only 12 of 983 pairs in the two SOAR speckle samples.
The separate \texttt{nss\_resolved\_pair} table lists 22.8 million physical pairs
\citep{Dsilva2026}.\footnote{\citet{Dsilva2026} quote a lower limit of 120\mas.
The smallest separation we find in this table is 160\mas.} On the close side, the
non-single-star (NSS) solutions give orbits for periods of a few years and accelerations for longer
ones \citep{Arenou2026}. Many more companions reveal themselves through a poor single-star
astrometric fit, measured by a large renormalised unit weight error (RUWE), or through a
discrepancy between short- and long-term proper motions \citep{Belokurov2020,Stassun2021,Kervella2019}.

These signals trace the photocentre. They give
neither the angular separation $\rho$ nor the flux ratio $f$ of the fainter star to the brighter one.
We label the brighter star 1 and the fainter star 2, so the magnitude difference in the
\gaia{} $G$ band is $\Delta G=G_2-G_1$. For two identical stars the photocentre coincides
with the centre of mass and shows no orbital motion. At 100--500\,pc even the 50\,\% recovery
limit for equal stars corresponds to 18--90\,au, right across the peak of the distribution. Here the census
rests on speckle interferometry and adaptive optics \citep[e.g.][]{Tokovinin2014a,Tokovinin2014b},
compiled in the Washington Double Star Catalog (WDS, \citealt{Mason2001}) and the Sixth Catalog of
Orbits of Visual Binary Stars (ORB6, \citealt{ORB6,Hartkopf2001}). These compilations are heterogeneous,
with selection functions that are hard to model.

Nearly equal binaries can masquerade as planets because their photocentre hardly moves
\citep{MarcussenAlbrecht2023,Stefansson2025}. For 17 candidates from the DR3 blind search,
the astrometric solution allowed a companion lighter than 13 Jupiter masses. Spectroscopy identified 13 of them as
stellar binaries \citep{Kalinowski2026}.

DR4 lists more than 8000 astrometric candidates for planets and brown dwarfs \citep{Sozzetti2026}.
Several selection criteria use the colour--magnitude diagram to screen out twins. An equal pair
lies 0.75\,mag above a single star of the same colour. Many red dwarf pairs escape these cuts. \citet{Petigura2026} found
double lines in 16 of 24 M1.5--M4 dwarfs and in none of 32 F8--G9 stars. Of the 15 M dwarfs in their
sample that appear in the DR4 exoplanet catalogue, 11 were double-lined.

\begin{figure*}
  \centering
  \includegraphics[width=\textwidth]{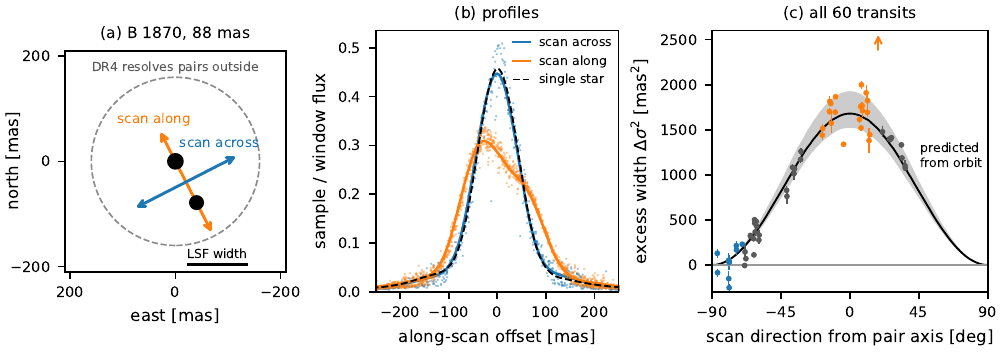}
  \caption{The signature of an unresolved pair. The visual binary B~1870 (DR4 5947703426287548288, $G=8.3$) has a projected separation of about
  21\,au at 240\,pc. (a) Position of the two stars from the ORB6 orbit, with scans along the pair (orange) and across it
  (blue). The dashed circle marks 160\mas, the smallest separation we find in the DR4 NSS
  resolved-pair table. (b) Along-scan profiles from scans within
  $20\degr$ of these two directions. Dots are the samples of all windows, with offsets counted towards the fainter star.
  Solid lines show our pair fit and the dashed line a single star. (c) Second moment of the profile minus that of
  the best-fitting single star, for each transit. The curve is the prediction for the ORB6 orbit and $V$ magnitudes, with
  no parameter adjusted to these data. The grey band covers the change of the separation from 84 to 94\mas{} during the
  observations. The arrow marks a transit at 4130\,mas$^2$, the only one taken with the longer exposures of gates 9 and
  10. These CCD gates set the exposure time. The transit is saturated (Sect.~\ref{sec:epochimages}),
  and we leave it out of (b).}
  \label{fig:concept}
\end{figure*}

The images can help in both cases, because they contain what the photocentre does not. The line spread function (LSF), the profile of a point
source along the scan direction, has a full width at half maximum of about 110\mas.
Each source crosses the focal plane tens to over a hundred times at different scan angles.
During each crossing (transit), successive CCDs record small images (windows) around the source.
For a pair at 0.1\arcsec{} the projected separation changes with the scan direction from zero to
almost the full width of the LSF, and the image broadens accordingly. Figure~\ref{fig:concept} shows the
effect for the visual binary B~1870. DR4 lists a single source. In none of its 60 transits does
\gaia{} report a second peak. Yet the width of the image follows the variation we predict from the
visual orbit and the component magnitudes without fitting a single parameter to the \gaia{} observations.

Hipparcos already decomposed its modulated detector signal
into the components of pairs from 0.1\arcsec{} on \citep{Lindegren1997}.
In \gaia{} the goodness of fit of the image parameter determination (IPD) varies with scan angle
for close pairs \citep{Lindegren2021}. The published IPD statistics flag such sources, and the
astrometric NSS processing rejects many of them \citep{Arenou2026}. The epoch photometry also
varies with scan angle. \citet{Holl2023} fitted this signal for individual sources in Data Release 3 (DR3) and
recovered the separation and position angle of a partially resolved pair at 246\mas.

\gdr{} is the first release to publish the epoch images, the window samples of every CCD transit in the
astrometric field (AF) \citep{GaiaBrown2026}. Close double stars are named as one of their main
applications \citep{Hernandez2026}. The obstacle is the LSF. A broadening of this size can be measured
only if the profile is known to a fraction of a per cent. The LSF calibrated by the \gaia{} Data
Processing and Analysis Consortium (DPAC, \citealt{Rowell2026}) is due for publication with DR5, not
before the end of 2030 \citep{GaiaBrown2026}.

Simulations before launch already showed that a global fit to the pixel counts could resolve
close pairs \citep{Soderhjelm2004}. For bright stars the predicted separation limit depended
strongly on the calibration of the profile.\footnote{S.~S\"oderhjelm, \emph{Simulation results
for GAIA double stars}, \href{https://wwwhip.obspm.fr/heritage/gaia/dms/texts/DMS-SS-01.ps}{I}
(2002) and \href{https://wwwhip.obspm.fr/heritage/gaia/dms/texts/DMS04.ps}{IV} (2003), Sect.~5 of the latter.}
\citet{Arenou2005} proposed searching over companion position for stars with a poor single-star
fit.\footnote{See also \href{https://wwwhip.obspm.fr/heritage/gaia/dms/texts/DMS-FASS-04.pdf}{Arenou \& S\"oderhjelm (2004)}, work package 2200.}
More recently, \citet{Shahaf2026} fitted all windows of a simulated field together and measured
the separation of a moving companion at 75\mas{} to 0.1\mas{} with a known LSF.

In DR4 the source environment analysis pipeline (SEAPipe) first searches a reconstructed image
for companions. It then fits the fluxes, positions, proper motions and parallaxes of the sources
jointly to the window samples \citep{Harrison2023,Harrison2026sea}. The initial search loses
sensitivity close to the primary. Even when it finds no companion, the stacked residuals of the
single-star fit can reveal a binary. \citet{Harrison2026} used WDS pairs at 0.03--0.3\arcsec{}
to train a classifier on such images and suggested fitting orbital motion to the individual transits.

\begin{figure*}
  \centering
  \includegraphics[width=\textwidth]{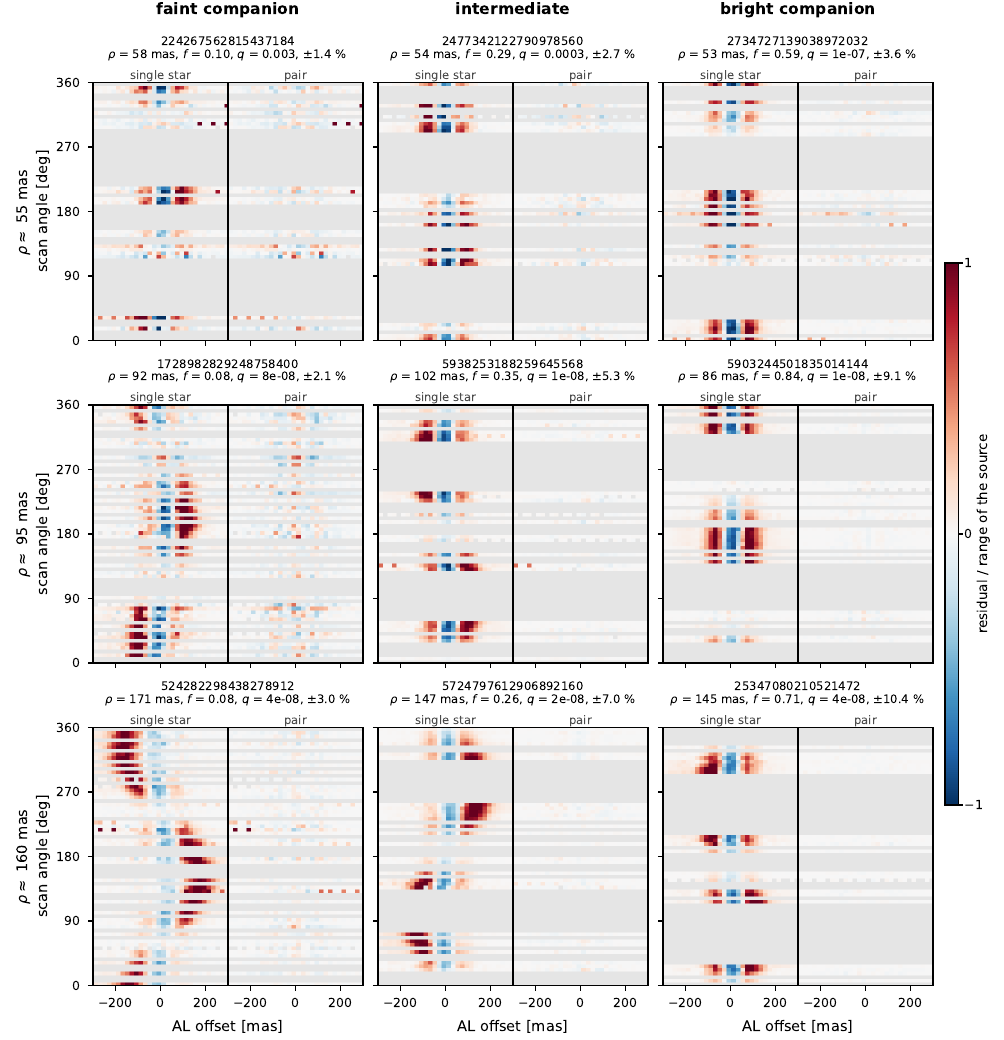}
  \caption{Residuals after fitting one star and two stars to each of nine sources.
  Columns group faint ($f=0.05$--0.12), intermediate ($f=0.2$--0.35) and bright ($f=0.5$--0.95) companions.
  Rows run from about 55 to 95 and 160\mas. In each cell we take the source nearest the median $\log q$ (Sect.~\ref{sec:detect})
  among those with 50--110 transits, $10\leq G\leq12.8$ and no flags or warnings. Residuals are fractions
  of the window flux in $5\degr\times20\mas$ bins. Both maps of a source share one colour range, the 98th
  percentile of its absolute single-star residuals (given in the title). Grey marks scan angles without data.}
  \label{fig:gallery}
\end{figure*}

Here we show that the public DR4 data suffice to measure such pairs, even when no transit
shows a second peak. We derive the LSF from single stars observed with the same
instrument and fit all windows of a source with a pair whose relative position changes with time. We let the
centre of each image float, so that all the information on the pair comes from the
shape of the image. This gives the separation, position angle, flux ratio and relative motion of pairs at
40--250\mas. We test the positions against visual orbits, pairs resolved by \gaia{} and speckle measurements, the detections on
injected companions and on stars whose orbits are too small to resolve, and the catalogue as a whole
against the motion of the photocentre. We apply the method to $3.5\times10^5$ stars with $G<13$ whose
astrometry and images suggest a companion, and use a random sample of bright stars to measure which
pairs this selection misses. We then extend the LSF to $G=19.5$ and ask which of the DR4 planet candidates are pairs of stars. Figure~\ref{fig:gallery} shows typical detections: the residuals that a
single star leaves in the images, and what remains after adding a companion.

We describe the data in Sect.~\ref{sec:data} and the method in Sect.~\ref{sec:method}, validate it in
Sect.~\ref{sec:validation}, and describe the catalogue of pairs and its use in Sect.~\ref{sec:results}. Section~\ref{sec:planets} turns to
the planet candidates. Appendix~\ref{app:history} records how the method developed, including the approaches
that failed.

AI agents developed most of the method and carried out the analysis under
the author's direction (Sect.~\ref{sec:ai}).

\section{Data}
\label{sec:data}

\subsection{\gdr{} epoch images}
\label{sec:epochimages}

The epoch images cover 66 months, from 2014 July 25 to 2020 January 20 \citep{GaiaBrown2026}.
We use the bias-corrected windows from strips AF2--AF9 of the astrometric field.
For $G\lesssim13$ each window has 18 samples along scan (AL) and 12 across
scan (AC), each $58.9\mas\times177\mas$. Summing across scan gives a profile of 18 samples.
Fainter stars have windows without across-scan resolution, with 18 samples along scan down to $G\approx16$ and 12 beyond. We use these only for the
planet candidates of Sect.~\ref{sec:planets}.
We also omit AF1, which has a different AC binning, and the sky mapper, whose AL errors are
underestimated \citep{Hernandez2026}.

Bright stars are observed with gates, which shorten the exposure. For the catalogue we use only $18\times12$ windows and drop those with a peak
within two samples of an edge. We reject windows with any gate flag set (gate release, several gates, change from the planned gate or reconstruction on the ground). We also drop all observations before the first
decontamination on 2014 September 23 (revolution 1317), when the LSF was broader
(Appendix~\ref{app:revmin}).

No LSF describes saturated windows or those in which the gate changed during the exposure.
A saturated core is flat, like that of a close pair. We discard windows for which the catalogue $G$ and gate imply more than $3\times10^6$ electrons.
We estimate the flux rate for the LSF from the remaining windows. If more than 5\,\% of the windows are affected, we judge a star only if at least 100 good ones remain
and DR4 resolves no other star within 2\arcsec{} (Appendix~\ref{app:windows}). This excludes 0.2\,\% of the targets, and we also exclude all stars brighter than $G=5.6$.

We take the epoch of each transit from its identifier, with on-board mission time (OBMT)
revolution 1078.3795 at 2014 July 25, 10:30\,UTC and four revolutions per day. This differs from
Barycentric Coordinate Time by minutes.

Let $\dra=\Delta\alpha\cos\delta$ and $\dde$ be the signed east and north offsets of the
companion from the primary. We measure position angles east of north. For a scan at
position angle $\theta$ the signed along-scan separation is
\begin{equation}
  w = \dra \sin\theta + \dde \cos\theta.
  \label{eq:w}
\end{equation}
The pairs resolved by DR4 confirm the signs (Sect.~\ref{sec:calib_dr4}).

\subsection{Data access}
\label{sec:access}

We obtained the images from the Deutsches Zentrum f\"ur Astrophysik (DZA)
mirror.\footnote{\url{https://gaia.dzastro.de/}} The 104\,TB \texttt{EpochImage} table is
sorted by \texttt{source\_id} within each Parquet file. We use the page index and HTTP range
requests to retrieve only the pages containing the requested rows, 3--4\,MB per source.
For one pair we compared all 576 windows with the ESA archive product and found them identical.

\subsection{Targets, control sample and nulls}
\label{sec:sample}

Retrieving images of all 7.3 million stars with $G<13$ would require about 25\,TB.
We therefore selected likely doubles and fitted a random sample separately.

\paragraph{Targets.}
We require $G<13$, RUWE $>1.4$ and multiple peaks in at most 2\,\% of the windows
(\texttt{ipd\_frac\_multi\_peak} $\leq2$).
Speckle surveys have used excess astrometric noise to select likely subsystems in wide pairs
\citep{Tokovinin2023} and frequent multiple peaks to find close companions \citep{Chulkov2026}.
Our upper cut on multiple peaks favours pairs that usually appear as a single peak.
The IPD harmonic amplitude $A_\mathrm{h}$ (\texttt{ipd\_gof\_harmonic\_amplitude}) measures how
strongly the quality of the image fit varies with scan angle. Of the 1.07 million stars left,
we keep those whose $A_\mathrm{h}$ exceeds the 90th percentile for stars with RUWE $<1.2$ in the
same bin of magnitude and absolute ecliptic latitude, determined from a random 0.1\,\% sample.
This leaves 353\,837 targets.

The amplitude separates two causes of a large RUWE (Table~\ref{tab:hamp}). Most stars with a small
$A_\mathrm{h}$ have an NSS solution, so their RUWE reflects orbital motion. Stars with a large
$A_\mathrm{h}$ mostly have none, and their pseudocolour (the effective wavenumber inferred
from astrometry) differs systematically from that measured by photometry,
as expected for a blended image. Part of this contrast is built in, because the NSS processing rejects
stars with a large $A_\mathrm{h}$ \citep[Appendix~B]{Arenou2026}.

The cut is relative because $A_\mathrm{h}$ depends on the range of scan angles. For single stars
its median is 0.41 near the ecliptic and 0.05 at high ecliptic latitude. Our cut passes 10\,\%
of single stars everywhere.

\begin{table}
  \caption{Stars with RUWE $>1.4$ in the 0.1\,\% sample, grouped by IPD harmonic
  amplitude. The last row gives the low-RUWE comparison.}
  \label{tab:hamp}
  \centering
  \begin{tabular}{lrccc}
  \hline\hline
  $A_\mathrm{h}$ & $N$ & NSS & \multicolumn{2}{c}{$C - \nu_\mathrm{eff}$} \\
                 &     &     & $> +3\sigma$ & $< -3\sigma$ \\
  \hline
  $< 0.3$        & 628 & 92\,\% & 9\,\%  & 6\,\% \\
  0.3--1         & 290 & 65\,\% & 24\,\% & 6\,\% \\
  $> 1$          & 167 & 16\,\% & 77\,\% & 1\,\% \\
  \hline
  RUWE\,$<$\,1.4 & 5853 & 15\,\% & 6\,\% & 7\,\% \\
  \hline
  \end{tabular}
  \tablefoot{We require $G<13$ and \texttt{ipd\_frac\_multi\_peak} $\leq2$.
  NSS gives the fraction with a non-single-star solution. The last two columns
  compare the astrometric pseudocolour $C$ with the photometric effective
  wavenumber $\nu_\mathrm{eff}$.}
\end{table}

\paragraph{Control sample.}
We fit a random 1\,\% of stars with $G<13$ (72\,872 stars) without the RUWE or IPD cuts.
The control uses \texttt{phot\_g\_mean\_mag} from \texttt{gaia\_source} and the target list
uses \texttt{raw\_g\_mean\_mag} from \texttt{all\_source\_astrometry}. The samples therefore
differ slightly at the magnitude limit.

\paragraph{Nulls.}
To locate spurious detections (Sect.~\ref{sec:detect}) we need stars that should look single. We use two kinds.

About 33\,000 targets have a DR4 astrometric orbit so small that we should see a single
image at every phase. For an assumed total mass of $1.5\,\mathrm{M}_\odot$ their maximum
relative separation $a(1+e)$ is less than 10\mas, where $a$ and $e$ are the angular
semi-major axis and eccentricity of the relative orbit. They passed the same selection as the other targets. About 90\,\% have
periods above a year, for which the NSS processing applied its looser image-quality cuts. Some have a
wider third component (Sect.~\ref{sec:nulls}).

The other 48\,000 are stars of the control sample with RUWE $<1.2$, multiple peaks in at most 2\,\% of the windows, no NSS solution
and $G_\mathrm{BP}-G_\mathrm{RP}<2.6$. No quality cut of the NSS processing has shaped this group, and it is less likely to contain triples. Its weakness is $A_\mathrm{h}$: only 9\,\%
exceed the threshold that all targets exceed, and only 2\,\% exceed it by half, as three quarters of the targets do.

\section{Method}
\label{sec:method}

The method has three parts. We derive the LSF empirically from single stars (Sect.~\ref{sec:lsf}),
fit all windows of a source with a pair whose relative position changes with time
(Sects.~\ref{sec:joint}--\ref{sec:kepler}), and calibrate the detection on stars that should
show no companion (Sect.~\ref{sec:detect}). Table~\ref{tab:settings} collects the numerical
settings.

\subsection{Expected signal}
\label{sec:signal}

An unresolved pair with flux ratio $f \le 1$ and projected AL separation $w$ (Eq.~\ref{eq:w}) has an AL
profile that is the sum of two LSFs. Compared with a single star its second moment is larger by
\begin{equation}
  \Delta\sigma^2 = w^2\,\frac{f}{(1+f)^2}.
  \label{eq:dvar}
\end{equation}
For a pair with separation $\rho$ and position angle $\mathrm{PA}$, Eq.~(\ref{eq:w}) becomes
$w=\rho\cos(\theta-\mathrm{PA})$, so the excess variance varies with scan angle as
$\cos^2(\theta-\mathrm{PA})$. Its amplitude measures only the combination $\rho^2 f/(1+f)^2$: a faint
companion farther out broadens the image as much as a brighter one closer in. The rest of the
profile separates $f$ and $\rho$. For unequal stars the asymmetry also tells which star is
brighter. For equal stars the two orientations $180\degr$ apart give identical profiles.

Photon noise is not the limit. A star of $G\approx11$ collects about $10^6$ electrons per
window, even when gated. The limit is the LSF, which must be known to a fraction of a per cent.

\subsection{What a single star looks like}
\label{sec:firstlook}

\begin{figure*}
  \centering
  \includegraphics[width=\textwidth]{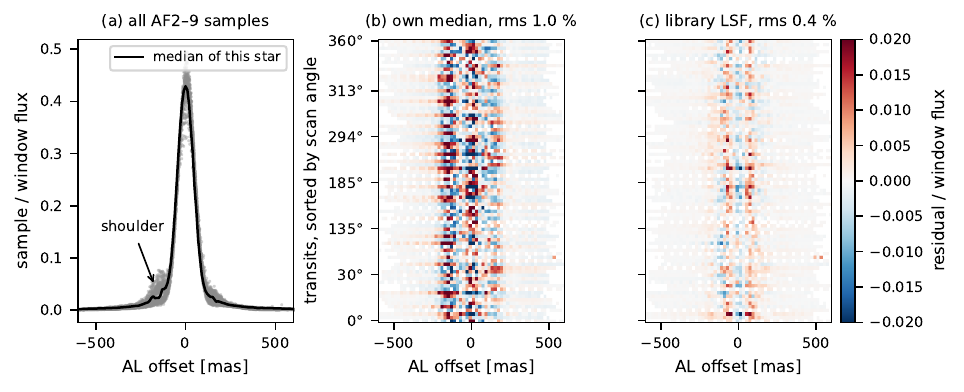}
  \caption{Single star 142367965317026048 ($G=11.1$). Panel (a) shows all AF2--AF9 samples
  centred on the fitted peak and normalised by window flux, with their median profile.
  Each row in (b) and (c) represents a transit, sorted by scan angle. We subtract the
  median profile in (b) and the library LSF in (c). The rms refers to the central
  $\pm300\mas$.}
  \label{fig:single}
\end{figure*}

Some 600 windows of one star sample the peak at different fractions of a pixel and together trace
a well-sampled LSF (Fig.~\ref{fig:single}). As the peak moves across the window, the edges cut off
different parts of the asymmetric wings, which shifts the flux centroid by up to 20\mas. We
therefore centre each profile with a peak fit and leave the centre free in all later fits.

Subtracting the median profile leaves residuals of about 1\,\% of the window flux, seven times the
photon noise. They change coherently from one transit to the next, and a shoulder at $-170\mas$
could easily pass for a faint companion. An LSF modelled from other stars for the CCD, epoch and brightness
reduces these residuals to 0.36\,\%.

\subsection{Empirical LSF library}
\label{sec:lsf}

\paragraph{Stars.}
We use 318 single stars with $7.5<G<13$ and $0.4<G_\mathrm{BP}-G_\mathrm{RP}<1.7$, where the two magnitudes are from the \gaia{} blue
and red photometers. Of these, 119 come from two fields around A~1223 and A~2700 (Table~\ref{tab:settings}) and 199 from all over the sky, out of the
control sample (Sect.~\ref{sec:sample}). A further 468 stars of the control sample, nearly all redder, constrain the LSF of red stars. We
derive the LSF in two steps, first a base from the stars in the two fields and then the terms that depend on the observation.

\paragraph{Base profile.}
The LSF differs between CCDs. For each of the 110 combinations of field of view, CCD row and
AF strip we fit a cubic B-spline in the AL offset $x$ from the profile centre, alternating with
fits of the position and flux of each window. A displaced companion samples the LSF at
offsets that the stars on a given CCD may never reach (Appendix~\ref{app:wings}). Beyond
440\mas{} we therefore tie each CCD to a profile common to all CCDs, and CCDs with too few
windows use the common profile throughout. The profile falls smoothly to zero at 650\mas.

\paragraph{Charge.}
The core of the LSF broadens with the charge collected in a window, as expected from the brighter-fatter effect, which the
PSF of DPAC does not include either \citep{Rowell2026}. Between $5\times10^5$ and $2.5\times10^6$ electrons the peak drops by about 7\,\% and the full width at half maximum grows from 99 to 109\mas. The same star has a broader core in the gates that let it collect more charge, so the effect is not one of colour or of an unseen companion.
It matters here because a core that is too narrow in the model turns a single star into a close pair.
We describe it by two profiles, multiplied by the charge $Q$ and by $Q^2$, separately for windows with and without a gate.
We compute $Q$ from the median flux rate of the star and the exposure time of the gate. The flux of the window itself would mislead,
because a sharper image also puts more light into the window.

\paragraph{Time.}
The focus of the two telescopes drifts and jumps, often in opposite directions. We search for the dates that best divide the
mission into intervals of constant LSF and determine their number by cross-validation. Ten dates common to both telescopes, with separate profiles
for each, remove 21\,\% of the variance that the other terms leave in a window. Three of them coincide with known interventions, the
decontaminations of 2015 June and 2016 August and the refocusing of 2018 December \citep[Appendix~C]{ElBadry2026}.

\paragraph{Gate and colour.}
A constant profile for each gate completes the dependence on the exposure. For normal colours one term linear in $G_\mathrm{BP}-G_\mathrm{RP}$ suffices.
Redder stars have less light in the centre and more at 50--100\mas. For $G_\mathrm{BP}-G_\mathrm{RP}>1.7$ we add profiles at seven
colours up to 6.5 and interpolate between them. For a pair we use its combined colour.

Red stars also need a correction for each CCD, because the two telescopes change with colour in nearly opposite ways. A correction common to all CCDs averages over the two
and describes neither. For each combination of field of view, CCD row and strip we therefore add two profiles, multiplied by the excess of the colour over 1.7 and by its square. They
halve the residuals of single windows of red stars, from 0.65--0.88\,\% to 0.35\,\% of the flux at $G_\mathrm{BP}-G_\mathrm{RP}=2.5$--5. We fit all red terms last, with the others fixed, so
they leave the LSF of normal stars unchanged.

\paragraph{Accuracy.}
We test the LSF on stars left out of the fit (Table~\ref{tab:lsf}). The mean residual of a star in the core is 0.03--0.09\,\% of the window flux per sample at all
magnitudes and at most 0.08\,\% for the reddest stars. Single windows scatter by 0.44\,\%, because the image also changes from one transit to the next.
In the core the LSF is as good as the PSF of DPAC, in the wings it is not (Appendix~\ref{app:dpac}).

\begin{table}
  \caption{Residuals of single stars left out of the LSF, in \% of the window flux per sample.}
  \label{tab:lsf}
  \centering
  \begin{tabular}{lc@{\qquad}lc}
  \hline\hline
  $G$ & rms & $G_\mathrm{BP}-G_\mathrm{RP}$ & rms \\
  \hline
  9--10.5    & 0.04 & 1.7--2.1 & 0.05 \\
  10.5--11   & 0.05 & 2.1--2.5 & 0.04 \\
  11--11.3   & 0.09 & 2.5--3   & 0.05 \\
  11.3--11.6 & 0.08 & 3--4     & 0.05 \\
  11.6--12.2 & 0.04 & 4--5     & 0.07 \\
  12.2--12.6 & 0.03 & 5--6.5   & 0.08 \\
  \hline
  \end{tabular}
  \tablefoot{Median over the stars of the rms of the mean residual profile within 165\mas{} of the centre. The left half is for
  $G_\mathrm{BP}-G_\mathrm{RP}<1.7$ (200 stars), the right half for redder stars at all magnitudes (322 stars). A sample at the peak of the LSF contains about 45\,\%.}
\end{table}

\paragraph{Fainter stars.}
The same LSF, with a small correction, works to $G=19.5$. The windows of stars with $G>13$ are one-dimensional, but summed over the same width across scan on board. The LSF for $11<G<13$ fits them with a core that is slightly too broad. We correct this with
profiles that depend on the magnitude and the window length, and again with terms for each CCD, colour and time. For stars left out of the fit this reduces the mean residual from 0.04--0.10\,\% to about 0.01\,\%, for red stars as well (Table~\ref{tab:lsf1d}).
At these magnitudes the background matters. It is free in every window, in the calibration and in all fits.

\begin{table}
  \caption{Systematic residuals of single stars with one-dimensional windows, in \% of the window flux per sample.}
  \label{tab:lsf1d}
  \centering
  \begin{tabular}{lcc@{\qquad}lcc}
  \hline\hline
  $G$ & (1) & (2) & $G_\mathrm{BP}-G_\mathrm{RP}$ & (1) & (2) \\
  \hline
  13--14   & 0.04 & 0.006 & 1.7--2.1 & 0.05 & 0.011 \\
  14--15   & 0.08 & 0.006 & 2.1--2.5 & 0.06 & 0.015 \\
  15--16   & 0.10 & 0.010 & 2.5--3   & 0.05 & 0.013 \\
  16--17   & 0.08 & 0.006 & 3--3.5   & 0.07 & 0.011 \\
  17--18   & 0.09 & 0.012 & 3.5--4.5 & 0.09 & 0.017 \\
  18--19 & 0.09 & 0.014 & 4.5--7   & 0.14 & 0.036 \\
  \hline
  \end{tabular}
  \tablefoot{(1) LSF for $11<G<13$ without the red terms per CCD, (2) corrected LSF on held-out stars. The correction comes from 5361 stars with $13<G<19.6$, 4884 of them from twelve fields at $|b|>25\degr$ and 477 M~dwarfs.
  For each window length it interpolates between four profiles in magnitude. Each CCD has a constant and three colour terms, each telescope time steps. We average the product of the mean residual profiles from two halves of the transits within 165\mas{}
  and take the square root of the median over stars. This suppresses the photon noise contribution. The left half is for $G_\mathrm{BP}-G_\mathrm{RP}<1.7$, the right half for redder stars with $G<17$.}
\end{table}

\paragraph{Noise model.}
The variance of a sample with value $p$ in a window of total flux $F$ is
\begin{equation}
  \sigma^2 = p + (A\,p)^2 + (B\,F)^2 + \sigma_0^2,
\end{equation}
with $p$ and $F$ in electrons. The constant $\sigma_0$ covers read noise and background. The
coefficients $A$ and $B$ describe LSF errors proportional to the sample and to the window flux. In the core the LSF errors dominate.
We keep the coefficients of the base profiles, which overestimate the errors that remain after the other terms, by a factor of two to three at $G\geq11$.
Smaller values gave no better detections in the injection tests.

\begin{table}
  \caption{Numerical settings of the LSF library, fit and detection rule.}
  \label{tab:settings}
  \centering
  \small
  \begin{tabular}{@{}p{0.31\columnwidth}p{\dimexpr0.69\columnwidth-2\tabcolsep\relax}@{}}
  \hline\hline
  Item & Setting \\
  \hline
  \multicolumn{2}{@{}l}{\emph{Data}} \\
  Saturated window & expected flux above $3\times10^6$\,e$^-$ (at any gate) \\
  \multicolumn{2}{@{}l}{\emph{LSF library}} \\
  Field stars & RUWE $<1.15$, \texttt{ipd\_frac\_multi\_peak} $=0$, no variability or NSS flag \\
  Control stars & RUWE $<1.1$, \texttt{ipd\_frac\_multi\_peak} $=0$, no NSS solution, $9<G<12.6$ \\
  Spline knots & every 20\mas{} to $|x|=260\mas$, then 320, 380, 440, 500\mas; ends at $\pm600\mas$ \\
  Centring & centroid within $\pm150\mas$ set to zero \\
  Wings & departures from the common profile (base) or from zero (corrections) penalised at
    $440<|x|<600\mas$, with the weight of 40 windows at the median precision of the wing samples \\
  Fall-back & to the strip profile, then the common profile, below 40 windows or for a condition number $\geq10^4$ \\
  Taper & endpoint value times $1-3z^2+2z^3$, $z=(|x|-600\mas)/50\mas$; zero beyond 650\mas \\
  Knots, other terms & every 30\mas{} to $|x|=180\mas$, then 250, 350\mas; ends at $\pm600\mas$ \\
  Break dates & 2015.08, 2015.44, 2015.60, 2016.20, 2016.64, 2017.44, 2017.52, 2018.16, 2018.60, 2018.92 \\
  Red nodes & $G_\mathrm{BP}-G_\mathrm{RP}=1.7$ (zero), 2.1, 2.5, 3, 3.5, 4, 5, 6.5 \\
  Red terms per CCD & linear and quadratic in $G_\mathrm{BP}-G_\mathrm{RP}-1.7$, constant beyond $G_\mathrm{BP}-G_\mathrm{RP}=5$ \\
  Charge & $Q\leq3\times10^6$\,e$^-$ \\
  Noise model & $\sigma_0=5$\,e$^-$; $(A,B)=(0.012,0.0048)$ bright, $(0.023,0.0086)$ faint, $(0.007,0.0015)$ at $G>13$ \\
  \multicolumn{2}{@{}l}{\emph{Fit}} \\
  Transit seeds & transits with $\geq4$ windows; $|w|$ grid to 250\mas; at $f=0.8$ and 0.15; up to three tracks \\
  Grid seeds & $\rho=50$--190\mas{} at all PA, $f=0.1$ \\
  Extended search & for $f<0.1$ and $q<0.3$: transit grid to the window edge, grid at 250--530\mas \\
  Acceleration & kept if $\chi^2$ drops by $>0.5$ per window \\
  \multicolumn{2}{@{}l}{\emph{Detection}} \\
  Kernel ($\sigma$) & 0.11\,dex in $\rho$, 0.15\,dex in $f$, 0.45\,mag in $G$ (1\,mag for the bright library) \\
  Sparse counts & $S_\mathrm{t}\geq$ one central target weight; $S_\mathrm{n}$ plus half a central null weight
    times the fraction of nulls at that $G$ with $d\geq t$ \\
  Nulls & small orbits; for $\rho>60\mas$ without confirmed third stars and with the low-RUWE stars \\
  Suspect & runaway: $\rho>600\mas$ or relative motion $>100$\masyr; $G<5.6$ \\
  Warnings & \emph{near\_neighbour}: DR4 neighbour within 1.6\arcsec; \emph{weak}: $q\geq0.03$ from the small orbits alone; \emph{faint\_close}: $f<0.1$, $\rho<60\mas$;
    \emph{faint\_wide}: $f<0.06$, $\rho>150\mas$ without the extended search; \emph{red}: $G_\mathrm{BP}-G_\mathrm{RP}>2.6$ \\
  Main sample & $q<0.03$ and $40\leq\rho\leq250\mas$, excluding suspect fits \\
  \hline
  \end{tabular}
\end{table}

\subsection{Joint pixel-level fit}
\label{sec:joint}

The model describes all windows of a source at once. Its global parameters are the position of
the fainter component relative to the brighter, $(\dra, \dde)$, at a reference epoch
$t_\mathrm{ref}$, a linear relative motion $(\mu_{\alpha*}, \mu_\delta)$, optionally a constant
relative acceleration, and the flux ratio $f$. For window $k$ at epoch $t_k$ and scan angle
$\theta_k$, Eq.~(\ref{eq:w}) gives $w_k$, and the predicted sample value is
\begin{equation}
  m_{k}(x) = \frac{F_k}{1+f}\left[L_k(x - x_{0,k}) + f\,L_k(x - x_{0,k} - w_k)\right],
\end{equation}
where $L_k$ is the corrected LSF. Each window has its own flux $F_k$, which we solve for
linearly, and its own primary position $x_{0,k}$, which we find on a grid covering both possible
peak positions and refine with Gauss--Newton steps. A displacement of the whole image thus
carries no weight in the estimate of the separation. The fit does not use the astrometric
solution, so the motion of the photocentre remains an independent test (Sect.~\ref{sec:res_nss}).

We fit the five or seven global parameters by Levenberg--Marquardt. The Jacobian is taken at
fixed $x_{0,k}$ and $F_k$, with these two directions projected out \citep{GolubPereyra2003}. We fit
$\log f$ without bounds and interchange the stars if $f>1$.

For $G>13$ we use a separate program with the same model and a free background in each window. It tabulates $\chi^2$ of every window over $w$ and $f$, finds the minima of static, linear, quadratic
or Keplerian motion in these tables, and refines them on the windows.

\subsection{Seeds and mirror solutions}
\label{sec:seeds}

The $\chi^2$ surface has many local minima, so we start each fit from many points. Projected
separations estimated transit by transit and fitted with a moving pair give a few candidate
tracks, and a grid in separation and position angle gives more. Each starts a fit in both
orientations. We then restart from the best solution rotated by $180\degr$ (the mirror solution)
and keep the result if it fits better. We record the best fit and the best fit in the opposite
orientation. Their difference in $\chi^2$ shows how well the orientation is determined. A fit with
$f=0$ gives the single-star $\chi^2$.

We also record the lowest $\chi^2$ among the other converged solutions of the same motion model that differ in track or flux ratio. We require an rms difference of at least 5\mas{} between the relative positions at the transit epochs, or a factor of at least 1.5 in $f$. We weight each transit equally and allow one overall reversal of the track.

For faint preliminary companions we repeat the search out to the edge of the window, so that a
distant faint companion is not mistaken for a closer one (Sect.~\ref{sec:inject}).

\subsection{Reference epoch and orbital curvature}
\label{sec:tref}

We quote positions at the mean epoch of the observations, where they are least correlated
with the fitted motion. We fit every source with linear motion and with constant acceleration,
and keep the acceleration if it lowers $\chi^2$ by more than 0.5 per window. This happens for
about 0.2\,\% of the nulls with small orbits.

\subsection{Keplerian relative orbits}
\label{sec:kepler}

For selected pairs with appreciable curvature we also fit a Keplerian orbit.
The eccentric anomaly $E$ sets the position in the orbital plane. The Thiele--Innes
constants $(A,B,F,G)$ scale and project this orbit onto the sky,
\begin{equation}
  \begin{aligned}
  \dde &= A X + F Y, & \dra &= B X + G Y,\\
  X &= \cos E - e, & Y &= \sqrt{1-e^2}\,\sin E,
  \end{aligned}
\end{equation}
so that at fixed period $P$, eccentricity $e$ and periastron epoch $T_0$ the position
is linear in $(A,B,F,G)$. Orbits from a grid in period (2--500\,yr), eccentricity and phase that
match the linear or quadratic track supply starting points for fits to the images.

An arc of 5.5\,yr from an orbit of several decades fixes the relative position and its first few
derivatives, but not $P$, $e$ and the semi-major axis separately. For HU~445AB the images put
periastron within a few months of the visual orbit, yet give a period of 18\,yr where the visual
orbit gives 83\,yr (Appendix~\ref{app:kepler}).

\paragraph{Relation to the photocentre.}
Let $\vec{\Delta}$ point from the primary to the secondary. If the measured
position is the centre of light, its displacement from the barycentre is
\begin{equation}
  \vec{\Delta}_{\rm phot}=(\beta-B_\mathrm{m})\,\vec{\Delta},\qquad
  \beta=\frac{f}{1+f},\quad B_\mathrm{m}=\frac{q_\mathrm{M}}{1+q_\mathrm{M}},
  \label{eq:photo}
\end{equation}
where $\beta$ and $B_\mathrm{m}$ are the secondary's fractions of the light and mass,
and $q_\mathrm{M}=M_2/M_1$. The same factor $k=\beta-B_\mathrm{m}$ relates the two
accelerations. If the secondary contributes more mass than light, they point in opposite
directions. In a joint orbit fit we add the $\chi^2$ of the epoch astrometry to that of the
images, allowing for this scale factor.

\subsection{Detection and classification}
\label{sec:detect}

\begin{figure*}
  \centering
  \includegraphics[width=\textwidth]{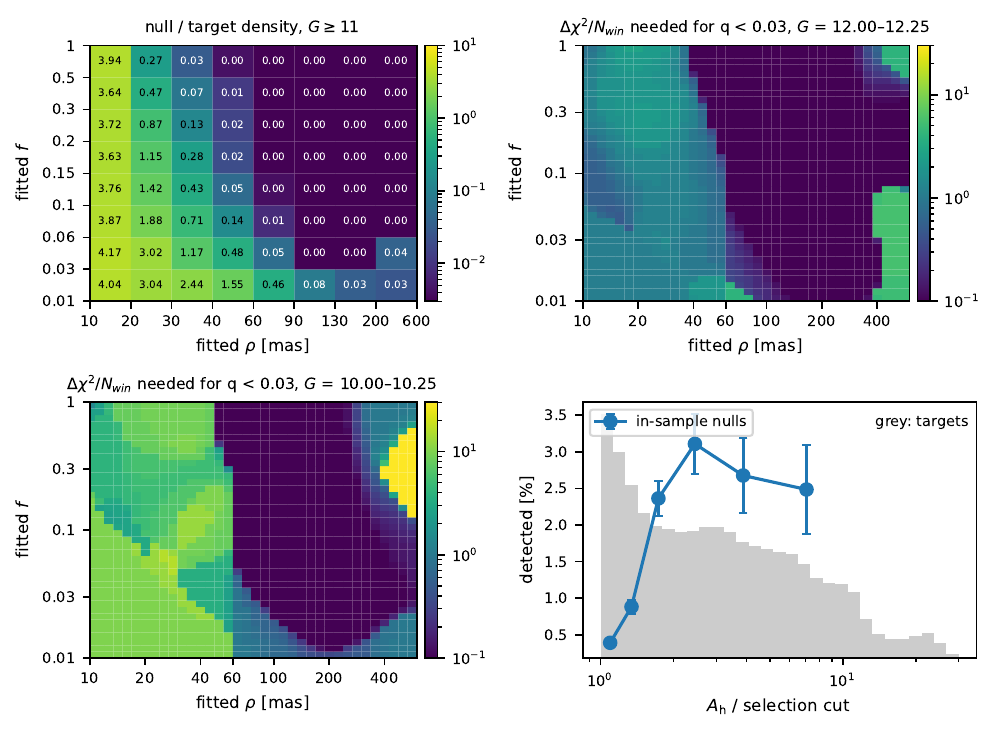}
  \caption{The upper left panel gives the ratio of normalised densities of nulls and
  targets at $G\geq11$. A ratio of unity means a fit is equally frequent in the
  two groups. The upper right and lower left panels show the minimum gain per
  window for $q<0.03$ at $G=12$--12.25 and 10--10.25. White regions admit no
  detections. The lower right panel shows the fraction of nulls detected as a
  function of $A_\mathrm{h}$ relative to the selection cut. Grey shows the
  target distribution.}
  \label{fig:thresholds}
\end{figure*}

Our statistical criterion for detection is $q<0.03$. After excluding suspect fits, we divide
detections into the main sample at 40--250\mas{} and a separate sample below 40\mas{}
(\emph{near floor}). We retain otherwise qualifying fits beyond 250\mas{} as \emph{outside\_range}
but do not count them as detections.

The evidence for a pair is its gain per window,
$d=(\chi^2_\mathrm{single}-\chi^2_\mathrm{pair})/N_\mathrm{win}$, where $N_\mathrm{win}$ is the
number of fitted windows. Its value has no direct probabilistic meaning: the noise model
includes the LSF errors measured on the templates, and the median reduced $\chi^2$ of the pair
fits is only 0.2. We therefore calibrate $d$ on the nulls (Sect.~\ref{sec:sample}). They show two common ways of
fitting a false pair (Fig.~\ref{fig:thresholds}). A small error in the width of the LSF often gives
$\rho<30\mas$, and an error in the wings a companion with $f<0.06$. Elsewhere false pairs are rare,
and the same gain is more persuasive there.

\begin{figure*}
  \centering
  \includegraphics[width=\textwidth]{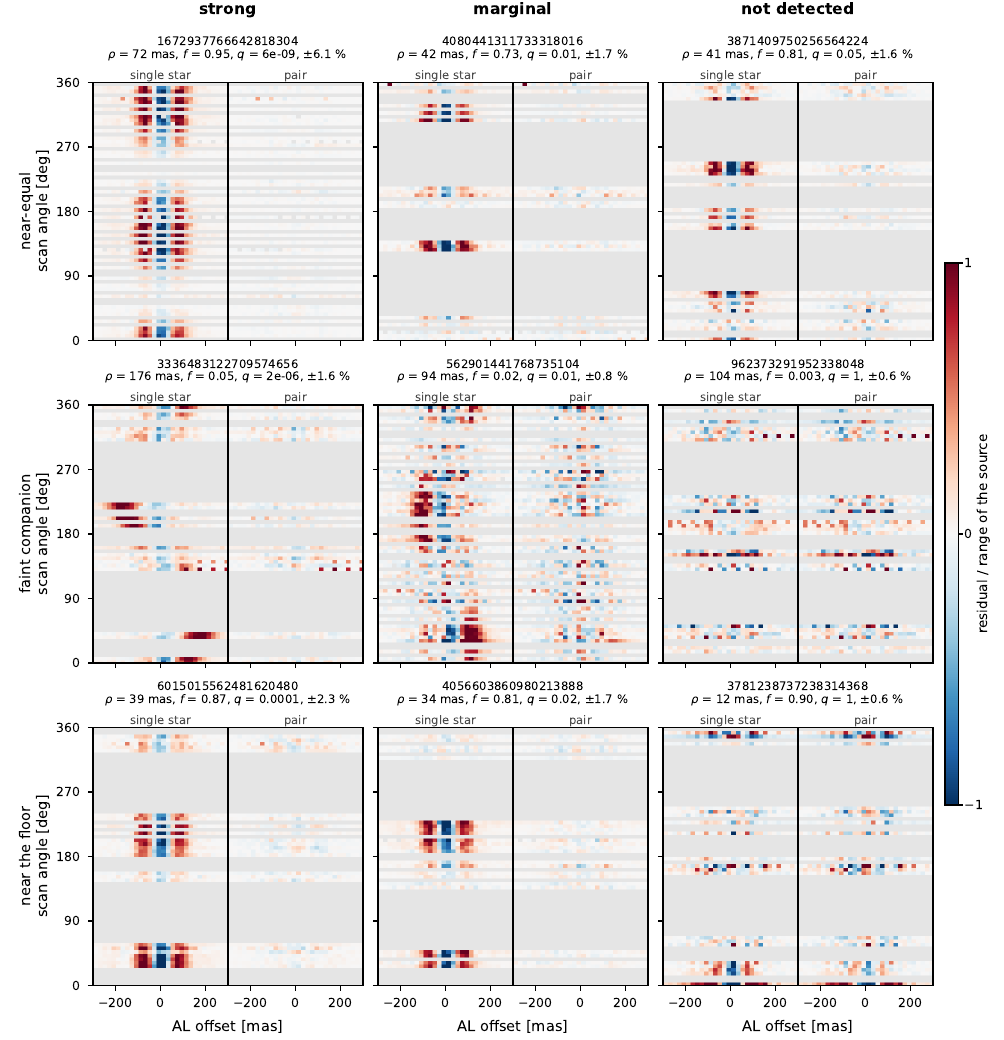}
  \caption{Residuals across the detection threshold, selected and scaled as in
  Fig.~\ref{fig:gallery}. From left to right the columns show strong detections
  ($q<10^{-3}$), marginal detections ($0.01\leq q<0.03$) and non-detections
  ($q\geq0.1$, in the first row $q\geq0.03$ because no such fit has a larger $q$). The rows show nearly equal pairs ($f\geq0.6$, 40--150\mas),
  faint companions ($f<0.1$, 60--200\mas) and fits below 40\mas{} with $f\geq0.1$.
  Even for a non-detection we show the best two-star fit. The upper middle and upper right fits
  are similar ($\rho\approx42$ and 41\mas, $f\approx0.73$ and 0.81), but at the upper right no scan comes
  within $40\degr$ of the fitted axis, where the broadening would be greatest, and the star is brighter ($G=10.5$), where the LSF limits us. Its gain of 7.9 per
  window falls short of the 8.9 required there.}
  \label{fig:breakdown}
\end{figure*}

In the neighbourhood of each fit in $(G,\rho,f)$ we therefore estimate the false-discovery rate
(FDR), the expected fraction of false detections among fits passing a cut $d\geq t$, and assign
the fit a score
\begin{equation}
  \mathrm{FDR}(t) = \frac{N_\mathrm{t}}{N_\mathrm{n}}\,\frac{S_\mathrm{n}(t)}{S_\mathrm{t}(t)}, \qquad
  q = \min_{t \le d}\, \mathrm{FDR}(t),
  \label{eq:qvalue}
\end{equation}
where $S_\mathrm{n}(t)$ and $S_\mathrm{t}(t)$ count nulls and targets above the cut,
weighted by a Gaussian kernel centred on the fit, and $N_\mathrm{n}$ and $N_\mathrm{t}$ count all
nulls and targets at that magnitude. Thus $q$ is the lowest estimated false-discovery rate among
the cuts that admit this fit. This is the $q$-value of \citet{Storey2003}, evaluated locally and
without their correction for the share of true nulls: we count every target as a potential null.
Section~\ref{sec:nulls} constrains the null population from the observed counts. The two
libraries are calibrated separately. Figure~\ref{fig:breakdown} shows fits on either side of the threshold.

The two kinds of nulls serve different ranges. Below 60\mas{} we use only the stars with small orbits. Here false pairs
come from the width of the LSF and are most common at large $A_\mathrm{h}$, which the low-RUWE stars rarely reach. From 60\mas{} outwards we use both kinds, but leave out
the stars with small orbits that have a third star. We recognise it by fitting the two halves of the mission separately: both must give
the companion of the full fit to within 20\mas{} and a factor of two in $f$, each with at least half its gain per window.

Detections below 40\mas{} are nearly as reliable as those in the main sample, but far less
complete, and few have independent position measurements (Sect.~\ref{sec:close}). We set the upper limit
at 250\mas{}, the limit of our search for third stars among the nulls. At 250--350\mas{} almost
all target fits have smaller flux ratios than any of the control pairs we can check against DR4
(Appendix~\ref{app:range}). We search beyond 250\mas{} so that light from a
distant neighbour need not be fitted by a closer companion. The cut on $q$ is our choice. We report $q$, $d$ and the fitted
parameters for every fit, and Sect.~\ref{sec:nulls} and Table~\ref{tab:thr} give the effect of other cuts.

\begin{figure*}
  \centering
  \includegraphics[width=\textwidth]{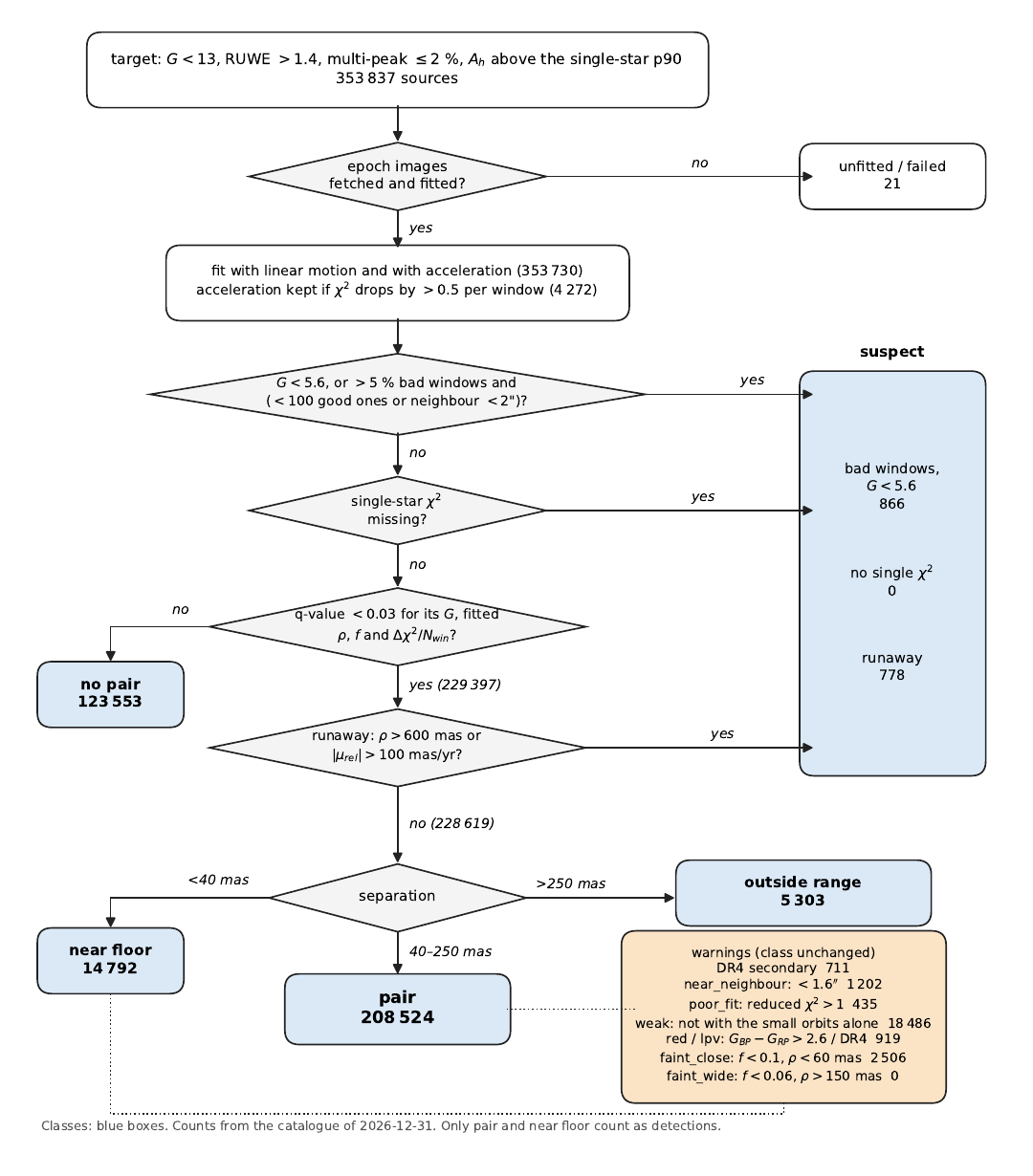}
  \caption{Classes, flags and warnings of the catalogue, in the order in which they are assigned, with the counts of
  the full run.}
  \label{fig:classes_tree}
\end{figure*}

\paragraph{Classes and warnings.}
Figure~\ref{fig:classes_tree} shows how we classify the fits. We exclude suspect fits from the
detection count: stars with too many saturated or mixed-gate windows (\emph{bad\_windows},
Sect.~\ref{sec:epochimages}) and stars brighter than $G=5.6$ (\emph{too\_bright}, Sect.~\ref{sec:nulls}), neither of which we use to derive $q$, fits without a single-star
$\chi^2$, and runaway fits.
Warnings leave the class unchanged. They mark the secondaries of DR4 resolved pairs
(\emph{dr4\_secondary}), stars with a DR4 neighbour within 1.6\arcsec{} whose light can enter
the window at some scan angles (\emph{near\_neighbour}), fits with a reduced $\chi^2$ above 1
(\emph{poor\_fit}), pairs that we would not detect with the first kind of null alone (\emph{weak}), unreliable positions of faint companions near the floor
(\emph{faint\_close}, Sect.~\ref{sec:inject}), and detections of very red stars and
long-period variables (\emph{red}, \emph{lpv}). The \emph{near\_neighbour} and \emph{poor\_fit}
detections (0.5 and 0.2\,\%) should not be used without a look at the residuals.

\subsection{Implementation and execution}
\label{sec:impl}

We tabulate each window's LSF and its derivative at intervals of 0.5\mas{} and interpolate during
the fit. The profiling of the windows and the Jacobian run as compiled C code, which reproduces
our NumPy implementation bit for bit. The default search ran with 24 single-threaded workers on a shared server with an AMD EPYC 7551P processor
and took 13\,s per target for both motion models. The extended search ran with ten workers on a laptop with an Apple M4~Pro (Table~\ref{tab:compute}).
We retained the windows for both samples (Sect.~\ref{sec:release}).
\begin{table}
  \caption{Computing time for the catalogue fits.}
  \label{tab:compute}
  \centering
  \begin{tabular}{@{}lrrr@{}}
  \hline\hline
  Sample and seeds & Fits & Elapsed & Worker-h \\
  \hline
  Targets, default & 707\,674 & 55\,h 1\,min & 1320 \\
  Control, default & 145\,744 & 11\,h 15\,min & 270 \\
  Both, wide       & 249\,714 & 22\,h 40\,min & 227 \\
  \hline
  \end{tabular}
  \tablefoot{We count the linear and quadratic models separately, including
  failed attempts. The default fits share the initial search. They ran with 24 workers on the server, the wide search with ten on the laptop, whose cores are about
  four times faster. Worker-hours are the elapsed time multiplied by the number of workers. We exclude catalogue assembly, validation
  and residual maps.}
\end{table}

\section{Validation}
\label{sec:validation}

We test the method on injected companions, on pairs with known positions, and on stars that
should show no companion. The random control sample then measures what the target selection misses.
Table~\ref{tab:valid} summarises the results, and Appendix~\ref{app:valid} gives the details. Two further tests follow with the catalogue: its physical consistency (Sect.~\ref{sec:consistency})
and the comparison with photocentre orbits (Sect.~\ref{sec:res_masses}).

\begin{table*}
  \caption{Summary of the tests.}
  \label{tab:valid}
  \centering
  \small
  \begin{tabular}{llll}
  \hline\hline
  Test & Sample & Result & Sect. \\
  \hline
  Injected companions, $G<13$ & 1800 stars & 78\,\% measured correctly, 62\,\% for red stars & \ref{sec:inject} \\
  Injected companions, $G>13$ & 711 stars & 98\,\% detected at 40--250\mas & \ref{sec:valid_faint} \\
  Visual orbits & 14 pairs at 70--190\mas & median difference 2.1\mas{} for 13, one disagrees by 26\mas & \ref{sec:calib} \\
  Pairs resolved by DR4 & 71 pairs at 160--250\mas & median difference 0.5\mas, 0.01\,mag rms & \ref{sec:calib} \\
  SOAR speckle interferometry & 468 pairs at 40--250\mas & median difference 3.5\mas & \ref{sec:calib} \\
  SOAR pairs closer than 40\mas & 28 pairs & 21 detected, positions good to 10--15\mas & \ref{sec:close} \\
  Stars that should look single & 33\,079 stars & less than 1\,\% of the main sample false, 4\,\% below 40\mas & \ref{sec:nulls} \\
  Random control sample & 72\,872 stars & selection keeps 72\,\% of the pairs at 40--200\mas, 16\,\% beyond & \ref{sec:control} \\
  \hline
  \end{tabular}
  \tablefoot{The injection tests differ. At $G<13$ we include pairs down to 25\mas{} and require both the position
  and the flux ratio to agree with the input. At $G>13$ we inject pairs at 40--250\mas{} and require a detection in that range.}
\end{table*}

\subsection{Injection tests}
\label{sec:inject}

We added one companion each to the observed windows of 1800 stars that should be single and were not used for the LSF, half with a small astrometric
orbit and half with a low RUWE, evenly spread over $6<G<13$ (Sect.~\ref{sec:nulls}). The 36 combinations of separation and flux ratio in
Table~\ref{tab:inject} come with random position angle and relative motion up to 10\masyr, and the search gets no information on the
injected pair. We drew the companions with the simpler LSF of our first version (Appendix~\ref{app:v1}), so that their profile differs from that of the
fit, as it would for a real companion of another colour. The original stars, fitted without a companion, set the detection threshold for this test. In each bin of magnitude, 3\,\% of them pass it.

For normal colours we recover 78\,\% of the companions, counting only those within 30\,\% of $\rho$ from the injected position and with $f$ correct to a factor of 1.65.
From 50\mas{} out we recover nearly every companion with $f\geq0.12$, and from 110\mas{} out nearly every one down to $f=0.03$, with a median error in separation below
1\mas{} for most of them. At 25\mas{} only the bright companions are measured correctly, and faint ones at 35--50\mas{} are often misplaced, which the warning \emph{faint\_close} marks.
Recovery is lowest at $G=11$--11.6 (68\,\%), where stars reach the largest charge without a gate. For stars redder than $G_\mathrm{BP}-G_\mathrm{RP}=1.7$ it is 62\,\%.

\begin{table}
  \caption{Percentage of injected companions detected and placed correctly, with the median
  $|\Delta\rho|$ in mas of these in parentheses.}
  \label{tab:inject}
  \centering
  \small
  \setlength{\tabcolsep}{2.1pt}
  \begin{tabular}{rcccccc}
  \hline\hline
  $\rho$ [mas] & $f=0.03$ & 0.06 & 0.12 & 0.25 & 0.5 & 0.9 \\
  \hline
  25 & 0 & 0 & 10 (2.0) & 44 (1.3) & 76 (1.2) & 76 (1.5) \\
  35 & 5 & 22 (4.4) & 54 (2.9) & 93 (1.6) & 93 (1.1) & 100 (1.0) \\
  50 & 22 (3.7) & 59 (3.6) & 89 (1.8) & 98 (1.8) & 100 (1.0) & 100 (0.6) \\
  75 & 61 (4.2) & 96 (3.3) & 100 (1.5) & 100 (0.8) & 100 (0.6) & 100 (0.4) \\
  110 & 95 (4.0) & 100 (1.5) & 100 (1.0) & 100 (0.4) & 100 (0.3) & 100 (0.1) \\
  160 & 100 (1.9) & 100 (0.9) & 100 (0.4) & 100 (0.2) & 100 (0.1) & 100 (0.1) \\
  \hline
  \end{tabular}
  \tablefoot{Stars with $G_\mathrm{BP}-G_\mathrm{RP}<1.7$, 39--49 per cell. We measure the position error in the closer of the two quadrants. The threshold allows 3\,\% false alarms
  per bin of $G$. The cut on $q$ in the catalogue also depends on $\rho$ and $f$.}
\end{table}

\paragraph{A distant companion mistaken for a close one.}
Light from a companion at several hundred mas can pull the default search to a false solution near 100\mas. For faint preliminary companions we therefore search out to the
edge of the window (Appendix~\ref{app:v1}). This extended search repeats the fits with $f<0.1$ and $q<0.3$, nulls included (Table~\ref{tab:compute}). It adds 1\,\% to the main sample.

\subsection{Pairs with known positions}
\label{sec:calib}

\begin{figure*}
  \centering
  \includegraphics[width=\textwidth]{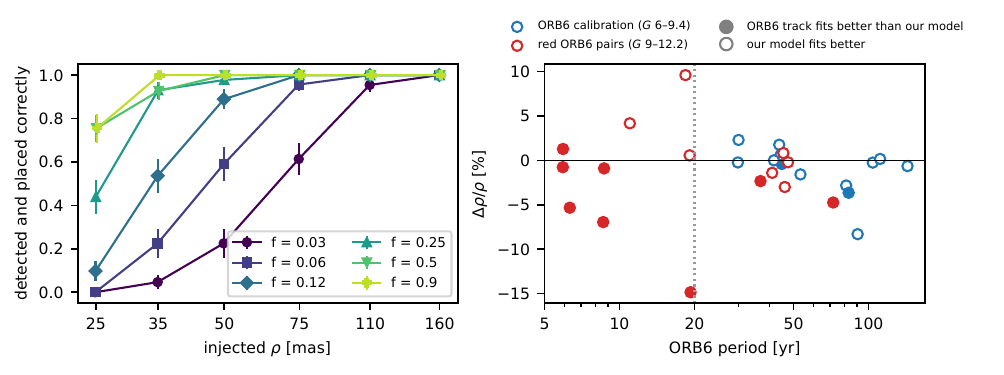}
  \caption{Left: fraction of injected companions that are detected and placed correctly (Table~\ref{tab:inject}), with binomial errors.
  The right panel compares fractional separation errors for bright (blue) and red
  (red) visual binaries as a function of period. We omit HU~1320. Filled symbols
  mark systems for which the published orbit fits better than our catalogue model.
  The dotted line marks 20\,yr.}
  \label{fig:faint}
\end{figure*}

\paragraph{Visual orbits.}
We compared the positions at the mean epoch of observation with the ephemerides of 14 visual binaries from ORB6 (Appendix~\ref{app:orb6}).
For 13 of them the median position difference is 2.1\mas. Our separations are smaller by
1.0\,\% on average, with a scatter of 2.7\,\% (Fig.~\ref{fig:faint}). All 14 pairs have $f\geq0.33$, so this comparison tests the astrometry of
relatively bright companions.

For HU~1320 our position differs by 26\mas{} from the ephemeris of \citet{Docobo2024}.
Separate fits to the two fields of view and a Fourier analysis of the AF1 images
each reproduce our position to within 2\mas. A Keplerian fit with the published period
matches the \gaia{} measurements without degrading the agreement with the six historical
positions in INT4 (Appendix~\ref{app:orb6}). We therefore suspect that the published orbit
needs revision near periastron and exclude HU~1320 from the calibration statistics.

We also fitted 15 redder binaries, mostly K and M dwarfs. All show a companion. For the six with $P>30$\,yr the separations agree to within 5\,\%. For the nine with shorter periods
the discrepancies reach 15\,\%, mostly because our track allows for constant acceleration only.

\paragraph{Pairs resolved by DR4.}
\label{sec:calib_dr4}
At 160--250\mas{} DR4 resolves some pairs itself \citep{Dsilva2026}. For 71 of them, chosen to cover a range of contrasts, the median position difference is 0.53\mas{} (Appendix~\ref{app:dr4pairs}).
For the 12 companions with $\Delta G\geq2$ it is 1.0\mas. The published $G$ magnitudes of such pairs are often wrong, because transits with both stars in one window were not removed \citep{Fabricius2026,Babusiaux2026}. With the raw $G$ magnitudes of DR4, which leave them out, the magnitude differences agree with ours to 0.01\,mag rms.

\begin{figure*}
  \centering
  \includegraphics[width=\textwidth]{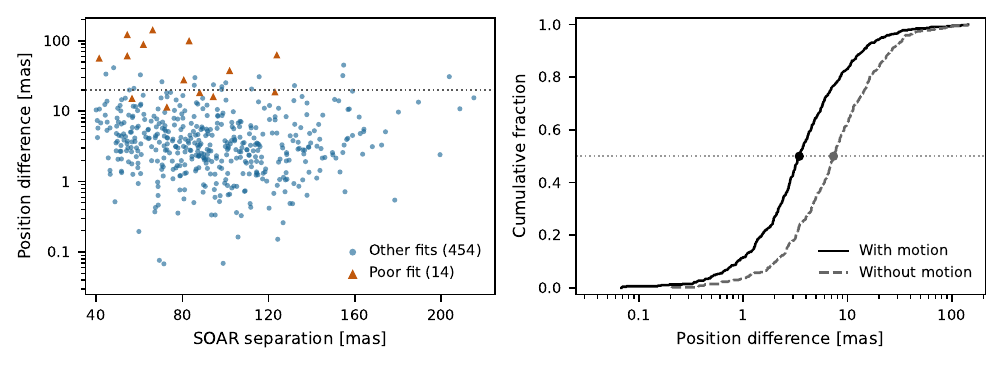}
  \caption{Relative positions from the \gaia{} images compared with SOAR speckle measurements.
  \emph{Left:} Distance between the two positions at the SOAR epoch, allowing a
  $180\degr$ reversal. Triangles mark fits with reduced $\chi^2>1$.
  The dotted line marks 20\mas. \emph{Right:} Cumulative distributions for the same
  pairs with the fitted motion included (solid) and with the position held fixed
  at the mean \gaia{} epoch (dashed). Dots mark the medians.}
  \label{fig:soar}
\end{figure*}

\paragraph{Speckle interferometry.}
\label{sec:soar}
Speckle observations at the Southern Astrophysical Research (SOAR) telescope \citep{SOAR2018,SOAR2019}
test the part of the catalogue that DR4 rarely resolves. For 468 pairs of the main sample, most of them closer than 150\mas,
the median difference is 3.5\mas{} (Fig.~\ref{fig:soar}, Appendix~\ref{app:soar}). This includes
the speckle errors and any orbital motion missed by the model. The speckle observations were made in 2016--2018, so they also test the fitted motion: without it the difference is twice as large.

Of these pairs, 26 differ by more than 20\mas. The \emph{poor\_fit} warning marks nine of them, among them the seven largest differences. Most of the others have $f<0.2$.
The flagged pair BAG~7 disagrees because even a parabola cannot follow its orbit (Sect.~\ref{sec:res_masses}).

\subsection{Uncertainties}
\label{sec:errors}

The formal position errors, typically 0.1--0.4\mas, assume independent samples, whereas errors in
the LSF affect many windows together. We resampled whole transits 30 times for each of the 14 calibration
pairs. The median ratio of bootstrap to formal errors is close to 4, and we adopt 4.1.

Even this misses errors common to all transits, which only pairs with independent positions can show. An error in the width of the LSF is mistaken for a change of the separation, all the more so the less the companion broadens the image.
The error should therefore grow towards close and faint companions, and it does. We fitted this dependence to the SOAR, ORB6 and DR4 pairs together and adopt, for each coordinate,
\begin{equation}
  \begin{aligned}
  \sigma_\mathrm{pos}^2&=(4.1\,\sigma_\mathrm{formal})^2+(1.3\mas)^2+\sigma_\mathrm{w}^2,\\
  \sigma_\mathrm{w}&=1.0\mas\,\frac{(1+f)^2}{4f}\left(\frac{100\mas}{\rho}\right)^{1.5}.
  \end{aligned}
  \label{eq:error}
\end{equation}
The new term is 1\mas{} for equal stars 100\mas{} apart, but 6.5\mas{} for $f=0.1$ at 60\mas. The constant 1.3\mas{} is what the 13 visual orbits require. It includes errors of the ephemerides and is poorly determined (0.5--2.5\mas).
Injected companions need a smaller $\sigma_\mathrm{w}$, but they have the colour of their host and move on straight lines. Only 13 of the pairs with independent positions have $f<0.1$ and $\rho<100\mas$, and their errors may still be too small.

For a close pair with $f\ll1$ the broadening constrains $\rho^2f$ (Eq.~\ref{eq:dvar}).
At fixed broadening the fractional error in $f$ is then twice that in $\rho$.
We use this scaling as an empirical prescription over the full range of flux ratios,
\begin{equation}
  \sigma_f^2=(4.1\,\sigma_{f,\mathrm{formal}})^2+0.005^2+\left(2f\,\sigma_\mathrm{w}/\rho\right)^2.
\end{equation}
With this, 69--100\,\% of the injected companions agree with the true $f$ within one standard error, depending on $\rho$ and $f$, and so do 92\,\% of the DR4 pairs.
For motions and accelerations the factor of 4.1 is an extrapolation. Where the Hessian is not positive
definite (0.11\,\% of detections) we leave the errors blank.

No error of this kind covers a fit that settles in another minimum or one pulled by a few bad
windows. Removing saturated and mixed-gate windows moved one in six companions with $f<0.1$ by more than 3\mas{} (Appendix~\ref{app:windows}).

How well the positions are tested depends on the companion. The visual orbits
test them mainly for bright companions. The DR4 comparison extends the
test to larger contrasts, but only at separations of 160\mas{} and above. The
SOAR comparison includes only one pair below 60\mas{} with fitted $f<0.1$.
The accuracy for a faint companion at 50\mas{} remains uncertain.

The errors of the LSF set the limit. For a simulated companion at 75\mas{} \citet{Shahaf2026} obtained a precision of 0.1\mas{} with a known LSF, but near their detection limit a small error in the colour of the star shifted the positions by 11--26\mas.
Repeated observations reduce photon noise very effectively, but do little to correct a common error in the shape of the profile.

\subsection{Stars fainter than $G=13$}
\label{sec:valid_faint}

We injected 2133 companions into 711 stars that the LSF had not seen and recovered 98\,\% (Appendix~\ref{app:faintthr}). The losses are among faint, close companions: for $f<0.1$ at 40--50\mas{} we recover only about half at $G=19$ and around red stars.
The median position error grows from 0.4\mas{} at $G=14$ to 1.3\mas{} at $G=19$.

These tests favour recovery. The fields are uncrowded, the relative motion is below 10\masyr, and the companion has the colour of its primary.

\subsection{False alarms}
\label{sec:nulls}

Fewer than 1\,\% of the pairs in the main sample and about 4\,\% of the detections below 40\mas{} are likely to be false. We derive these numbers from how often the detection rule finds a companion to a star with a
small astrometric orbit and no confirmed third star (Sect.~\ref{sec:detect}), leaving out one fifth of the nulls at a time when we derive the rule.

\paragraph{From the nulls to the catalogue.}
Of 33\,079 held-out nulls with small orbits, 142 enter the main sample. Nulls and targets differ in
$A_\mathrm{h}$, so we apply the null detection rate separately in bins of $A_\mathrm{h}$. If every target were a potential null, 1.1\,\% of the main sample would be false.

The rejected targets tell us how many nulls there can be. If nearly every
target in a bin passes the cuts, there is little room for a large population
of nulls, since most nulls would have failed the cuts. We can therefore bound
the number of false detections without knowing how often we detect a real pair. The bound is 0.35\,\% of the main sample (Appendix~\ref{app:bound}, which also gives the rates for other cuts on $q$).

Both calculations assume that the null rates transfer to intrinsically
unresolved targets in each bin. The third stars that we could not confirm
inflate the rates. Image-quality cuts in the NSS processing
\citep[Appendix~B]{Arenou2026} could reduce them. Counting errors do
not cover either effect.

\paragraph{Can we trust the nulls?}
The NSS processing removed stars with distorted images, so stars with a small orbit might be better behaved than other targets. We find no sign of this: they gain as much from a false companion as low-RUWE stars
of the same magnitude and similarly high $A_\mathrm{h}$ (Appendix~\ref{app:nulls}).

The opposite error matters more. Most of the stars with small orbits that pass the rule have a real third star. When we change the LSF or fit only half of the mission, the companion stays in place for 65\,\% of them, almost as often as for ordinary detections (74\,\%) but
rarely for single stars (5\,\%). From 60\mas{} outwards we therefore leave out the confirmed third stars and add the low-RUWE stars. This admits 18\,500 more pairs, most of them with $f\approx0.015$.
In repeat fits to 148 of these additional pairs the companion stayed in place for 53\,\%, compared with
40\,\% for injected companions and 4\,\% for single stars. This supports the detections as a group.
For about half, however, the position or flux ratio did not repeat, hence the warning \emph{weak}.

\paragraph{The brightest stars.}
At $G<5.6$ the LSF is not good enough to tell a close pair from a single star. All 16 low-RUWE stars there are best fitted by a pair, and few of the detected companions stay in place when we change the LSF (Appendix~\ref{app:nulls}).
There are no stars with small orbits to calibrate the detection. We therefore do not judge the 173 targets with $G<5.6$. Half of them, all brighter than $G=4.9$, have only saturated windows and no fit.

\paragraph{Very red stars and long-period variables.}
Colour and photocentre can change over a pulsation cycle. The scanning law maps such changes onto scan
angle, where they can imitate a pair. We fitted 400 control stars that are redder than $G_\mathrm{BP}-G_\mathrm{RP}=3$ or long-period variables, none of them used for the LSF. At a threshold that 3\,\% of
normal single stars pass, 2.3\,\% of the red ones appear as a pair below 40\mas{} (1.7\,\% of the normal ones) and 1.6\,\% at wider separations (1.2\,\%). Variables
of normal colour show no excess either. This depends on the red terms for each CCD (Sect.~\ref{sec:lsf}). Only 78 of the very red single stars we tested have an $A_\mathrm{h}$ as large as that of our targets, however.
Three of them (3.8\,\%, or 1--10\,\% at 95\,\% confidence) pass as pairs below 40\mas, against 2.2\,\% for normal colours. We therefore keep the warning \emph{red} on such detections.

\paragraph{Chance alignments.}
Unrelated stars are a minor contaminant. From the density of stars we roughly expect tens to hundreds
among the $3.5\times10^5$ targets.

\subsection{How close is too close?}
\label{sec:close}

The lower limit of the main sample is not a limit of reliability. The estimate of the previous section gives 3.8\,\% of false pairs below 40\mas. This is eleven times the rate of the main sample, but most of these detections are
genuine. For systems with a DR4 orbit of 2--6\,yr (Sect.~\ref{sec:calib_nss}) the published orbit fits the images as often below 40\mas{} as above. The limit marks where completeness falls steeply
(Table~\ref{tab:inject}) and faint companions are misplaced (\emph{faint\_close}).

Below 40\mas{} the positions are also less accurate. SOAR resolves such a companion for 28 of our targets, and we detect one for 21 of them. For 15 of these our separation is also below 40\mas{} and lies a median of 10\mas{} from the speckle position.
The other six are too large, with a median difference of 12\mas. Conversely, our detections below 40\mas{} whose SOAR
companion lies at 40--60\mas{} differ by a median of 14\mas.
Near the floor our positions are thus good to 10--15\mas, not to a few mas. We leave these
detections out of the counts, but they can be used as individual pairs.

A changing focus can imitate a close pair, because the scanning
law ties the direction of a scan to its date. Several nominally single stars in the same field then appear to have companions at
much the same position angle. The steps in time of our LSF (Sect.~\ref{sec:lsf}) remove most of this effect. The rest changes from visit to visit
(Appendix~\ref{app:visit}) and matters most below 30\mas, where the null fits pile up (Sect.~\ref{sec:detect}).

\subsection{Completeness of the target selection}

\label{sec:control}

\begin{table}
  \caption{Pairs of the control sample that pass the target selection, and those that fail each of its cuts.}
  \label{tab:select}
  \centering
  \begin{tabular}{lrrrrr}
  \hline\hline
   & $N$ & pass & \multicolumn{3}{c}{fail [\%]} \\
   & & [\%] & multi-peak & $A_\mathrm{h}$ & RUWE \\
  \hline
  40--200\mas & 2781 & 72 & 22 & 6 & 4 \\
  \quad $f\geq0.3$ & 1065 & 64 & 35 & 4 & 1 \\
  \quad $f<0.3$ & 1716 & 77 & 14 & 7 & 6 \\
  200--250\mas & 469 & 16 & 81 & 27 & 10 \\
  \hline
  \end{tabular}
  \tablefoot{A pair can fail more than one cut.}
\end{table}

The control sample contains 3250 pairs at 40--250\mas. The target selection keeps about three quarters of those below 200\mas{} and few beyond
(Table~\ref{tab:select}). Most of the missing pairs are ones that the IPD already sees as double. The loss is therefore larger for bright
companions.

The small loss at the RUWE cut agrees with an independent test. In two SOAR samples,
\citet{Ziegler2026} found 1087 stars whose closest speckle companion lies within
0.2\arcsec{} and is missing from the DR4 main catalogue. Of these stars, 98\,\% have
RUWE $>1.4$. One sample draws on the same measurements as Sect.~\ref{sec:soar}.

DR4 itself resolves many of the pairs at 200--250\mas. What the target list adds in this range are faint companions, with a median $f$ of 0.02.

Scaled to the whole sky, the control sample implies about $2.78\times10^5$ stars with $G<13$ that have a pair
we could detect at 40--200\mas, of which the target list holds $2.0\times10^5$. These fractions measure the loss at selection among pairs we
can detect. They tell us nothing directly about binaries missed by both searches.

\section{A catalogue of close pairs}
\label{sec:results}

\subsection{Overview}
\label{sec:catalogue}

\begin{figure*}
  \centering
  \includegraphics[width=\textwidth]{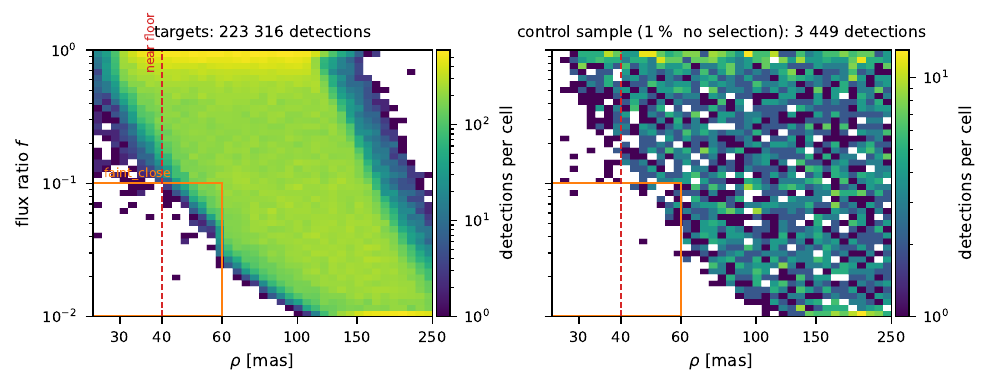}
  \caption{Separation at the mean epoch and flux ratio for detections in the
  target list (left) and random control sample (right). The dashed line marks
  40\mas{} and the orange outline marks the \emph{faint\_close} warning region.}
  \label{fig:rho_f}
\end{figure*}

Leaving out 887 targets without usable windows or too bright to judge, we detect a companion to 63\,\% of the targets, 208\,524
in the main sample and 14\,792 below 40\mas{} (Fig.~\ref{fig:classes_tree}). These are more than in the first version, above all below 40\mas, because the better LSF lowers the detection threshold (Appendix~\ref{app:v1}).
Near 40\mas{} we mostly find stars of comparable brightness (Fig.~\ref{fig:rho_f}).
At wider separations we detect much fainter companions. Out to about 130\mas{} the limit follows a constant broadening
(Eq.~\ref{eq:dvar}): in the injection tests half of the companions are detected at
$\rho^2f/(1+f)^2\approx100$--150\,mas$^2$, whatever their flux ratio between 0.03 and 0.9. Farther out the limit flattens near $f=0.01$.
Beyond 200\mas{} two thirds of the companions are fainter than $f=0.02$ and so fainter than any we injected.

Figure~\ref{fig:gallery} shows what the second star contributes to the fit. Read each
pair of panels from left to right. Where a single star leaves a coherent residual
that varies with scan angle, the double star largely removes it. A close companion only broadens the image. Farther
out a fainter one becomes visible on one side, and it changes sides when the scan direction turns by $180\degr$.
Figure~\ref{fig:breakdown} shows the same comparison down to and below the detection
threshold. The website shows these maps for every star we fitted, detected or not (Sect.~\ref{sec:release}), so
that readers can judge any entry of the catalogue, or a random one, for themselves.

For 1484 detections the nearest WDS entry within 5\arcsec{} lists a pair closer than 0.3\arcsec.
This positional match alone cannot establish how many of the remaining pairs are new.

\begin{figure*}
  \centering
  \includegraphics[width=\textwidth]{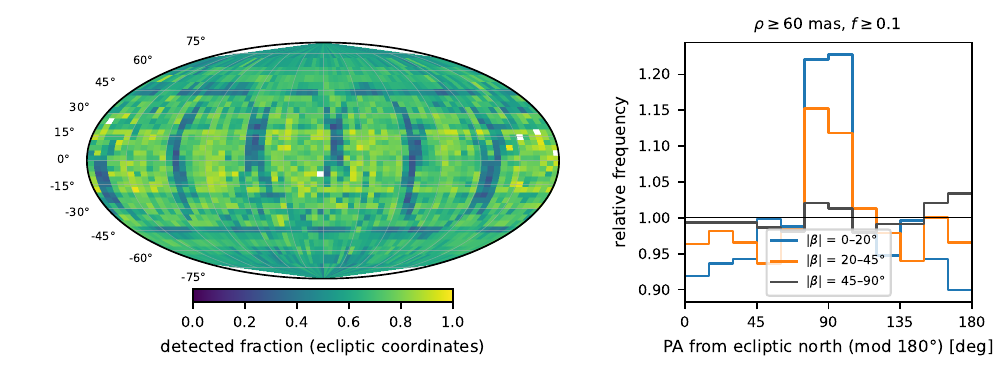}
  \caption{The fraction of selected targets with detections in ecliptic coordinates
  (left) and the relative frequency of position angles measured from ecliptic north
  in three latitude ranges (right). The latter uses pairs with $\rho\geq60\mas$
  and $f\geq0.1$.}
  \label{fig:sky}
\end{figure*}

The scanning law leaves a mark on both the number and orientation of the pairs
(Fig.~\ref{fig:sky}). For $\rho\geq60\mas$ and $f\geq0.1$,
within 20\degr{} of the ecliptic we find 37\,\% more pairs along ecliptic east--west than in the least
populated direction. Above 45\degr{} in absolute ecliptic latitude the position
angle distribution is nearly flat. A study of orientations would have to correct for this, for instance with
injections at the same latitude.

The detected fraction rises from 13\,\% just above the selection cut on
$A_\mathrm{h}$ to 94\,\% above ten times the cut and shows no clear trend with $G$.

\subsection{Physical consistency of the whole sample}
\label{sec:consistency}

\begin{figure*}
  \centering
  \includegraphics[width=\textwidth]{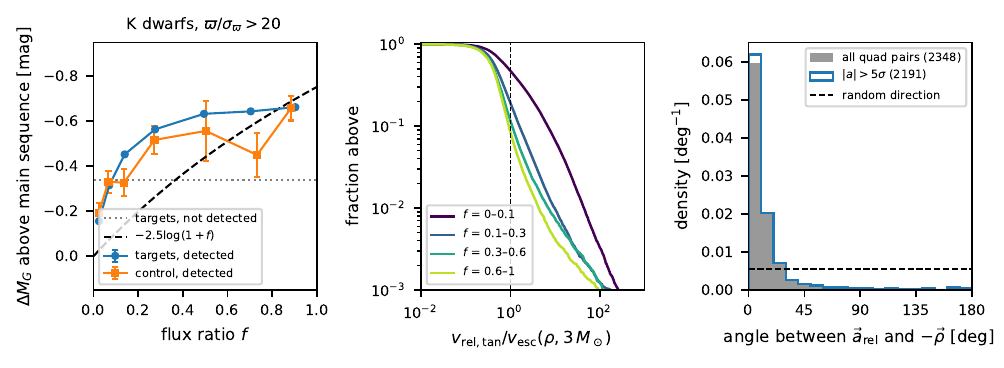}
  \caption{The left panel compares the magnitude offset of K dwarfs with
  $\varpi/\sigma_\varpi>20$ to the expected $-2.5\log_{10}(1+f)$ (dashed).
  The dotted line gives the median for undetected targets. The middle panel
  shows the fraction exceeding a given multiple of the escape speed at the
  projected separation for $3\,\mathrm{M}_\odot$. The right panel shows the
  angle between the relative acceleration and the direction to the primary
  for all quadratic fits and for those above $5\sigma$.}
  \label{fig:consistency}
\end{figure*}

\paragraph{Brightness.}
Adding a companion brightens a star by $2.5\log_{10}(1+f)$ magnitudes. We select K dwarfs
whose parallax $\varpi$ exceeds 20 times its standard uncertainty $\sigma_\varpi$.
For these stars the displacement above the main sequence increases
by 0.51\,mag between $f<0.05$ and $f\simeq0.9$ (Fig.~\ref{fig:consistency}). We
expect about 0.66\,mag. Targets without detections also lie above the
main-sequence ridge line of the control sample, so the zero point of this test is uncertain.

\paragraph{Relative motion.}
For $f<0.1$ the fitted speed often exceeds the escape speed of a $3\,\mathrm{M}_\odot$
binary at the projected separation (Fig.~\ref{fig:consistency}), but only for 2\,\% of the pairs by more than two standard errors, about as often as at $f>0.6$. The motion of
faint companions is thus consistent with being poorly constrained.
A time-dependent LSF error can also mimic motion. We would use the position
at the mean epoch and avoid extrapolating it for faint companions.

\paragraph{Relative acceleration.}
In a binary the projected relative acceleration points back towards the primary.
Of the accelerations above a nominal $5\sigma$, 90\,\% lie within 30\degr{} of this
direction, compared with 17\,\% for random orientations. If the acceleration is gravitational, projection gives
a lower bound on the total mass,
\begin{equation}
  M \ge \frac{a_\mathrm{rel}\,\rho^2}{4\pi^2\varpi^3}
  \label{eq:mmin}
\end{equation}
in solar masses. Here $a_\mathrm{rel}$ is the magnitude of the projected relative
acceleration in mas\,yr$^{-2}$. With angular separation $\rho$ and parallax $\varpi$
both in mas, $\rho/\varpi$ gives the projected separation in au.
The median lower bound of the quadratic pairs is $1.25\,\mathrm{M}_\odot$, a plausible value.
The tail says more about failures of the fit. For 5\,\% of them the lower bound exceeds $100\,\mathrm{M}_\odot$, for faint companions far more often,
and even some highly significant accelerations are among them. A significant quadratic term alone therefore gives little
assurance that the measured curvature is orbital.

\subsection{Separations and flux ratios}
\label{sec:dist}

\begin{figure*}
  \centering
  \includegraphics[width=\textwidth]{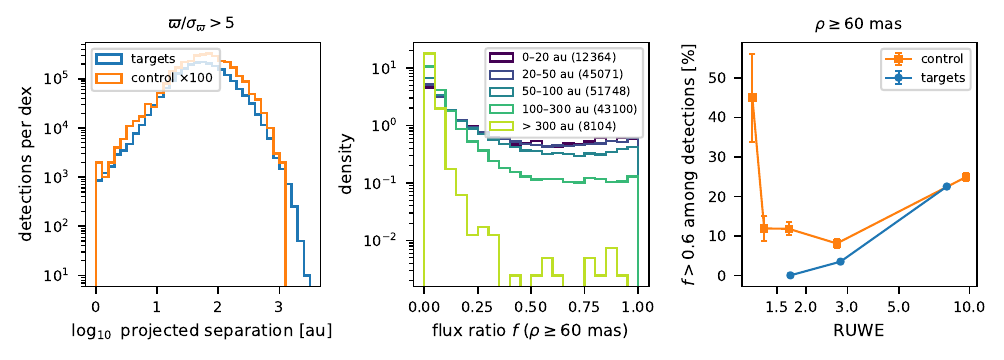}
  \caption{Projected separations for pairs with parallax signal-to-noise ratio
  $\varpi/\sigma_\varpi>5$ (left), with control counts multiplied by 100.
  Here $\varpi$ is the parallax and $\sigma_\varpi$ its standard uncertainty.
  For $\rho\geq60\mas$ we show the distribution of
  flux ratios by projected separation (middle) and the fraction with $f>0.6$
  as a function of RUWE (right).}
  \label{fig:separations}
\end{figure*}

For pairs with $\varpi/\sigma_\varpi>5$ the median projected separation is 55\,au
and the central 90\,\% span 12--265\,au (Fig.~\ref{fig:separations}). This is the peak of the
distribution for solar-type binaries \citep{DuquennoyMayor1991,Raghavan2010}. Among the targets at
$\rho\geq60\mas$ the share of nearly equal pairs ($f>0.6$) falls steeply with projected separation.

The selection distorts such fractions. It keeps 50\,\% of the control pairs with $f>0.6$ at 60--200\mas{} and
74\,\% of the others, because the multi-peak cut and the cut on $A_\mathrm{h}$ both remove nearly equal pairs. The RUWE cut does not. Such pairs
can have little photocentre motion, but few that we could detect hide at a low RUWE. A twin fraction should come from the control sample.

\subsection{Pairs with \gdr{} non-single-star solutions}
\label{sec:res_nss}

\paragraph{Orbits.}
We detect companions to more than half of the targets with spectroscopic
or eclipsing orbits. The fraction is much lower for astrometric orbits
(Table~\ref{tab:nss_types}). An astrometric orbit can
itself explain a large RUWE. In the other two groups a wider third star could
account for both the RUWE and the change in image shape. Such companions are common.
After correcting for incompleteness, \citet{Tokovinin2006}
estimated a tertiary fraction of $63\pm5$\,\% for solar-type spectroscopic binaries with periods of 1--30\,d.

\begin{table}
  \caption{Detected fraction of the targets by \gdr{} NSS orbital solution type.}
  \label{tab:nss_types}
  \centering
  \begin{tabular}{lrrr}
  \hline\hline
  NSS solution & $N$ & detected & \% \\
  \hline
  Orbital & 28224 & 501 & 1.8 \\
  OrbitalAlternative & 4462 & 857 & 19.2 \\
  OrbitalPoorlyConstrained & 3900 & 1 & 0.0 \\
  AstroSpectroSB1/SB2 & 13311 & 138 & 1.0 \\
  SB1 & 18139 & 11067 & 61.0 \\
  SB2 & 429 & 314 & 73.2 \\
  Eclipsing (incl. spectroscopic) & 1186 & 764 & 64.4 \\
  other & 94 & 6 & 6.4 \\
  no two-body orbit & 283985 & 209668 & 73.8 \\
  acceleration solution & 26866 & 4340 & 16.2 \\
  \hline
  \end{tabular}
  \tablefoot{Orbital and AstroSpectroSB1 hosts with $a(1+e) < 10$\mas{} are the in-sample nulls. Acceleration solutions (\texttt{nss\_acceleration\_astro}, all but five of type JerkColour) are counted separately.}
\end{table}

\paragraph{Photocentre accelerations.}

\begin{figure}
  \centering
  \includegraphics[width=\columnwidth]{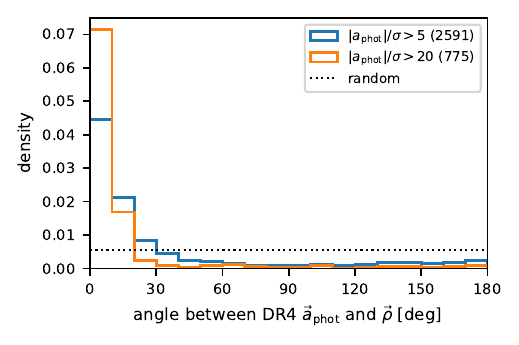}
  \caption{Angle between the DR4 photocentre acceleration and the direction
  to the fitted companion for $\rho\geq40\mas$. The two samples have acceleration
  significances above 5 and $20\sigma$. Zero means that the photocentre
  accelerates towards the companion.}
  \label{fig:nss_acc}
\end{figure}
We can check which side of the primary the companion lies on without fitting
a second orbit. When $B_\mathrm{m}>\beta$, the photocentre should accelerate
towards the companion (Eq.~\ref{eq:photo}). We take the position angle from the
shape of the images and the acceleration from the DR4 astrometric solution.
\citet{AnBrandt2026} made a similar test of DR3 accelerations with resolved WDS companions.

Of 26\,866 targets with an acceleration solution, only 4340 give detections, since the NSS processing accepts such solutions
mostly for undistorted images \citep[Appendix~B]{Arenou2026}. In the main sample, for $f<0.6$ and
accelerations above $20\sigma$, 89--97\,\% point within 30\degr{} of the companion
(Fig.~\ref{fig:nss_acc}). Random directions would give 17\,\%. The agreement weakens for nearly equal pairs,
as expected when the light and mass fractions are similar. Where we also fit an acceleration to the images, the two accelerations are nearly
antiparallel. The centroids thus confirm the position angles that we derive from the shape
of the images, for faint companions as well.

\paragraph{Wider companions.}
For 5\,\% of the main sample DR4 resolves a neighbour, typically at 29 times the fitted separation. Some may be hierarchical triples.
In a few cases the target is itself a secondary in a resolved pair.
Light from the brighter star is then a particular concern, and many of the fits beyond 400\mas{} are on such secondaries. We flag these
targets at all separations (\emph{dr4\_secondary}).

\subsection{Mass ratios and dynamical masses from photocentre orbits}
\label{sec:res_masses}

\begin{figure*}
  \centering
  \includegraphics[width=\textwidth]{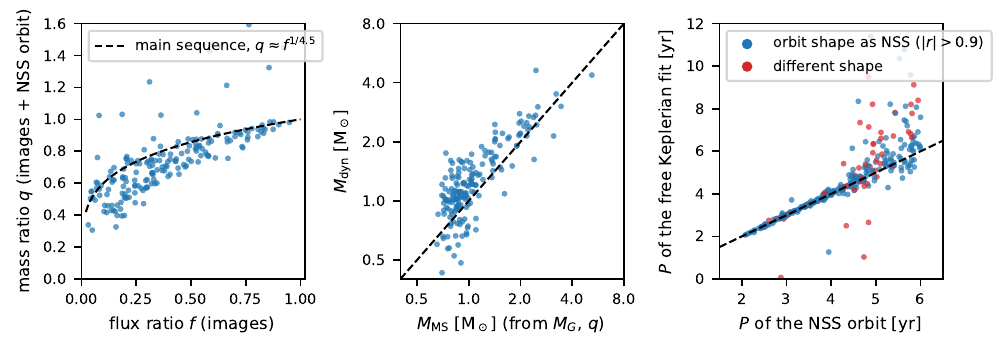}
  \caption{The left and middle panels use the 183 retained systems. The left panel compares mass
  ratio (labelled $q$ here) with flux ratio. The middle panel compares the dynamical
  mass with a main-sequence estimate where available. For all 297 detections the right panel shows how the period changes
  when we free the elements of a fit started at the NSS orbit. Twelve periods exceed 12 yr. Blue points pass
  the test of the period and the apparent orbit.}
  \label{fig:nss_orbits}
\end{figure*}

A photocentre orbit alone leaves a degeneracy between the mass and light fractions of the
companion \citep[e.g.][]{Wen2026}. \citet{PerezCouto2024} used stellar calibrations to infer
relative orbits and component masses from DR3 photocentre orbits. For pairs resolved by DR4,
\citet{Babusiaux2026} fitted orbits to the epoch astrometry of the two stars. Here the images
give the flux ratio and the angular scale of the relative orbit, while the photocentre orbit
supplies the period and shape. This gives mass ratios and total masses from \gaia{} data alone.

\paragraph{Do the images follow the DR4 orbit?}
\label{sec:calib_nss}
Of 449 targets with a DR4 astrometric period of 2--6\,yr and an estimated relative
semi-major axis of at least 40\mas, 297 are detected, 80 of them below 40\mas.
We first fixed the shape and timing of
the NSS orbit, taking J2017.5 as the origin of its periastron time. We fitted
the flux ratio and a scale $s=1/k$ to convert the photocentre orbit to a relative orbit
(Eq.~\ref{eq:photo}). In 79\,\% of the cases this track fits the images better than
constant acceleration. The scale is negative in nearly all of them, as expected for a
secondary contributing more mass than light.

We then freed the orbital elements. Starting
from the scaled NSS orbit, 65\,\% of the fits retain both the period to
within 10\,\% and a similar apparent orbit, meaning that the absolute normalised scalar
product of the two Thiele--Innes vectors exceeds 0.9 (allowing a reversal of the quadrant).
The fitted periods tend to run long beyond about 4.5\,yr (Fig.~\ref{fig:nss_orbits}). This is a test of
consistency with a known orbit.

A search from the images alone can miss a short period altogether. BAG~7, one of the pilot controls
(Appendix~\ref{sec:pilot}), completes nearly two revolutions during DR4. Putting
the companion on its published orbit reduces the image $\chi^2$ from 68\,419 to
3910. The two stars have left a clear record of their motion in the images.
Our catalogue search starts from a straight line or a parabola and misses that orbit.

\paragraph{Masses.}
From the 297 detections we keep those for which the scaled NSS orbit has a negative scale $s$, passes the $q<0.03$ cut and fits better than constant
acceleration, and for which the free fit passes both the period and apparent-orbit tests. The comparison with a single star alone would admit grossly discrepant orbits. The 183 systems that remain favour orbits with measurable
departures from constant acceleration.

The relative semi-major axis, NSS period and NSS parallax give a median total
mass of $1.20\,\mathrm{M}_\odot$ (10th to 90th percentiles 0.74--2.23).
The tests do not guarantee that the published elements fit as well as a free
orbit. Requiring this as well lowers the median by 4\,\%.

The centroid of a partly resolved pair departs from the centre of light by an amount that
depends on the projected separation \citep{Holl2023,ElBadryMock2024,Penoyre2026}.
This affects the mass ratio. We predict the departure by fitting a single-star profile to each simulated blend along the scaled orbit, and compare it with the DR4 epoch astrometry of 130 pairs.
The published positions show only $27\pm2\,\%$ of it, from 35\,\% for $f<0.3$ to 19\,\% for $f>0.5$. We therefore apply 30\,\% of the predicted departure. The full amount would lower the median mass ratio by 0.09.

We fit the resulting along-scan shifts with a multiple of the projected
relative orbit, solving simultaneously for two position offsets, two
proper motions and parallax. We hold the orbital elements fixed and use
equal weights for the retained CCD windows. This approximates the
astrometric solution, whose individual weights we do not use. The fitted
coefficient gives $\beta_\mathrm{eff}$ and hence
$B_\mathrm{m}=\beta_\mathrm{eff}-1/s$. Including the five astrometric
terms changes the inferred mass ratio by less than 0.03 in the retained sample.

The median mass ratio is 0.73, slightly below the $f^{1/4.5}$ expected for main-sequence stars (Fig.~\ref{fig:nss_orbits}).
The median dynamical mass is 1.19 times the rough main-sequence estimate from
$M_G$ and $q_\mathrm{M}$.
Both the angular semi-major axis and the parallax enter the mass to the third
power. We regard these masses as provisional.

\subsection{Using the catalogue}
\label{sec:use}

\paragraph{Positions.}
To compare a pair with an observation made between 2014 and 2020, evaluate the fitted track, linear
or quadratic (column \texttt{model}), at the epoch of that observation rather than taking the position at
the mean epoch (\texttt{tref}). For the SOAR pairs this halves the median difference (Sect.~\ref{sec:soar}).
If the observation disagrees, check how much worse the best fit in the opposite quadrant is
(\texttt{mirror\_dchi2\_win}). This matters most for fits with the \emph{poor\_fit} warning, which account
for many of the largest discrepancies with SOAR.

For faint companions also check the penalty of the best alternative fit (\texttt{alt\_dchi2\_win}). Where it was below 0.1 per window, a third of the detections in our injection tests had a wrong position or flux ratio, against 4\,\% of the others. The alternative itself is rarely the right solution.

Extrapolating the position beyond 2020 requires more care. The fit may have missed a short period (Sect.~\ref{sec:calib_nss}), and a small part of a long orbit can be fitted very well by
orbits of widely different periods (Appendix~\ref{app:kepler}).

\paragraph{Individual pairs.}
A single pair is useful without any correction for selection. Known visual binaries gain a position in
2014--2020, and HU~1320 shows that this can matter. The image also tells which star is brighter in $G$, which
removes the $180\degr$ ambiguity of many speckle orbits whenever the opposite quadrant fits clearly worse.
For new pairs we predict where a speckle observation should find the companion.

\paragraph{Populations.}
To count pairs in a population we need two probabilities. The first is the probability that
a pair enters the target list. The second is the probability that we recognise
it in the windows. The control sample measures the first among detectable pairs (Sect.~\ref{sec:control}).
Adding a companion to a window tests the second for the chosen hosts. It leaves
the original catalogue magnitude, RUWE and IPD measurements unchanged.

For example, adding a nearly equal companion can bring a star above the magnitude
limit and make it easy to recognise in the images. The same companion may leave
the RUWE small or produce two peaks often enough to exclude the star from our
list. We would start a study of such pairs with the random control sample and
measure recovery there as a function of contrast, separation and scan coverage.

The magnitude limit means that the range of projected separations differs between dwarfs and giants
and changes with distance. Unresolved third stars can also bias the flux ratio.

For solar-type dwarfs with $G<13$ the range 40--250\mas{} corresponds to about 5--125\,au. It lies between the
photocentre orbits \citep{Arenou2026} and resolved pairs \citep{Dsilva2026} of DR4, with
some overlap at both ends. With both probabilities measured, the three samples could give a single
separation distribution across a gap so far filled by interpolation between techniques with different
biases \citep{MoeDiStefano2017,DucheneKraus2013}. The same sample could show how the anticorrelation
of binary fraction with metallicity weakens with separation \citep{ElBadryRix2019}.
Pairs with a wider resolved neighbour or a close spectroscopic orbit (Sect.~\ref{sec:res_nss}) are
candidate hierarchical triples, which are common among solar-type stars \citep{Tokovinin2010,Tokovinin2018}.
Companions at these separations also suppress planet occurrence \citep{Kraus2016,MoeKratter2021}.

\paragraph{Variable stars.}
The images also show which star of a pair varies, which the photometry of the blend cannot. With position and motion
held at their catalogue values, the flux ratio can be fitted to each transit separately, with a typical scatter of 3\,\%
for pairs with $\rho\approx135\mas$ and $f\approx0.23$. We have not searched the catalogue for such cases.

\paragraph{Blends.}
The catalogue also shows which DR4 sources are blends. Their parallaxes, pseudocolours, astrophysical
parameters and radial velocities were derived for a single star and should be used with care.
Even when DR4 resolves a pair, it can assign the light of both stars to one of them.
We estimate that this makes the published $G$ too bright by more than 0.1\,mag for 3.7 million
stars with $G<19$. For pairs closer than 0.4\arcsec{} we prefer the raw magnitudes for flux
ratios (Appendix~\ref{app:dr4pairs}).

\section{Luminous companions of planet candidates}
\label{sec:planets}

\begin{figure*}
  \centering
  \includegraphics[width=\textwidth]{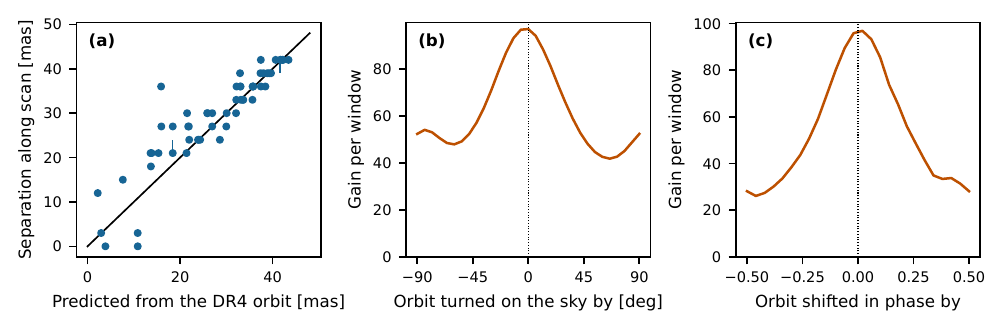}
  \caption{A planet candidate that is a pair of stars, \gdr{} 610387184306604160 ($G=13.3$). Its spectrum shows two sets of lines \citep{Petigura2026}. (a) Separation along scan in each of its 56 transits, measured
  from the shape of the image, against that predicted by the photocentre orbit of DR4 scaled to a largest separation of 48\mas. The scale and the flux ratio are the only free parameters. (b, c) Gain in $\chi^2$ per window over a single star when we turn this orbit on
  the sky or shift it in time.}
  \label{fig:candidate}
\end{figure*}

A pair of nearly equal stars can pose as a star with a planet, because its photocentre hardly moves (Sect.~\ref{sec:intro}).
The images can tell the two apart: a second star broadens them, a planet does not. For a planet candidate we even know where to look, since the
DR4 photocentre orbit predicts when and in which scan directions the image should broaden. This lets us find pairs well below 40\mas{} (Fig.~\ref{fig:candidate}).
With the extension of the LSF to $G=19.5$ (Sect.~\ref{sec:lsf}), we can also test candidates well beyond the magnitude limit of our catalogue.

\subsection{The test}
\label{sec:candtest}

If the companion is a star, its orbit around the primary is a scaled copy of the photocentre orbit, possibly reversed on the sky
(Eq.~\ref{eq:photo}). We therefore keep the DR4 orbit and fit only its scale and the flux ratio to the images. We did this for the 6108 sources in the DR4 exoplanet
catalogue that have a photocentre orbit and at least 100 usable windows.

We flag a candidate as a pair of stars if it passes three cuts:
\begin{itemize}
\item Gain: the pair fits better than a single star, by more than 0.25 in $\chi^2$ per window.
\item Orbit: the broadening follows the DR4 orbit. Of 18 alternative orbits, rotated on the sky or shifted in phase, at most three fit as well.
\item Size: the maximum projected separation agrees within a factor of 1.5 with that expected for two similar stars of this combined brightness, period and parallax.
\end{itemize}

Injected pairs show where the test works. It recovers 73--83\,\% of them at maximum projected separations of 16--20\mas{} and over 95\,\% at 20--80\mas, but hardly any below 12\mas. We therefore quote shares only for candidates with an expected separation above 16\mas.
Appendix~\ref{app:candtest} gives the details.

\subsection{How many candidates are pairs of stars?}
\label{sec:candshare}

\begin{figure*}
  \centering
  \includegraphics[width=\textwidth]{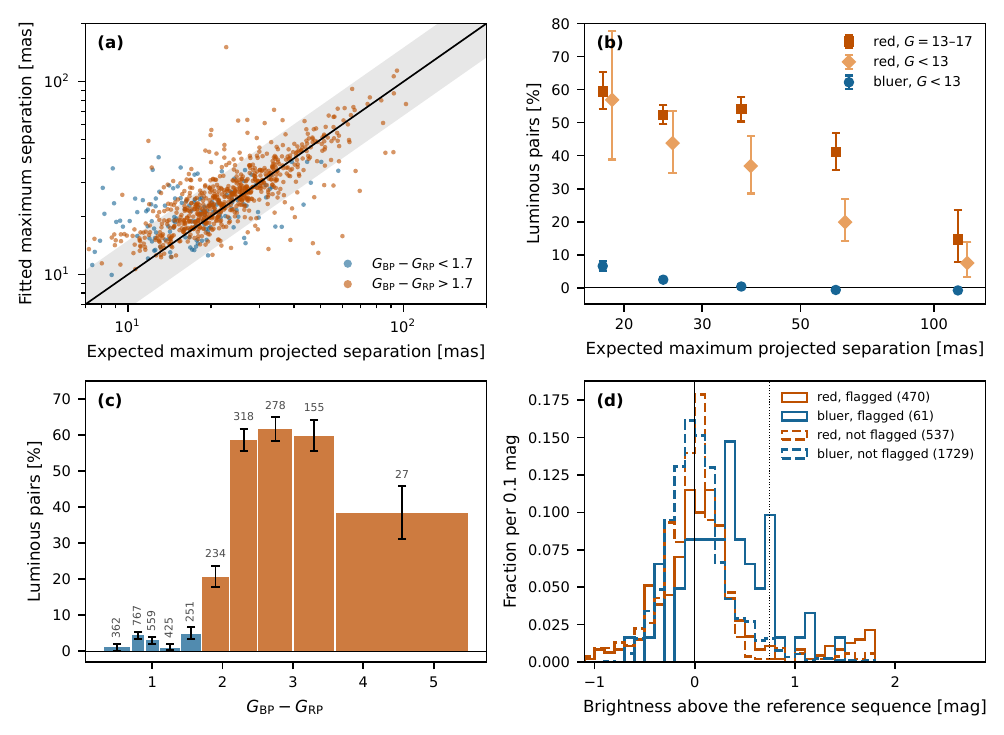}
  \caption{Luminous companions of planet candidates, excluding candidate white dwarfs. (a) Fitted and expected maximum projected separations for candidates passing the gain and orbit tests. The band marks a factor of 1.5. (b) Fraction of luminous pairs, corrected for
  completeness and false alarms, by expected separation. (c) The same by colour for $G<17$ and expected separations above 16\mas, with the number of candidates tested. (d) Brightness relative to the median of candidates of the same colour with gain below 0.1 per window. The
  dotted line marks two equal stars. Error bars show 68\,\% counting errors.}
  \label{fig:candidates}
\end{figure*}

\begin{table}
  \caption{Luminous pairs among the planet candidates, excluding candidate white dwarfs.}
  \label{tab:planets}
  \centering
  \small
  \begin{tabular}{lrrr@{$\,\pm\,$}l}
  \hline\hline
  Selection & Tested & Flagged & \multicolumn{2}{c}{Share [\%]} \\
  \hline
  \multicolumn{5}{l}{\emph{$G_\mathrm{BP}-G_\mathrm{RP}<1.7$, $G<13$}} \\
  All & 2237 & 67 & 2.4 & 0.6 \\
  \quad ExoProba & 1165 & 28 & 1.8 & 0.7 \\
  \quad ExoProba and PDark & 502 & 4 & 0.2 & 0.7 \\
  \quad LowmassProba & 434 & 30 & 7.3 & 1.6 \\
  \multicolumn{5}{l}{\emph{$G_\mathrm{BP}-G_\mathrm{RP}<1.7$, $13<G<17$}} \\
  All & 144 & 8 & 6 & 2 \\
  \multicolumn{5}{l}{\emph{$G_\mathrm{BP}-G_\mathrm{RP}>1.7$, $G<13$}} \\
  All & 137 & 38 & 30 & 4 \\
  \multicolumn{5}{l}{\emph{$G_\mathrm{BP}-G_\mathrm{RP}>1.7$, $13<G<17$}} \\
  All & 875 & 435 & 53 & 2 \\
  \quad ExoProba & 747 & 390 & 55 & 2 \\
  \quad ExoProba and PDark & 31 & 3 & 14 & 6 \\
  \quad LowmassProba & 46 & 8 & 21 & 6 \\
  \hline
  \end{tabular}
  \tablefoot{Expected maximum projected separation above 16\mas. We correct for completeness in bins of separation and for false alarms (1.1\,\% for the first group and 0.4--1.0\,\% for the others). Both groups at $13<G<17$ use the calibration from red stars.
  Errors include counting uncertainty only. The selections are distinct entries in \texttt{origin}. ExoProba and LowmassProba rest on the probability of a dark companion below 20 and 80 Jupiter masses \citep{Sozzetti2026}, PDark on a separate estimate of whether the companion is dark \citep{Segransan2026}. Totals include other entries.}
\end{table}

More than half of the candidates around faint red stars are pairs, but few of those around brighter, bluer stars (Table~\ref{tab:planets}, Fig.~\ref{fig:candidates}).
For $G_\mathrm{BP}-G_\mathrm{RP}>1.7$ and $13<G<17$ we flag 435 of the 875 candidates with an expected separation above 16\mas. Corrected for completeness and false alarms, the share is
$53\pm2\,\%$. For bluer stars at $G<13$ it is $2.4\pm0.6\,\%$. Other choices of the cuts give 50--57\,\% and 1.9--2.6\,\%. These numbers leave out the candidate white dwarfs
(Sect.~\ref{sec:candwd}). At all separations and colours together we flag 707 candidates.

The share also depends on how a candidate was selected. All three main selections in Table~\ref{tab:planets} estimate from the colour and brightness of the source whether the companion is dark.
Among the bluer stars at $G<13$ we find a share of 7\,\% for LowmassProba, which allows companions of up to 80 Jupiter masses. Where ExoProba and PDark agree, we flag no more than the expected false alarms.

Spectroscopy supports the test. Of the 100 candidates with a published classification \citep{Stefansson2025,Kalinowski2026,Petigura2026}, 82 have an expected separation above 16\mas.
We flag 34 of the 36 double-lined stars among them, but only two of the 39 single-lined ones and none of the seven with a confirmed substellar companion (all seven have $G<13$).
For Gaia-ASOI-07016, one of the two double-lined stars we miss, the images alone recover the DR4 period to within a day,
but seven of the 18 alternative orbits fit at least as well as that of DR4.
The two flagged single-lined stars remain open cases. Gaia-ASOI-00016 has variable line profiles suggestive of a
binary, and the spectra of Gaia-ASOI-00049 cover too little of the orbit to rule one out \citep{Kalinowski2026}.

\subsection{When the images disagree with the DR4 orbit}
\label{sec:candwrong}

Our test follows the companion along the DR4 orbit, so it misses pairs for which that orbit is wrong. To find them we drop the
orbit and let the companion move freely. Of the 440 red candidates at $13<G<17$ that we did not flag (Table~\ref{tab:planets}), 69 then show a strong companion.

Is it the companion that DR4 detected? If so, it moves the photocentre itself, the candidate is a pair of stars and the DR4 orbit is wrong.
If not, it is a third star, and the DR4 orbit belongs to a closer binary or a planet.

The two cases can be told apart by fitting the images and the epoch astrometry together (Appendix~\ref{app:candtwo}). For a pair, one orbit explains both.
For a third star, the astrometry needs a second, inner orbit. One orbit is enough for 55 of the 69 stars. It is also enough for 37 of 40 control pairs, but
for only 14 of 207 simulated triples, so we count the 55 as pairs. Five other stars clearly need a second orbit, and nine remain undecided.

In 54 of the 55 pairs the joint fit favours a longer period than DR4. DR4 thus seems to have taken part of a long orbit for a complete shorter one. In 52 pairs the
fitted period exceeds the observing span, so its value is poorly determined.

With these pairs the estimated share among the red candidates at $13<G<17$ rises from 53 to 59\,\% (57--62\,\% from counting errors). The 53\,\% already include a correction
for missed pairs. If as many as possible of the 55 are among those, the share is 57\,\%.

\begin{figure*}
  \centering
  \includegraphics[width=\textwidth]{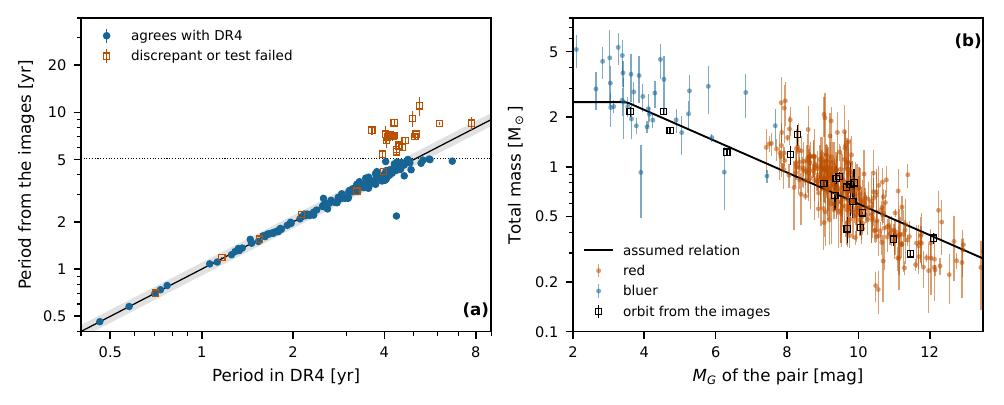}
  \caption{Orbits of the pairs among the planet candidates. (a) Period from the images alone against that of DR4. The band marks 10\,\%, the dotted line the typical time span of the images. Filled circles: well-determined fits that agree with the DR4 orbit. Open squares: orbits found in the images
  of flagged stars that disagree with the DR4 orbit and of stars that failed our test. (b) Total mass of the well-determined orbits, without candidate white dwarfs, against the absolute magnitude of the pair, with the relation assumed in the test.}
  \label{fig:candidate_orbits}
\end{figure*}

\subsection{Orbits and masses}
\label{sec:candorbits}

For a pair, the images give the size of the relative orbit and hence the total mass of the two stars. We fit all orbital elements of the 707 flagged candidates to the images, using the DR4
elements and their covariance as a prior. In injection tests this recovers the semi-major axis to 7\,\% at $G<13$ and 12\,\% at $13<G<17$ (Appendix~\ref{app:candorbits}).

We set aside 49 stars whose orbits disagree with DR4, and a further 37 whose companions are fainter than expected for two main-sequence stars with so little photocentre motion.
Of the 621 remaining orbits, 355 are well determined. Their median mass is 1.10 times that expected from the adopted mass--luminosity relation (Fig.~\ref{fig:candidate_orbits}b).
This is a weak test of the relation because the flag already demands a similar orbital size.

The images can also give the orbit without the help of DR4. For 134 of the flagged pairs they determine it well, and in 124 of these the period agrees with DR4 within 10\,\%.
We then searched for orbits where the images and DR4 disagree: among the 49 stars set aside and among 81 unflagged ones with a strong companion (Appendix~\ref{app:candblind}). We found 27.
In 21 of them the period is more than 10\,\% longer than in DR4, reaching 11\,yr where DR4 mostly gives 4--5\,yr (Fig.~\ref{fig:candidate_orbits}a). As in Sect.~\ref{sec:candwrong},
the DR4 periods seem to be too short.

\subsection{White dwarfs and black holes}
\label{sec:candwd}

Thirteen candidates lie on the white-dwarf sequence, so a pair there should consist of two white dwarfs. Five of them pass the test. Three are bluer than nearly all stars that define our LSF, so we cannot exclude calibration errors. The other two are candidate double white dwarfs with nearly equal light.
Gaia-ASOI-02560 (\gdr{} 2055988582479610240), for which \citet{Sozzetti2026} could not exclude a second white dwarf, has a total mass of $1.93\pm0.14\,\mathrm{M}_\odot$. Gaia-ASOI-03036 (\gdr{} 2707796667595813248) has $1.74\pm0.07\,\mathrm{M}_\odot$,
but its period of 7.2\,yr is longer than the data and disagrees with the 4.2\,yr of DR4.
\citet{Mitchell2026} first identified two luminous components in the epoch images of
this source, LP~579-33, and obtained a period of 7.1\,yr.

For the black-hole candidates of DR4 the question is the reverse: their companions should be dark. Most of the predicted orbits are too small for our test. On the widest, that of Gaia~BH26, we see no light
from the companion, which must be fainter than $f=0.016$ if the DR4 orbit is right. Nor did we find a convincing further star at 40--250\mas{} from any of the 126 candidates.
\citet{Shahaf2026bh} combined the epoch images with a resolved \emph{Euclid} image to measure
the relative motion of a companion 358\mas{} from Gaia~BH42.

\section{Conclusions}
\label{sec:conclusions}

The public \gdr{} epoch images are enough to measure binaries that \gaia{} does not resolve. The image of a
pair at 40--250\mas{} changes its width with scan angle, and an LSF built from single stars observed with the same
instrument describes the profile well enough to turn this change into a separation, position angle, flux ratio
and relative motion. No transit needs to show a second peak. The method fills the gap between the photocentre orbits
and the resolved pairs of DR4, across the peak of the separation distribution of solar-type binaries.

Our main findings are the following.
\begin{itemize}
\item Of 353\,837 stars with $G<13$ selected for poor astrometry and scan-angle dependent image shapes,
  208\,524 have a companion at 40--250\mas{} and 14\,792 a closer one. If the false-alarm rates of stars with small
  astrometric orbits apply to the other targets, fewer than 1\,\% of the former and about 4\,\% of the latter are false.
\item The relative positions agree with 468 speckle measurements to a median of 3.5\mas, with 13 visual orbits to
  2.1\mas{} and with 71 pairs resolved by DR4 to 0.5\mas. Magnitude differences of the DR4 pairs agree to 0.01\,mag. Below 40\mas{}
  the positions are good only to 10--15\mas.
\item Independent \gaia{} data confirm the geometry. Significant DR4 photocentre accelerations point towards the
  fitted companion, and fitted relative accelerations point back towards the primary. For short-period systems the
  images follow the published photocentre orbits and give mass ratios and provisional dynamical masses from \gaia{}
  data alone.
\item The most reliable measurements are the relative position at the mean epoch and the flux ratio.
  Motions of faint companions are often poorly constrained. For long-period binaries the 5.5 years of
  observations cover too short an arc to determine the period. For short-period binaries our search
  can miss even a complete revolution.
\item The target selection keeps 72\,\% of the pairs we can detect at 40--200\mas{} but only 16\,\% at 200--250\mas,
  and loses nearly equal pairs preferentially. Population studies, twin fractions in particular, should start from the
  random control sample, which we fitted in the same way.
\item About 59\,\% of the DR4 planet candidates around red stars at $13<G<17$ are pairs of stars, against 2.4\,\% around bluer stars at $G<13$, where the expected separation is large enough to test.
For about a tenth of the red pairs the images and the epoch astrometry favour an orbit longer than the one in DR4.
\end{itemize}

We release the fits of all targets and control stars, non-detections included, so that readers can choose their own
detection threshold. The LSF libraries allow pixel-level work on stars brighter than $G=19.5$ until the DPAC
calibration appears with DR5. With 10.5 years of data, DR5 will also extend the arcs, settle many of the orbits that
are now degenerate, and test our empirical calibration.

The method could be run on all of the roughly 0.8~billion stars with one-dimensional windows at $13<G<19.5$. This exceeds our storage, computing power and bandwidth, but we encourage a data centre that hosts the
epoch images to try it, after calibrating the false alarms in crowded fields.
\section{Data and code release}
\label{sec:release}

The catalogue explorer is at \url{https://www.astro.uu.se/gaia-dr4-binaries/}.
For each source it shows the relative track and the residuals of the single-star
and pair fits on the same scale. The target and control tables include the
classification, flags, $q$, and the parameters and errors of both motion models.
The catalogue, saved fits and code for this analysis are archived at
\url{https://doi.org/10.5281/zenodo.25717994}. The development repository
is at \url{https://github.com/ivh/gaia-binaries}.

The release includes the three LSF libraries, the tables of tested planet candidates and of the orbits of the pairs among them, the $q$-value map,
the input lists and cross-matches, the validation samples and the saved fits.
The libraries are FITS tables with a short reader that needs only numpy and astropy.
The catalogue tables are supplied in Parquet, FITS and CSV formats. The epoch
images are distributed separately, from a mirror at \url{https://www.astro.uu.se/gaia-dr4-binaries/images/},
with the DZA mirror as fallback. It holds 423\,161 files (453\,GB), counting the 3548 stars common to both
samples once.
We retain the 11 columns used by
the fits, grouped by HEALPix tile. The images retain the ESA/\gaia{}/DPAC
credit and the CC BY-NC 3.0 IGO licence.

We have made it deliberately easy to check this work, at whatever effort a reader is willing to spend.
\begin{itemize}
\item With a browser: the website shows the data and both fits for any star, detected or not.
\item With a laptop: \texttt{reproduce.py -{}-sample 100} with
\texttt{-{}-seed 20261218 -{}-fetch} draws 100 random targets, downloads their images (about 1\,MB each), repeats
the fits and shows the residuals. The reader chooses the number and the seed, and so the stars.
\item From the saved fits: \texttt{reproduce.py -{}-paper} rebuilds both catalogues, the detection rule, the test of the false-discovery rate and
the figures of the results, without downloading any images.
\item With a computing server: \texttt{reproduce.py -{}-all} repeats the catalogue fits (Table~\ref{tab:compute}). Without the compiled
profiler (\texttt{fit\_native.py}) it takes seven times longer.
\end{itemize}
The last three compare their results with the catalogue column by column.
On a laptop with a different processor architecture from the server we
refitted the 100 targets drawn with the seed above, using the mirrored
images, the default search and the compiled profiler. All retained their class, motion model
and warnings. No position of the 58 pairs among them changed by more than $10^{-4}$\mas.

On the same laptop we rebuilt both catalogues from the saved fits.
All columns agreed for all 353\,837 targets and 72\,872 control stars,
with relative and absolute tolerances of $10^{-6}$ and $10^{-7}$ for
floating-point values. The results tables and the five-fold null test
gave the same numerical summaries.

The version history starts on 2026 December 6. The repository also holds
the edited logs of all sessions with the AI agents, from December 4 on (Sect.~\ref{sec:ai}). Appendix~\ref{app:history} records the principal
changes to the analysis.
\section{Use of AI}
\label{sec:ai}

The project began in a discussion between the author and Claude Opus 5.5
\citep{OpusCard2026} about what could be done with the newly released \gdr{}.
After reading the first papers by the \gaia{} consortium, Claude made several
suggestions, with this project coming out on top.

Working through Claude Code with access to local files and shell commands,
Claude Opus developed most of the method, wrote and ran the analysis code,
proposed many of the tests and produced the figures and tables. The author
directed the work loosely, pointing out inconsistencies in early figures
and keeping each step small.

This project lends itself particularly well to this mode of working. The
physical principle is simple, the implementation laborious, and much of the
result can be checked independently. Known binaries provide external calibrators.
In many cases the companion is visible by eye in the residuals of the single-star
fit (Figs.~\ref{fig:gallery} and~\ref{fig:breakdown}).

By helping to write the reproduction scripts (Sect.~\ref{sec:release}),
the agents made their own work easier to check independently. Readers can
choose stars at random and repeat the fits from the epoch images. Starting from the saved
fits, the scripts rebuild both catalogues and regenerate the catalogue and
validation figures. They automatically compare every catalogue column and
the numerical summaries with the published release. The agents did most of
the work of documenting, packaging and testing the analysis. For a side
project of this size we could not have afforded it without them.

In separate sessions the author asked Claude to find fault with the analysis
and to check that the code implements the method described here and produces
the numbers quoted in the text. OpenAI Codex with Astra 6.3 \citep{AstraCard2026}
also reviewed the methods, code and saved results and edited the manuscript.
It wrote the compiled profiler that made the fits five times faster with
identical results (Sect.~\ref{sec:impl}).

The reviews found serious errors. In some cases the fitter had kept the
worse of two solutions. Correcting this required about 47\,700 new fits
(Appendix~\ref{app:converge}). Astra found unconstrained spline coefficients
in the LSF wings, requiring a refit of the entire sample (Appendix~\ref{app:wings}).
The reviews also exposed an overstated orbit test.

One problem escaped every review. The outlying transit in Fig.~\ref{fig:concept}
led us to discover that we had failed to reject some unusable windows
(Appendix~\ref{app:windows}). The author first noticed several other problems
in the plots.

Nor did any review notice that the first LSF ignored the charge. This came to light when the author asked whether the PSF of DPAC could be recovered from the DR4 residual
images. Claude and Astra examined the question separately. Astra found the dependence on the position on the CCD, Claude that on the charge (Appendix~\ref{app:v1}).

The author works on instrumentation and data reduction and judged the analysis
by its plots, tests and plausibility without checking the code line by line.
The literature on binary stars was the hardest part for the author to assess.
In separate sessions Claude and Astra checked whether each citation supports
the claim made here.

AI also wrote much of the text. The author directed the rewrites and edited
the final text for readability. The release includes the paper source, its
full revision history and the logs of all sessions. Prompts and replies are
unedited, tool calls condensed and third-party names removed. We did not
track token use in detail. For both agents together we estimate the equivalent
of about three weeks of a Claude Team Standard seat.

For version 2 of 2026 December 31, the agent models used were Claude Opus 5.6 and Astra
6.3. The mode of work with several sessions checking on each other's results remained unchanged.
The additional token usage amounts to roughly another week's worth each of a Claude Pro
and ChatGPT Plus subscription, bringing the total up to five. The code repository again
holds the transcripts of the sessions.

The author has found no reason to doubt the results within the limitations stated above, and takes
responsibility for the contents of the paper.

\begin{acknowledgements} This work has made use of data from the European Space Agency (ESA) mission
\gaia{} \citep{GaiaMission2016} (\url{https://www.cosmos.esa.int/gaia}), processed by the \gaia{}
Data Processing and Analysis Consortium (DPAC,
\url{https://www.cosmos.esa.int/web/gaia/dpac/consortium}). Funding for the DPAC has been provided
by national institutions, in particular the institutions participating in the \gaia{} Multilateral
Agreement. We thank the Deutsches Zentrum f\"ur Astrophysik (DZA) for its mirror of \gdr{}
(\url{https://gaia.dzastro.de/}), from which we obtained the epoch images and epoch astrometry.
Particular thanks to Thomas Nordlander for providing the computational resources for the first
version, and to Oleg
Kochukhov, Ulrike Heiter and Andreas Korn for early feedback. Furthermore, we acknowledge private
communication with Ethan Mitchell that helped trigger the extension to fainter targets.
This research has made use of the Washington Double Star Catalog and the Sixth Catalog of Orbits of
Visual Binary Stars maintained at the U.S.\ Naval Observatory. This research has made use of the
VizieR catalogue access tool, CDS, Strasbourg, France. \end{acknowledgements}

\bibliographystyle{aa}
\bibliography{gaia_pairs}

\begin{thebibliography}{69}
\expandafter\ifx\csname natexlab\endcsname\relax\def\natexlab#1{#1}\fi

\bibitem[{{An} \& {Brandt}(2026)}]{AnBrandt2026}
{An}, Q. \& {Brandt}, T.~D. 2026, arXiv e-prints, arXiv:2611.28969

\bibitem[{{Anthropic}(2026)}]{OpusCard2026}
{Anthropic}. 2026, {System Card: Claude Opus 5.5}, 2026 September 22,
  \url{https://www.anthropic.com/claude-opus-5-5-system-card}; not in ADS

\bibitem[{{Arenou} {et~al.}(2026){Arenou}, {Panuzzo}, {Leclerc}, {Halbwachs},
  {Faes}, {Roux}, {Bastian}, {Gavras}, {Steidelm{\"u}ller}, {Klioner},
  {Gerlach}, {Geyer}, {Hern{\'a}ndez}, {Ramos-Lerate}, {Babusiaux}, {Delisle},
  {Holl}, {Sahlmann}, {S{\'e}gransan}, {Damerdji}, {Bauchet},
  {Cassam-Chena{\"\i}}, {Teyssier}, {Barbier}, {Mohamed}, {Polidoro}, \&
  {Pourbaix}}]{Arenou2026}
{Arenou}, F., {Panuzzo}, P., {Leclerc}, N., {et~al.} 2026, arXiv e-prints,
  arXiv:2612.04623

\bibitem[{{Arenou} \& {S{\"o}derhjelm}(2005)}]{Arenou2005}
{Arenou}, F. \& {S{\"o}derhjelm}, S. 2005, in ESA Special Publication, Vol.
  576, The Three-Dimensional Universe with Gaia, ed. C.~{Turon}, K.~S.
  {O'Flaherty}, \& M.~A.~C. {Perryman}, 557

\bibitem[{{Belokurov} {et~al.}(2020){Belokurov}, {Penoyre}, {Oh}, {Iorio},
  {Hodgkin}, {Evans}, {Everall}, {Koposov}, {Tout}, {Izzard}, {Clarke}, \&
  {Brown}}]{Belokurov2020}
{Belokurov}, V., {Penoyre}, Z., {Oh}, S., {et~al.} 2020, \mnras, 496, 1922

\bibitem[{{Chulkov} {et~al.}(2026){Chulkov}, {Strakhov}, {Safonov},
  {Dyachenko}, {Butorina}, \& {Beskakotov}}]{Chulkov2026}
{Chulkov}, D., {Strakhov}, I.~A., {Safonov}, B., {et~al.} 2026, arXiv e-prints,
  arXiv:2611.19048

\bibitem[{{Docobo} {et~al.}(2024){Docobo}, {Campo}, {G{\'o}mez}, {Costas}, \&
  {Piccotti}}]{Docobo2024}
{Docobo}, J.~A., {Campo}, P.~P., {G{\'o}mez}, J., {Costas}, A., \& {Piccotti},
  L. 2024, {New orbits}, IAU Commission G1, Double Stars Information Circular
  No. 213,
  \url{https://assets.usc.gal/sites/default/files/paragraphs/links/2025-05/cir213.pdf};
  not in ADS

\bibitem[{{Dsilva} {et~al.}(2026){Dsilva}, {Jorissen}, {Sadowski}, {Siopis},
  {Sahlmann}, {Mora}, {Arenou}, {Babusiaux}, {Gavras}, {Bastian}, {Leclerc},
  {Holl}, \& {Panuzzo}}]{Dsilva2026}
{Dsilva}, K., {Jorissen}, A., {Sadowski}, G., {et~al.} 2026, arXiv e-prints,
  arXiv:2612.05719

\bibitem[{{Duch{\^e}ne} \& {Kraus}(2013)}]{DucheneKraus2013}
{Duch{\^e}ne}, G. \& {Kraus}, A. 2013, \araa, 51, 269

\bibitem[{{Duquennoy} \& {Mayor}(1991)}]{DuquennoyMayor1991}
{Duquennoy}, A. \& {Mayor}, M. 1991, \aap, 248, 485

\bibitem[{{El-Badry}(2024)}]{ElBadry2024}
{El-Badry}, K. 2024, \nar, 98, 101694

\bibitem[{{El-Badry} {et~al.}(2024){El-Badry}, {Lam}, {Holl}, {Halbwachs},
  {Rix}, {Mazeh}, \& {Shahaf}}]{ElBadryMock2024}
{El-Badry}, K., {Lam}, C., {Holl}, B., {et~al.} 2024, The Open Journal of
  Astrophysics, 7, 100

\bibitem[{{El-Badry} \& {Rix}(2019)}]{ElBadryRix2019}
{El-Badry}, K. \& {Rix}, H.-W. 2019, \mnras, 482, L139

\bibitem[{{El-Badry} {et~al.}(2021){El-Badry}, {Rix}, \&
  {Heintz}}]{ElBadry2021}
{El-Badry}, K., {Rix}, H.-W., \& {Heintz}, T.~M. 2021, \mnras, 506, 2269

\bibitem[{{El-Badry} {et~al.}(2026){El-Badry}, {Rix}, {Lam}, {Yamaguchi},
  {Shariat}, {Betancourt}, {Burdge}, {Gull}, {Lu}, {Mahy}, {Mazeh}, {Mo},
  {M{\"u}ller-Horn}, {Nagarajan}, {Pennell}, {Rowan}, {Shahaf}, \&
  {Stoop}}]{ElBadry2026}
{El-Badry}, K., {Rix}, H.-W., {Lam}, C.~Y., {et~al.} 2026, arXiv e-prints,
  arXiv:2612.30798

\bibitem[{{El-Badry} {et~al.}(2019){El-Badry}, {Rix}, {Tian}, {Duch{\^e}ne}, \&
  {Moe}}]{ElBadry2019}
{El-Badry}, K., {Rix}, H.-W., {Tian}, H., {Duch{\^e}ne}, G., \& {Moe}, M. 2019,
  \mnras, 489, 5822

\bibitem[{{Fabricius} {et~al.}(2026){Fabricius}, {Babusiaux}, {Luri},
  {Manteiga}, {Muraveva}, {Reyl{\'e}}, {Spoto}, {Vallenari}, {Anders},
  {Antoja}, {Arenou}, {Boeche}, {Bossini}, {Busso}, {Carrasco}, {Figueras},
  {Garcia-Serrano}, {Garofalo}, {Jim{\'e}nez-Arranz}, {Jordi}, {Kallimanis},
  {Lecoutre}, {Masip}, {Mohandasan}, {Monti}, {Ramos}, {Robin},
  {Romero-G{\'o}mez}, {Sairam}, {Sch{\"o}lch}, {Semczuk}, {Weiler}, \&
  {{\v{Z}}upi{\'c}}}]{Fabricius2026}
{Fabricius}, C., {Babusiaux}, C., {Luri}, X., {et~al.} 2026, arXiv e-prints,
  arXiv:2612.02792

\bibitem[{{Fabricius} {et~al.}(2021){Fabricius}, {Luri}, {Arenou}, {Babusiaux},
  {Helmi}, {Muraveva}, {Reyl{\'e}}, {Spoto}, {Vallenari}, {Antoja}, {Balbinot},
  {Barache}, {Bauchet}, {Bragaglia}, {Busonero}, {Cantat-Gaudin}, {Carrasco},
  {Diakit{\'e}}, {Fabrizio}, {Figueras}, {Garcia-Gutierrez}, {Garofalo},
  {Jordi}, {Kervella}, {Khanna}, {Leclerc}, {Licata}, {Lambert}, {Marrese},
  {Masip}, {Ramos}, {Robichon}, {Robin}, {Romero-G{\'o}mez}, {Rubele}, \&
  {Weiler}}]{Fabricius2021}
{Fabricius}, C., {Luri}, X., {Arenou}, F., {et~al.} 2021, \aap, 649, A5

\bibitem[{{Gaia Collaboration} {et~al.}(2026{\natexlab{a}}){Gaia
  Collaboration}, {Brown}, {Vallenari}, {Sahlmann}, {de Bruijne}, {Prusti},
  {Arenou}, {Babusiaux}, {Bakker}, {Barbier}, \& et~al.}]{GaiaBrown2026}
{Gaia Collaboration}, {Brown}, A.~G.~A., {Vallenari}, A., {et~al.}
  2026{\natexlab{a}}, arXiv e-prints, arXiv:2612.06191

\bibitem[{{Gaia Collaboration} {et~al.}(2026{\natexlab{b}}){Gaia
  Collaboration}, {Gaia Collaboration}, {Babusiaux}, {Jorissen}, {Dsilva},
  {Gavras}, {Damerdji}, {Siopis}, {Portell}, {Sadowski}, {Arenou}, {Barstow},
  {Creevey}, {Delisle}, {Gosset}, {Holl}, {Mazeh}, {Panuzzo}, {Sozzetti},
  {Brown}, {Vallenari}, {Sahlmann}, {de Bruijne}, {Prusti}, {Bakker},
  {Barbier}, {Biermann}, {Ducourant}, {Evans}, {Eyer}, {Jordi}, {Klioner},
  {Lammers}, {Lindegren}, {Luri}, {Mignard}, {Randich}, {Sartoretti},
  {Smiljanic}, {Tanga}, {Teyssier}, {Walton}, {Aerts}, {Bailer-Jones},
  {Bastian}, {Cropper}, {Drimmel}, {Hutton}, {Jansen}, {Katz}, {Lattanzi},
  {Nicolas}, {Soubiran}, {Th{\'e}venin}, {van Leeuwen}, {Andrae}, {Audard},
  {Blomme}, {Casta{\~n}eda}, {De Angeli}, {Fabricius}, {Fouesneau},
  {Fr{\'e}mat}, {Galluccio}, {Guerrier}, {Heiter}, {Masana}, {Messineo},
  {Nienartowicz}, {Pailler}, {Roux}, {Seabroke}, {Sordo}, {Gracia-Abril},
  {Mora}, {Altmann}, {Benson}, {Berthier}, {Burgess}, {Busonero}, {Busso},
  {C{\'a}novas}, {Carrasco}, {Carry}, {Cellino}, {Cheek}, {Clementini},
  {Davidson}, {de Teodoro}, {Delchambre}, {Dell'Oro}, {Fraile Garcia},
  {Garabato}, {Garc{\'\i}a-Lario}, {Garralda Torres}, {Haigron}, {Hambly},
  {Harrison}, {Hatzidimitriou}, {Hern{\'a}ndez}, {Hodgkin}, {Jamal}, {Jevardat
  de Fombelle}, {Jordan}, {Krone-Martins}, {Lanzafame}, {Lobel}, {L{\"o}ffler},
  {Lorca}, {Marchal}, {Marrese}, {Moitinho}, {Montegriffo}, {Muinonen},
  {Nu{\~n}ez Campos}, {Oreshina-Slezak}, {Osborne}, {Pancino}, {Pauwels},
  {Recio-Blanco}, {Riello}, {Robin}, {Roegiers}, {Sarro}, {Smith}, {Utrilla},
  {Weingrill}, {Zhao}, {Abbas}, {{\'A}brah{\'a}m}, {Abreu Aramburu}, {Ahmed},
  {Akhmetov}, {Alessi}, {Almeida}, {Altavilla}, {{\'A}lvarez}, {Anders},
  {Anderson}, {Anglada Varela}, {Antoja}, {Baig}, {Baines}, {Baker},
  {Balaguer-N{\'u}{\~n}ez}, {Balog}, {Barache}, {Barbieri}, {Bartolom{\'e}},
  {Bashi}, {Bassilana}, {Baudeau}, {Becciani}, {Bellazzini}, {Beordo},
  {Bernet}, {Bertolotto}, {Bertone}, {Bianchi}, {Binnenfeld}, {Bland-Hawthorn},
  {Boch}, {Boeche}, {Boix Duran}, {Bombrun}, {Bossini}, {Bouquillon}, {Braine},
  {Bramante}, {Breedt}, {Brouillet}, {Bucciarelli}, {Butkevich}, {Buzzi},
  {Caballero}, {Cabezas}, {Caffau}, {Cancelliere}, {Cantat-Gaudin}, {Cantero
  Mitjans}, {Capilla Guilarte}, {Carballo}, {Carnerero}, {Casamiquela},
  {Casey}, {Castellani}, {Castro-Ginard}, {Cesare}, {Chamarthi}, {Charlot},
  {Chaudet}, {Chemin}, {Chiavassa}, {Chornay}, {Chosson}, {Chritin}, {Cooper},
  {Cornez}, {Couanon}, \& {Cowell}}]{Babusiaux2026}
{Gaia Collaboration}, {Gaia Collaboration}, {Babusiaux}, C., {et~al.}
  2026{\natexlab{b}}, arXiv e-prints, arXiv:2612.03650

\bibitem[{{Gaia Collaboration} {et~al.}(2016){Gaia Collaboration}, {Prusti},
  {de Bruijne}, {Brown}, {Vallenari}, {Babusiaux}, {Bailer-Jones}, {Bastian},
  {Biermann}, {Evans}, {Eyer}, {Jansen}, {Jordi}, {Klioner}, {Lammers},
  {Lindegren}, {Luri}, {Mignard}, {Milligan}, {Panem}, {Poinsignon},
  {Pourbaix}, {Randich}, {Sarri}, {Sartoretti}, {Siddiqui}, {Soubiran},
  {Valette}, {van Leeuwen}, {Walton}, {Aerts}, {Arenou}, {Cropper}, {Drimmel},
  {H{\o}g}, {Katz}, {Lattanzi}, {O'Mullane}, {Grebel}, {Holland}, {Huc},
  {Passot}, {Bramante}, {Cacciari}, {Casta{\~n}eda}, {Chaoul}, {Cheek}, {De
  Angeli}, {Fabricius}, {Guerra}, {Hern{\'a}ndez}, {Jean-Antoine-Piccolo},
  {Masana}, {Messineo}, {Mowlavi}, {Nienartowicz}, {Ord{\'o}{\~n}ez-Blanco},
  {Panuzzo}, {Portell}, {Richards}, {Riello}, {Seabroke}, {Tanga},
  {Th{\'e}venin}, {Torra}, {Els}, {Gracia-Abril}, {Comoretto},
  {Garcia-Reinaldos}, {Lock}, {Mercier}, {Altmann}, {Andrae}, {Astraatmadja},
  {Bellas-Velidis}, {Benson}, {Berthier}, {Blomme}, {Busso}, {Carry},
  {Cellino}, {Clementini}, {Cowell}, {Creevey}, {Cuypers}, {Davidson}, {De
  Ridder}, {de Torres}, {Delchambre}, {Dell'Oro}, {Ducourant}, {Fr{\'e}mat},
  {Garc{\'\i}a-Torres}, {Gosset}, {Halbwachs}, {Hambly}, {Harrison}, {Hauser},
  {Hestroffer}, {Hodgkin}, {Huckle}, {Hutton}, {Jasniewicz}, {Jordan},
  {Kontizas}, {Korn}, {Lanzafame}, {Manteiga}, {Moitinho}, {Muinonen},
  {Osinde}, {Pancino}, {Pauwels}, {Petit}, {Recio-Blanco}, {Robin}, {Sarro},
  {Siopis}, {Smith}, {Smith}, {Sozzetti}, {Thuillot}, {van Reeven}, {Viala},
  {Abbas}, {Abreu Aramburu}, {Accart}, {Aguado}, {Allan}, {Allasia},
  {Altavilla}, {{\'A}lvarez}, {Alves}, {Anderson}, {Andrei}, {Anglada Varela},
  {Antiche}, {Antoja}, {Ant{\'o}n}, {Arcay}, {Atzei}, {Ayache}, {Bach},
  {Baker}, {Balaguer-N{\'u}{\~n}ez}, {Barache}, {Barata}, {Barbier}, {Barblan},
  {Baroni}, {Barrado y Navascu{\'e}s}, {Barros}, {Barstow}, {Becciani},
  {Bellazzini}, {Bellei}, {Bello Garc{\'\i}a}, {Belokurov}, {Bendjoya},
  {Berihuete}, {Bianchi}, {Bienaym{\'e}}, {Billebaud}, {Blagorodnova},
  {Blanco-Cuaresma}, {Boch}, {Bombrun}, {Borrachero}, {Bouquillon}, {Bourda},
  {Bouy}, {Bragaglia}, {Breddels}, {Brouillet}, {Br{\"u}semeister},
  {Bucciarelli}, {Budnik}, {Burgess}, {Burgon}, {Burlacu}, {Busonero}, {Buzzi},
  {Caffau}, {Cambras}, {Campbell}, {Cancelliere}, {Cantat-Gaudin}, {Carlucci},
  {Carrasco}, {Castellani}, {Charlot}, {Charnas}, {Charvet}, {Chassat},
  {Chiavassa}, {Clotet}, {Cocozza}, {Collins}, {Collins}, \&
  {Costigan}}]{GaiaMission2016}
{Gaia Collaboration}, {Prusti}, T., {de Bruijne}, J.~H.~J., {et~al.} 2016,
  \aap, 595, A1

\bibitem[{{Gaia Collaboration} {et~al.}(2026{\natexlab{c}}){Gaia
  Collaboration}, {S{\'e}gransan}, {Delisle}, {Sahlmann}, {Mazeh}, {Holl},
  {Cantero Mitjans}, {Arenou}, {Babusiaux}, {Barbieri}, \&
  et~al.}]{Segransan2026}
{Gaia Collaboration}, {S{\'e}gransan}, D., {Delisle}, J.-B., {et~al.}
  2026{\natexlab{c}}, arXiv e-prints, arXiv:2612.06171

\bibitem[{{Gaia Collaboration} {et~al.}(2026{\natexlab{d}}){Gaia
  Collaboration}, {Sozzetti}, {Pinamonti}, {Abbas}, {Babusiaux}, {Binnenfeld},
  {Damerdji}, {Gosset}, {Hodgkin}, {Arenou}, \& et~al.}]{Sozzetti2026}
{Gaia Collaboration}, {Sozzetti}, A., {Pinamonti}, M., {et~al.}
  2026{\natexlab{d}}, arXiv e-prints, arXiv:2612.15775

\bibitem[{{Golub} \& {Pereyra}(2003)}]{GolubPereyra2003}
{Golub}, G. \& {Pereyra}, V. 2003, Inverse Problems, 19, R1

\bibitem[{{Harrison} {et~al.}(2026{\natexlab{a}}){Harrison}, {Burgess},
  {Osborne}, {Teyssier}, {Mora}, {Riello}, {Evans}, {Davidson}, {De Angeli},
  {Fabricius}, {van Leeuwen}, \& {Walton}}]{Harrison2026sea}
{Harrison}, D.~L., {Burgess}, P.~W., {Osborne}, P.~J., {et~al.}
  2026{\natexlab{a}}, arXiv e-prints, arXiv:2612.03779

\bibitem[{{Harrison} {et~al.}(2026{\natexlab{b}}){Harrison}, {C{\'a}novas},
  {Hodgkin}, {Burgess}, {De Angeli}, {Evans}, {Osborne}, {van Leeuwen}, \&
  {Walton}}]{Harrison2026}
{Harrison}, D.~L., {C{\'a}novas}, H., {Hodgkin}, S.~T., {et~al.}
  2026{\natexlab{b}}, arXiv e-prints, arXiv:2612.03891

\bibitem[{{Harrison} {et~al.}(2023){Harrison}, {van Leeuwen}, {Osborne},
  {Burgess}, {De Angeli}, \& {Evans}}]{Harrison2023}
{Harrison}, D.~L., {van Leeuwen}, F., {Osborne}, P.~J., {et~al.} 2023, \aap,
  679, A158

\bibitem[{{Hartkopf} {et~al.}(2001){Hartkopf}, {Mason}, \&
  {Worley}}]{Hartkopf2001}
{Hartkopf}, W.~I., {Mason}, B.~D., \& {Worley}, C.~E. 2001, \aj, 122, 3472

\bibitem[{{Hern{\'a}ndez} {et~al.}(2026){Hern{\'a}ndez}, {Lindegren},
  {Klioner}, {Bastian}, {Bombrun}, {Crowley}, {Gerlach}, {Ramos-Lerate},
  {Steidelm{\"u}ller}, {Casta{\~n}eda}, {Davidson}, {Rowell}, {de Torres},
  {Delgado}, {Sahlmann}, {Teyssier}, {Hobbs}, {Dolgakov}, {Geyer}, {Meichsner},
  {Torra}, {Biermann}, {Lammers}, {Ortiz de Landaluce}, {Gaillard},
  {Fabricius}, {Portell}, {Gracia-Abril}, {Abbas}, {Abreu Aramburu},
  {Akhmetov}, {Altmann}, {Balaguer-N{\'u}{\~n}ez}, {Balog}, {Barache},
  {Becciani}, {Bernet}, {Bertolotto}, {Bertone}, {Bianchi}, {Bouquillon},
  {Brown}, {Bucciarelli}, {Busonero}, {Butkevich}, {Buzzi}, {Cabezas},
  {Cancelliere}, {C{\'a}novas}, {Carlucci}, {Cesare}, {Charlot}, {Crosta},
  {Drimmel}, {Esquej}, {Fernandez Centeno}, {Fern{\'a}ndez-Hern{\'a}ndez},
  {Fienga}, {Filipello}, {Fraile Garcia}, {Gai}, {Garralda Torres}, {Guerra},
  {Guti{\'e}rrez-S{\'a}nchez}, {Hambly}, {Hilger}, {Hurtado Moreno}, {Jordan},
  {Jorissen}, {Lattanzi}, {Liao}, {Licata}, {Lister}, {L{\"o}ffler},
  {L{\'o}pez-Miralles}, {Manche}, {Marchant}, {Mar{\'\i}n Pina},
  {Mart{\'\i}n-Fleitas}, {Masip}, {McMillan}, {Mignard}, {Mints}, {Molina},
  {Montero}, {Mora}, {Morbidelli}, {Mudimadugula}, {Nu{\~n}ez Campos},
  {Pagani}, {Panuzzo}, {del Peloso}, {Perina}, {Poggio}, {Prusti}, {Re
  Fiorentin}, {Riva}, {Sagrist{\`a} Sell{\'e}s}, {Sanchez Gimenez}, {Sarasso},
  {Sciacca}, {Serpell}, {Smart}, {Souami}, {Spagna}, {Steele}, {Stuhlinger},
  {Taris}, {Utrilla}, {Vecchiato}, {Villar}, \& {Weingrill}}]{Hernandez2026}
{Hern{\'a}ndez}, J., {Lindegren}, L., {Klioner}, S., {et~al.} 2026, arXiv
  e-prints, arXiv:2612.03167

\bibitem[{{Holl} {et~al.}(2023){Holl}, {Fabricius}, {Portell}, {Lindegren},
  {Panuzzo}, {Bernet}, {Casta{\~n}eda}, {Jevardat de Fombelle}, {Audard},
  {Ducourant}, {Harrison}, {Evans}, {Busso}, {Sozzetti}, {Gosset}, {Arenou},
  {De Angeli}, {Riello}, {Eyer}, {Rimoldini}, {Gavras}, {Mowlavi},
  {Nienartowicz}, {Lecoeur-Ta{\"\i}bi}, {Garc{\'\i}a-Lario}, \&
  {Pourbaix}}]{Holl2023}
{Holl}, B., {Fabricius}, C., {Portell}, J., {et~al.} 2023, \aap, 674, A25

\bibitem[{{Hwang} {et~al.}(2021){Hwang}, {Ting}, {Schlaufman}, {Zakamska}, \&
  {Wyse}}]{Hwang2021}
{Hwang}, H.-C., {Ting}, Y.-S., {Schlaufman}, K.~C., {Zakamska}, N.~L., \&
  {Wyse}, R. F.~G. 2021, \mnras, 501, 4329

\bibitem[{{Kalinowski} {et~al.}(2026){Kalinowski}, {Albrecht}, {Marcussen},
  {Winn}, {Koo}, {Lundkvist}, {Schlaufman}, \&
  {Stef{\'a}nsson}}]{Kalinowski2026}
{Kalinowski}, K.~K., {Albrecht}, S.~H., {Marcussen}, M.~L., {et~al.} 2026,
  arXiv e-prints, arXiv:2611.41859

\bibitem[{{Kervella} {et~al.}(2019){Kervella}, {Arenou}, {Mignard}, \&
  {Th{\'e}venin}}]{Kervella2019}
{Kervella}, P., {Arenou}, F., {Mignard}, F., \& {Th{\'e}venin}, F. 2019, \aap,
  623, A72

\bibitem[{{Kraus} {et~al.}(2016){Kraus}, {Ireland}, {Huber}, {Mann}, \&
  {Dupuy}}]{Kraus2016}
{Kraus}, A.~L., {Ireland}, M.~J., {Huber}, D., {Mann}, A.~W., \& {Dupuy}, T.~J.
  2016, \aj, 152, 8

\bibitem[{{Lindegren} {et~al.}(2021){Lindegren}, {Klioner}, {Hern{\'a}ndez},
  {Bombrun}, {Ramos-Lerate}, {Steidelm{\"u}ller}, {Bastian}, {Biermann}, {de
  Torres}, {Gerlach}, {Geyer}, {Hilger}, {Hobbs}, {Lammers}, {McMillan},
  {Stephenson}, {Casta{\~n}eda}, {Davidson}, {Fabricius}, {Gracia-Abril},
  {Portell}, {Rowell}, {Teyssier}, {Torra}, {Bartolom{\'e}}, {Clotet},
  {Garralda}, {Gonz{\'a}lez-Vidal}, {Torra}, {Abbas}, {Altmann}, {Anglada
  Varela}, {Balaguer-N{\'u}{\~n}ez}, {Balog}, {Barache}, {Becciani}, {Bernet},
  {Bertone}, {Bianchi}, {Bouquillon}, {Brown}, {Bucciarelli}, {Busonero},
  {Butkevich}, {Buzzi}, {Cancelliere}, {Carlucci}, {Charlot}, {Cioni},
  {Crosta}, {Crowley}, {del Peloso}, {del Pozo}, {Drimmel}, {Esquej}, {Fienga},
  {Fraile}, {Gai}, {Garcia-Reinaldos}, {Guerra}, {Hambly}, {Hauser},
  {Jan{\ss}en}, {Jordan}, {Kostrzewa-Rutkowska}, {Lattanzi}, {Liao}, {Licata},
  {Lister}, {L{\"o}ffler}, {Marchant}, {Masip}, {Mignard}, {Mints}, {Molina},
  {Mora}, {Morbidelli}, {Murphy}, {Pagani}, {Panuzzo}, {Pe{\~n}alosa Esteller},
  {Poggio}, {Re Fiorentin}, {Riva}, {Sagrist{\`a} Sell{\'e}s}, {Sanchez
  Gimenez}, {Sarasso}, {Sciacca}, {Siddiqui}, {Smart}, {Souami}, {Spagna},
  {Steele}, {Taris}, {Utrilla}, {van Reeven}, \& {Vecchiato}}]{Lindegren2021}
{Lindegren}, L., {Klioner}, S.~A., {Hern{\'a}ndez}, J., {et~al.} 2021, \aap,
  649, A2

\bibitem[{{Lindegren} {et~al.}(1997){Lindegren}, {Mignard}, {S{\"o}derhjelm},
  {Badiali}, {Bernstein}, {Lampens}, {Pannunzio}, {Arenou}, {Bernacca},
  {Falin}, {Froeschl{\'e}}, {Kovalevsky}, {Martin}, {Perryman}, \&
  {Wielen}}]{Lindegren1997}
{Lindegren}, L., {Mignard}, F., {S{\"o}derhjelm}, S., {et~al.} 1997, \aap, 323,
  L53

\bibitem[{{Marcussen} \& {Albrecht}(2023)}]{MarcussenAlbrecht2023}
{Marcussen}, M.~L. \& {Albrecht}, S.~H. 2023, \aj, 165, 266

\bibitem[{{Mason} {et~al.}(2001){Mason}, {Wycoff}, {Hartkopf}, {Douglass}, \&
  {Worley}}]{Mason2001}
{Mason}, B.~D., {Wycoff}, G.~L., {Hartkopf}, W.~I., {Douglass}, G.~G., \&
  {Worley}, C.~E. 2001, \aj, 122, 3466

\bibitem[{{Matson} {et~al.}(2026){Matson}, {Williams}, {Hartkopf}, \&
  {Mason}}]{ORB6}
{Matson}, R.~A., {Williams}, S.~J., {Hartkopf}, W.~I., \& {Mason}, B.~D. 2026,
  {Sixth Catalog of Orbits of Visual Binary Stars}, US Naval Observatory,
  \url{https://www.astro.gsu.edu/wds/orb6.html}, version downloaded 2026
  December 5; not in ADS

\bibitem[{{Mitchell}(2026)}]{Mitchell2026}
{Mitchell}, E. 2026, manuscript in preparation,
  \href{https://doi.org/10.5281/zenodo.25801805}{doi:10.5281/zenodo.25801805}
  (reserved, unpublished at the time of writing)

\bibitem[{{Moe} \& {Di Stefano}(2017)}]{MoeDiStefano2017}
{Moe}, M. \& {Di Stefano}, R. 2017, \apjs, 230, 15

\bibitem[{{Moe} \& {Kratter}(2021)}]{MoeKratter2021}
{Moe}, M. \& {Kratter}, K.~M. 2021, \mnras, 507, 3593

\bibitem[{{Moe} {et~al.}(2019){Moe}, {Kratter}, \& {Badenes}}]{Moe2019}
{Moe}, M., {Kratter}, K.~M., \& {Badenes}, C. 2019, \apj, 875, 61

\bibitem[{{Offner} {et~al.}(2023){Offner}, {Moe}, {Kratter}, {Sadavoy},
  {Jensen}, \& {Tobin}}]{Offner2023}
{Offner}, S.~S.~R., {Moe}, M., {Kratter}, K.~M., {et~al.} 2023, in Astronomical
  Society of the Pacific Conference Series, Vol. 534, Protostars and Planets
  VII, ed. S.~{Inutsuka}, Y.~{Aikawa}, T.~{Muto}, K.~{Tomida}, \& M.~{Tamura}
  (ASP), 275

\bibitem[{{OpenAI}(2026)}]{AstraCard2026}
{OpenAI}. 2026, {GPT-6.3 Astra System Card}, 2026 December 11,
  \url{https://deploymentsafety.openai.com/gpt-6-3-astra}; not in ADS

\bibitem[{{Penoyre}(2026)}]{Penoyre2026}
{Penoyre}, Z. 2026, RAS Techniques and Instruments, 5, rzaf062

\bibitem[{{P{\'e}rez-Couto} {et~al.}(2024){P{\'e}rez-Couto}, {Docobo}, \&
  {Campo}}]{PerezCouto2024}
{P{\'e}rez-Couto}, X., {Docobo}, J.~{\'A}., \& {Campo}, P.~P. 2024, \aap, 682,
  A12

\bibitem[{{Petigura} {et~al.}(2026){Petigura}, {Bowler}, {Weiss}, {Isaacson},
  {Biddle}, {Foley}, {Franson}, {Fulton}, {Kiman}, {Morgan}, {Van Zandt},
  {Xuan}, {Yee}, {Zhang}, {Foley}, {Handley}, {Kolecki}, {McIntyre}, \&
  {Saunders}}]{Petigura2026}
{Petigura}, E.~A., {Bowler}, B.~P., {Weiss}, L.~M., {et~al.} 2026, arXiv
  e-prints, arXiv:2612.37897

\bibitem[{{Powell}(1964)}]{Powell1964}
{Powell}, M.~J.~D. 1964, The Computer Journal, 7, 155

\bibitem[{{Raghavan} {et~al.}(2010){Raghavan}, {McAlister}, {Henry}, {Latham},
  {Marcy}, {Mason}, {Gies}, {White}, \& {ten Brummelaar}}]{Raghavan2010}
{Raghavan}, D., {McAlister}, H.~A., {Henry}, T.~J., {et~al.} 2010, \apjs, 190,
  1

\bibitem[{{Rowell} {et~al.}(2026){Rowell}, {Davidson}, {Hambly}, {Lindegren},
  {Casta{\~n}eda}, {Fabricius}, {Hern{\'a}ndez}, \& {Evans}}]{Rowell2026}
{Rowell}, N., {Davidson}, M., {Hambly}, N.~C., {et~al.} 2026, \aap, 708, A174

\bibitem[{{Shahaf} {et~al.}(2026{\natexlab{a}}){Shahaf}, {El-Badry}, {Rix},
  {Betancourt}, {Fouesneau}, {Lam}, {Li}, {Maltsev}, {M{\"u}ller-Horn},
  {Pennell}, {Rowan}, {Shariat}, \& {Stoop}}]{Shahaf2026bh}
{Shahaf}, S., {El-Badry}, K., {Rix}, H.-W., {et~al.} 2026{\natexlab{a}}, arXiv
  e-prints, arXiv:2612.41350

\bibitem[{{Shahaf} {et~al.}(2026{\natexlab{b}}){Shahaf}, {Hogg}, {El-Badry},
  {Rix}, \& {Andrae}}]{Shahaf2026}
{Shahaf}, S., {Hogg}, D.~W., {El-Badry}, K., {Rix}, H.-W., \& {Andrae}, R.
  2026{\natexlab{b}}, arXiv e-prints, arXiv:2611.21510

\bibitem[{{S{\"o}derhjelm}(2004)}]{Soderhjelm2004}
{S{\"o}derhjelm}, S. 2004, in Astronomical Society of the Pacific Conference
  Series, Vol. 318, Spectroscopically and Spatially Resolving the Components of
  the Close Binary Stars, ed. R.~W. {Hilditch}, H.~{Hensberge}, \&
  K.~{Pavlovski}, 413--421

\bibitem[{{Stassun} \& {Torres}(2021)}]{Stassun2021}
{Stassun}, K.~G. \& {Torres}, G. 2021, \apjl, 907, L33

\bibitem[{{Stef{\'a}nsson} {et~al.}(2025){Stef{\'a}nsson}, {Mahadevan}, {Winn},
  {Marcussen}, {Kanodia}, {Albrecht}, {Fitzmaurice}, {Mikulskyt{\.{e}}},
  {Ca{\~n}as}, {Espinoza-Retamal}, {Zwart}, {Krolikowski}, {Hotnisky},
  {Robertson}, {Alvarado-Montes}, {Bender}, {Blake}, {Callingham}, {Cochran},
  {Delamer}, {Diddams}, {Dong}, {Fernandes}, {Giovinazzi}, {Halverson},
  {Libby-Roberts}, {Logsdon}, {McElwain}, {Ninan}, {Rajagopal}, {Reji}, {Roy},
  {Schwab}, \& {Wright}}]{Stefansson2025}
{Stef{\'a}nsson}, G., {Mahadevan}, S., {Winn}, J.~N., {et~al.} 2025, \aj, 169,
  107

\bibitem[{{Storey} \& {Tibshirani}(2003)}]{Storey2003}
{Storey}, J.~D. \& {Tibshirani}, R. 2003, Proceedings of the National Academy
  of Sciences, 100, 9440

\bibitem[{{Tokovinin}(2014{\natexlab{a}})}]{Tokovinin2014a}
{Tokovinin}, A. 2014{\natexlab{a}}, \aj, 147, 86

\bibitem[{{Tokovinin}(2014{\natexlab{b}})}]{Tokovinin2014b}
{Tokovinin}, A. 2014{\natexlab{b}}, \aj, 147, 87

\bibitem[{{Tokovinin}(2018)}]{Tokovinin2018}
{Tokovinin}, A. 2018, \apjs, 235, 6

\bibitem[{{Tokovinin}(2023)}]{Tokovinin2023}
{Tokovinin}, A. 2023, \aj, 165, 180

\bibitem[{{Tokovinin} {et~al.}(2010){Tokovinin}, {Hartung}, \&
  {Hayward}}]{Tokovinin2010}
{Tokovinin}, A., {Hartung}, M., \& {Hayward}, T.~L. 2010, \aj, 140, 510

\bibitem[{{Tokovinin} {et~al.}(2018){Tokovinin}, {Mason}, {Hartkopf}, {Mendez},
  \& {Horch}}]{SOAR2018}
{Tokovinin}, A., {Mason}, B.~D., {Hartkopf}, W.~I., {Mendez}, R.~A., \&
  {Horch}, E.~P. 2018, \aj, 155, 235

\bibitem[{{Tokovinin} {et~al.}(2019){Tokovinin}, {Mason}, {Mendez}, {Horch}, \&
  {Brice{\~n}o}}]{SOAR2019}
{Tokovinin}, A., {Mason}, B.~D., {Mendez}, R.~A., {Horch}, E.~P., \&
  {Brice{\~n}o}, C. 2019, \aj, 158, 48

\bibitem[{{Tokovinin} \& {Moe}(2020)}]{TokovininMoe2020}
{Tokovinin}, A. \& {Moe}, M. 2020, \mnras, 491, 5158

\bibitem[{{Tokovinin} {et~al.}(2006){Tokovinin}, {Thomas}, {Sterzik}, \&
  {Udry}}]{Tokovinin2006}
{Tokovinin}, A., {Thomas}, S., {Sterzik}, M., \& {Udry}, S. 2006, \aap, 450,
  681

\bibitem[{{van Leeuwen}(2007)}]{vanLeeuwen2007}
{van Leeuwen}, F. 2007, \aap, 474, 653

\bibitem[{{Wen} {et~al.}(2026){Wen}, {Liao}, {Lattanzi}, {Bucciarelli},
  {Crosta}, \& {Qi}}]{Wen2026}
{Wen}, S., {Liao}, S., {Lattanzi}, M.~G., {et~al.} 2026, arXiv e-prints,
  arXiv:2612.04724

\bibitem[{{Ziegler} {et~al.}(2026){Ziegler}, {Baranec}, {Salama},
  {Brice{\~n}o}, \& {Riddle}}]{Ziegler2026}
{Ziegler}, C., {Baranec}, C., {Salama}, M., {Brice{\~n}o}, C., \& {Riddle}, R.
  2026, arXiv e-prints, arXiv:2612.17811

\end{thebibliography}

\begin{appendix}
\nolinenumbers

\section{Development history}
\label{app:history}

We record here the first tests and those that changed the method. The numerical results in this
appendix refer to intermediate versions unless stated otherwise.

\subsection{Data access and epoch times}
\label{app:access}

Fetching whole Parquet row groups from the DZA mirror cost about 125\,MB per
source. Reading only the required columns reduced this to 86\,MB. Most of the
traffic was still in the samples themselves. Reading individual pages made the
survey practical (Sect.~\ref{sec:access}).

Our first conversion of transit identifiers to dates put some observations before
the start of the nominal mission. A check against the mission dates exposed the missing time origin
(Sect.~\ref{sec:epochimages}).

\subsection{Sign convention}

The fainter star of a 0.76\arcsec{} pair resolved by DR4 (142034778935338752, $\Delta G=2.3$) traced the
predicted path across the windows, which fixed the signs in Eq.~(\ref{eq:w}). For a closer resolved pair
(5620442208407597824, 181\mas) the profiles blended, but the excess width vanished whenever the scan was
perpendicular to the line joining the stars, as Eq.~(\ref{eq:dvar}) predicts.

\subsection{First tests and pilot sample}
\label{sec:pilot}

The idea was first tested on four ORB6 binaries at 80--150\mas, each a single source in \gdr{}: the width of their profiles varied
with scan angle as the visual orbits predict. The first companions, injected at 60--150\mas{} into the images of one star, came back
within 2\mas{} in separation when the fit started at the right position.

We then fitted a pilot sample of 26 nearby stars with $8<G<10.5$ and detected all eight close WDS pairs and none of the six stars with a RUWE near unity.
In the five strongest of the twelve candidates without a WDS match (RUWE $>3$), the photocentre accelerates towards the fitted companion, which led to the test of Sect.~\ref{sec:res_nss}.

\subsection{First LSF library}
\label{app:lsf1}

Our first noise model made the systematic error proportional to the flux of the
individual sample. It underestimated the errors in the wings and gave a mean
$\chi^2$ of 179 per sample. With only the base LSF, an injected companion at
150\mas{} came out at 125\mas. The flux ratio of A~1223 was 0.4, where the $V$ magnitudes suggest
0.9. Changing the template library shifted the
separation of A~2700 by about 20\,\%. These failures led us to examine the
gate, epoch and colour dependence of the profiles (Sect.~\ref{sec:lsf}).

\subsection{Per-CCD time corrections}
\label{app:perccd}

The time correction common to all CCDs left a small drift within individual
CCDs. We fitted separate corrections for 64 combinations of field of view,
strip and time interval, each with about 500 template windows. The rms residual
of the templates fell from 0.45 to 0.43\,\% of the window flux.

One tentative pilot detection moved from 26 to 122\mas. At first we thought the
extra corrections had overfitted the templates. With the final optimiser we
found the companion at 123\mas{} with either library. The earlier fits had
converged to different minima. The extra corrections made little difference
to the calibration pairs or the nulls and we dropped them.

\subsection{Two-stage fit}
\label{sec:twostage}

We first fitted $|w|$ for each transit at fixed $f$, allowing each window
its own centre and flux. We then fitted the orbit to these estimates. For
A~2700 the 24 transits in 2015 gave a position within 3\mas{} of ORB6.
With only six to eight transits in a time bin, the separation came out
40--60\,\% too large. We now use these estimates only to start the joint
fit (Sect.~\ref{sec:seeds}).

\subsection{Making the joint fit converge}
\label{app:converge}

The first fit sometimes put the centre of a window on the wrong peak. A step
in the global parameters could then move the centre abruptly to the other peak.
A grid search before the Gauss--Newton steps smoothed the resulting $\chi^2$
surface. The grid had to cover both peaks. A narrower grid biased the 150\mas{}
injection. We now repeat the grid search when the projected separation changes
by more than 10\mas.

The starting motion mattered too. Starting A~1223 at zero motion gave the wrong
sense of rotation. The estimates from individual transits fixed this problem.

We tried Powell's method \citep{Powell1964} with $0.02\leq f\leq1$ and a starting
value of 0.8. For the pilot star 929455872320756736 it put the companion at 26\mas.
The Levenberg--Marquardt fit with free $\log f$ found a deeper minimum at 123\mas{}
and $f=0.07$. It also found spurious faint companions in several null stars.
Improving the search thus forced us to reconsider the detection threshold.

A later check found that a fit started in the opposite quadrant could improve
$\chi^2$ without replacing the original solution. We corrected the choice of
minimum, repeated about 47\,700 affected fits and recalibrated the detection
rule. Before the separation cut the number of detections fell from 192\,689 to 190\,170. We gained 51
and lost 2570, of which 2462 had $f<0.02$. For 2500 of the lost detections
the fitted separation, position angle, flux ratio and gain per window were
unchanged. Better fits to the null stars had changed the threshold.

\subsection{Reference epoch and model choice}
\label{app:tref}

A~2700 exposed a problem with quoting all positions at J2017.5. Most of its
transits fell in 2015--2016. A straight line fitted the early positions well
and extrapolated poorly. We switched to the mean epoch and initially allowed
acceleration for ORB6 periods below 60\,yr. The failure of this rule for
HU~445AB (Appendix~\ref{app:calib1}) led to the present choice from the images.

\subsection{Coverage of the LSF wings}
\label{app:wings}

An unconstrained spline can have an undetermined outer coefficient even on
a CCD with hundreds of template windows. In field of view 1, row 3, strips 8
and 9, the 282 bright windows per strip reached only $-489$ and $-482\mas$,
respectively. The first basis function of the original spline vanished at every
sample, yet the solver returned finite coefficients. The displaced secondary
sampled this part of the LSF in both the fits and the synthetic images.

We repeated the blind fits after constraining the wings as in Sect.~\ref{sec:lsf}.
For the 11 DR4 pairs with $\Delta G\geq2$ the median position difference fell
from 8.19 to 1.13\mas{}. All 11 improved. Of the 71 pairs, 15 had favoured
acceleration with the original library and two did with the revised one.

The full refit removed most of the implausibly large accelerations.
With the original library 1447 of 4013 quadratic pairs implied a minimum
mass above $100\,\mathrm{M}_\odot$ (Eq.~\ref{eq:mmin}). Of those 1447,
1325 remained in the main sample with a linear fit and 89 remained above
the mass threshold. The change was strongest for $f<0.1$, where the number
above the threshold fell from 798 of 945 to 27 of 88.

\subsection{Corrections from the same visit}
\label{app:visit}

With the first LSF we found a common change in profile width from visit to visit, most clearly in
2014--2016. The corresponding residual reached 0.3\,\% of the window flux, enough
to mimic pairs at 20--30\mas. The asymmetry associated with the time since the
last charge injection was an order of magnitude smaller than the LSF residuals.

As a test we corrected each window by the mean residual of the other templates
observed in the same field on the same visit. The positions of injected companions
improved at 25--60\mas, but the smallest separation at which we could recover
them changed little. We lack simultaneous templates for most targets and did not
pursue this.

\subsection{Fixed detection threshold}
\label{app:thr1}

We first tried $d>1.5$ on the low-RUWE stars of the pilot. We then selected 24
bright stars with high RUWE and short astrometric orbits ($P=18$--389\,d).
Their largest $d$ for $f\geq0.1$ was 2.4. One star gave $d=3.3$ for a companion
at 53\mas{} with $f=0.05$. We raised the cuts to 3 and 5, respectively.

The full sample showed why this small test was misleading. At $G<11$, 6\,\%
of nulls exceeded 3. At $G>11.5$ the cut of 5 excluded nearly all the faint
companions we could otherwise recover. Most of the original 24 stars had periods
below a year, for which the NSS processing applied particularly strict image
quality cuts \citep[Appendix~B]{Arenou2026}.

\subsection{Magnitude-dependent thresholds}
\label{app:thrG}

We next used the 99.5th percentile of $d$ among nulls in bins of magnitude,
separating fits above and below $f=0.1$ (column \texttt{thr\_det} of the catalogue). The residuals
of some rejected pairs near 45\mas{} and $f=0.14$ looked much like those of
accepted pairs. Very few nulls landed there. Below 30\mas{}, by contrast, we
estimated that up to a quarter of the accepted pairs were spurious. This led
us to condition the threshold on the fitted separation and flux ratio as well
as magnitude (Sect.~\ref{sec:detect}). At the same estimated false-discovery
rate after weighting by $A_\mathrm{h}$, the number of detections rose from
about 172\,000 to 190\,000 before the separation cut.

The first version assigned a minimum weight of half a null everywhere. It
rejected all the 180\mas{} injections with $f\geq0.3$ in the brightest host
($G=7.7$), even at $d$ as large as 950. Pairs like these were rare in the
target list. We therefore scaled the added weight by the fraction of nulls
above the trial threshold.

\subsection{Upper separation limit}
\label{app:range}

The extended search left a group of fits beyond 400\mas, most of them on secondaries of DR4 resolved pairs. Their fitted
companions lost 28\,\% of their flux when we cut two columns from each across-scan edge of the windows, as expected for
light from outside. We first set the limit at 200\mas, where the share of fits with a reduced $\chi^2$ above 2 rose from 0.3
to 3\,\%. Residual maps of randomly chosen pairs at 200--250\mas{} looked as good as those of closer ones. The
poor fits turned out to be a small group that the two warnings of Sect.~\ref{sec:detect} identify, so we moved the limit to
250\mas{} and added the warning \emph{poor\_fit}. The photocentre test of Sect.~\ref{sec:res_nss} supported this. Above $5\sigma$ the
acceleration pointed within 30\degr{} of the companion for 73\,\% of the pairs without either warning and for only 28 of 58 with one. Most of these fits later
proved to suffer from mixed-gate windows (Appendix~\ref{app:windows}).

In the final catalogue the share of poor fits rises steeply only beyond 350\mas. Among targets passing
all other cuts, the fraction with a reduced $\chi^2$ above 1 is 0.3\,\% at 200--250\mas,
0.4\,\% at 250--350\mas, 5.8\,\% at 350--400\mas{} and 50\,\% at 400--450\mas.

At 250--350\mas{} we could check 168 control stars that pass all other cuts. Each is the primary
of a pair resolved by DR4. We propagated the DR4 positions to the mean epoch of each fit
(Appendix~\ref{app:dr4pairs}). Taking the closer of the two quadrants gives a median position
difference of 0.33\mas{} and reverses 28 of the 168 fits. The smallest fitted flux ratio
among these pairs is $f=0.045$, whereas 98\,\% of the 4882 target fits we would add have $f<0.03$.

\subsection{Saturated and mixed-gate windows}
\label{app:windows}

The outlying transit of B~1870 in Fig.~\ref{fig:concept} made us look for saturation. We then found that our cut on the gates
caught only one of their four flags. Windows in which the gate changed had been fitted with the LSF of a single gate.

We repeated the fits of 47 stars without saturated and mixed-gate windows. In 18 pairs with more than 5\,\% of such windows,
most of them near a bright star, the median reduced $\chi^2$ fell from about 2.5 to 0.6. Of these pairs 15 moved by more than 3\mas{} or
were no longer detected. They make up 1\,\% of the detections, so we excluded such stars and did not repeat the full run.

Our original test suggested little effect below the 5\,\% cut.
With the earlier LSF we fitted 120 detections with 1--5\,\% of affected windows again, once without these and once without as
many good windows chosen at random. More than 3\mas{} separated the new position from the old one for 16 of 117 pairs in the first case and for
16 of 119 in the second. With the revised LSF the large shifts
disappeared in the random test but persisted when we removed the
affected windows. We repeated the test with v2, which detects 118 of these pairs. All of them survived. Removing the affected windows shifted the
position by a median of 0.6\mas, six times as much as random removal, and by more than 3\mas{}
for one in six companions with $f<0.1$. Random removal never moved a pair that far. The test measures
sensitivity to the choice of windows, not which position is closer to the truth.

For v2 we therefore drop the windows and not the stars. As a test we fitted 273 stars without a known companion in our range, all with more than 5\,\% of affected windows and
at least 100 good ones. The thresholds came from 1560 similar stars with few affected windows, of which 3.2\,\% pass. With all windows 12.8\,\% of the 273 pass, without the affected ones
$5.5\pm1.4$\,\%. The rest of the excess comes from neighbours resolved by DR4, whose light also causes many of the mixed gates. Five of the eleven stars with a neighbour
within 2\arcsec{} pass, but only $3.8\pm1.2$\,\% of the others. We chose this limit after seeing the result. Of companions injected into these stars we recover $77\pm3$\,\%, as in the
other sample (78\,\%). The new rule returns 88\,\% of the stars that v1 excluded. For 57 SOAR pairs with affected windows the median distance from the speckle position stays at 3.5\mas.

\subsection{Transits before the first decontamination}
\label{app:revmin}

The fitted companion to DR4 1976393183398098816 turned back on itself.
Its apparent acceleration was twenty times the Keplerian maximum and nearly
perpendicular to the line joining the stars. The worst residuals came from
the first few weeks of the mission.

We inspected the single stars one spacecraft revolution at a time. Before
the first decontamination the profiles were broader and the cores lower by
1--2\,\% of the window flux. These early transits accounted for only about
2\,\% of the visits to a typical affected star. Removing them lowered the
90th percentile of $d$ for the bright NSS nulls from 1.26 to 0.68.
The pair that drew our attention to the problem then fitted a straight line
at a separation of 71\mas. We repeated the full run with this cut.
The discarded first pass had cost 2700 core-hours for 312\,000 fits.
A complete run with the NumPy implementation of that time took 11\,200 core-hours. With this pass and partial refits the first version
used at least 15\,000.

\subsection{First calibration run}
\label{app:calib1}

We initially used the published orbital period to decide whether to fit
acceleration. Two of the 14 separations came out 25--28\,\% too small.
Quoting the median absolute deviation hid both failures.

The 83-year period of HU~445AB had led us to fit a straight line through
periastron. Putting the star on the published track lowered $\chi^2$ by
20\,000. We now select the motion model from the images for every source
(Sect.~\ref{sec:tref}). The other discrepancy, HU~1320, persists
(Sect.~\ref{sec:calib}).
\subsection{Keplerian optimiser}
\label{app:kepler}

The first Keplerian fitter used Powell's method with parameter bounds. For most sources it returned solutions
\emph{worse} than its starting point, near the single-star $\chi^2$ with $f \to 0.02$ and a companion far
outside the window. For the free-period fit we now use logistic transforms for
$e$ and $f$ and keep the best point evaluated. A Keplerian start approximates
the linear or quadratic track, so the resulting fit can still be worse than
the catalogue model.

For HU~445AB the Keplerian fit puts periastron at 2016.58 and the inclination
at 69\degr, against 2016.75 and 69\degr{} in ORB6. The image $\chi^2$ falls from
2238 for the quadratic track to 1218. Yet the fitted eccentricity is 0.55
against 0.84 and the period differs by a factor of more than four.
For A~2700 the tracks agree to 3--9\mas{} in 2015--2017 and diverge by up to
45\mas{} near the sparsely observed end of the series.

For the nine red visual binaries with periods of 6--20\,yr we started the
Keplerian fits from the quadratic tracks. Six periods agree with ORB6 to
within 11\,\%. For JNN~139 the tracks agree to 5--10\mas{} but the fitted
period is 24.6\,yr against 11.0\,yr. For HDS~184 the published orbit fits
better than the one we found. For JNN~57 our fit gives a lower $\chi^2$ but
departs from the published track by up to 45\mas.

\subsection{Pooled faint templates}
\label{app:faintpool}

Adding the faint templates to the bright library increased the median position
difference for the 13 bright calibration pairs from 2.4 to 3.1\mas. The two
sets share a noise model when pooled. We therefore split the library at $G=11$
and fitted separate noise models. For the faint hosts the bias at $f=0.1$
and 90--130\mas{} fell from 6--14\mas{} to 2--5\mas. With only eight hosts
we saw little change in the recovery rate.

\subsection{Fainter stars}
\label{app:faint}

\paragraph{Charge transfer.}
A term for charge-transfer losses that grow with time and faintness did not improve the LSF at $G>13$.

\paragraph{A constraint that hid the colours.}
A free background, flux and position in every window leave three directions in which a correction of the LSF can grow without changing $\chi^2$. Left alone, a hidden shift narrowed the profiles. Removing it afterwards spoiled them, so we constrained it
within the fit. With this constraint the red stars no longer improved, because a red correction common to all CCDs could hardly do anything else. This led us to the colour terms for each CCD, first at $G>13$ and then for
all stars (Sect.~\ref{sec:lsf}). Before, 557 planet candidates had looked like close pairs below 40\mas. With the new terms and the final fit (below) 333 remained.

\paragraph{Flux ratios between grid points.}
The first program for faint stars interpolated $\chi^2$ between tabulated flux ratios with a function that jumped halfway between them. A quarter of the fits stopped at such a jump. Our injections had missed this, because we had drawn the flux ratios close to the grid. Astra
found it in a review of the code. The final fit now uses the windows themselves, and the injected values are continuous.

\paragraph{The charge of injected pairs.}
In a first test of the planet candidates with $G<13$ we recovered only a quarter of the pairs at 20--30\mas. We had raised the charge of the window with the added light, so the fit expected a broader core and absorbed the companion. The image of the host was taken at its
own charge, which the test now keeps.

\subsection{The first version of this paper}
\label{app:v1}

The first version of the catalogue and of this paper (arXiv:2612.32202v1, Zenodo record 25374000) used a simpler LSF, which we call v1. This version uses v2.
The images, targets, pair model, noise model and detection statistic are the same.

\paragraph{What is new.}
\begin{itemize}
\item The LSF depends on the charge in the window, on time for each telescope, and on colour for each CCD (Sect.~\ref{sec:lsf}).
\item We leave out single saturated or mixed-gate windows, where v1 excluded the whole star (Appendix~\ref{app:windows}).
\item Low-RUWE stars join the nulls beyond 60\mas, and confirmed third stars leave them (Sect.~\ref{sec:nulls}).
\item Very red stars and long-period variables are no longer excluded. We do not judge stars brighter than $G=5.6$.
\item The errors of close and faint companions are larger (Sect.~\ref{sec:errors}).
\item New are the fits of stars fainter than $G=13$, the test of the DR4 planet candidates and the orbits of the pairs among them (Sect.~\ref{sec:planets}).
\end{itemize}

\paragraph{What v1 was.}
Version 1 had two separate libraries, one from 54 stars with $7.5<G<11$ for targets brighter than $G=11$ and one from 64 stars with
$11<G<13$ for the others. All came from the two fields around A~1223 and A~2700. Each library had the base profiles of Sect.~\ref{sec:lsf} and three corrections common to
all CCDs and both telescopes: one per gate, one for each of four time intervals (divided at 2016.0, 2017.3 and 2018.6), and one linear in colour that
stopped 0.2\,mag beyond the colours of the templates, at $G_\mathrm{BP}-G_\mathrm{RP}\approx1.7$.

\paragraph{How we found its errors.}
We compared the stacked residuals of single stars with the DR4 residual images (Appendix~\ref{app:dpac}). Those of v1 were 1.6 times as large as those of
DPAC within 150\mas{} and four times at 150--400\mas. For stars redder than $G_\mathrm{BP}-G_\mathrm{RP}=4$ they reached five times those of DPAC.
Most of the excess repeated in every visit of a star and differed between stars. A single
pattern, a core too broad or too narrow, made up 94\,\% of these differences. It followed the brightness of the star, with a jump at $G=11$ where the
libraries met.

\paragraph{What was missing.}
The width of the core depends on the charge (Sect.~\ref{sec:lsf}). Each v1 library was right only for the average charge of its templates. At first the sign seemed to contradict this: within one star and gate, windows with more
flux are sharper, because a sharp image loses less light at the edges of the window. Only the charge expected from the mean brightness gave a consistent
picture. The second error was in time. The v1 correction averaged over the two telescopes, whose drifts largely cancel. The third was the same mistake in colour. We found it last, in fits of stars
fainter than $G=13$: extending the colours alone, with one correction for all CCDs, had left a quarter of the very red single stars looking like close pairs.

\paragraph{What did not help.}
The LSF also depends on the across-scan position on the CCD, which the PSF of DPAC takes into account. Including it lowered the residuals of single windows by 8\,\%, but the position changes from transit to transit and averages out over a star. In 1560 injections it changed the
recovered fraction by $0.1\pm0.7$\,\%, after a gain of 1.6\,\% in the first half had looked promising. The same holds for a drift in time of each CCD. When we fitted the red stars together with the others, their larger residuals spoiled the profiles
of the normal ones, as long as they shared one correction for all CCDs. Smaller values of $A$ and $B$, or weights taken from the measured LSF error at each level of the profile, detected no more injected pairs.
 A single library for all magnitudes recovered as many injected pairs as two but described the brightest stars less well.

\paragraph{What changed.}
Table~\ref{tab:v1v2} compares the two versions on stars and pairs that neither LSF was derived from. A single star with $G=11$--11.6 typically looked like a pair
of similar stars 16--18\mas{} apart in v1, as did red stars, whose apparent separation grew with colour to 49\mas{} beyond $G_\mathrm{BP}-G_\mathrm{RP}=5$. The detection rule absorbed these errors, because it was calibrated on nulls of the same
magnitude, at the price of higher thresholds. We excluded the red ones as \emph{suspect}. The positions of well-separated pairs hardly changed.

\begin{table}
  \caption{The two versions of the LSF, on stars and pairs not used to derive them.}
  \label{tab:v1v2}
  \centering
  \begin{tabular}{lrr}
  \hline\hline
   & v1 & v2 \\
  \hline
  \multicolumn{3}{l}{\emph{Residuals, \% of the window flux per sample}} \\
  Single windows, core & 0.56 & 0.44 \\
  Single windows, wings & 0.11 & 0.09 \\
  Mean of a star, $G=10.5$--11 & 0.22 & 0.05 \\
  Mean of a star, $G=11$--11.3 & 0.21 & 0.09 \\
  Mean of a star, $G_\mathrm{BP}-G_\mathrm{RP}=3$--4 & 0.83 & 0.05 \\
  \multicolumn{3}{l}{\emph{False pairs, 1800 null stars}} \\
  Gain exceeded by 10\,\%, small orbit & 0.97 & 0.29 \\
  Gain exceeded by 10\,\%, low RUWE & 0.83 & 0.19 \\
  $f>0.2$, $\rho>20\mas$, $G=11$--11.6 & 40\,\% & 2\,\% \\
  $f>0.2$, $\rho>20\mas$, colour $>2.5$ & 98\,\% & 2\,\% \\
  \multicolumn{3}{l}{\emph{Injected pairs recovered at 3\,\% false alarms}} \\
  Normal colours & 67\,\% & 78\,\% \\
  $G_\mathrm{BP}-G_\mathrm{RP}>1.7$ & 35\,\% & 62\,\% \\
  \multicolumn{3}{l}{\emph{Median position difference [mas]}} \\
  13 visual binaries & 1.9 & 2.1 \\
  71 DR4 pairs & 0.59 & 0.53 \\
  \hline
  \end{tabular}
  \tablefoot{Both versions were fitted to the windows used for v1. The fits for false pairs have not been cut at the detection threshold. The colour is $G_\mathrm{BP}-G_\mathrm{RP}$, and all other rows are for normal colours. The error of the
  difference in the recovered fraction is 1\,\% for normal colours and 4\,\% for red stars.}
\end{table}

\paragraph{Nulls.}
Version 1 used only the stars with small orbits as nulls, third stars included. Among the low-RUWE stars the v1 rule accepted 4 of 40\,577 at $G\geq11$ and 40--250\mas, against 113 of 29\,839 stars with small orbits. This
difference led us to look for third stars. The v1 catalogue also has 59 pairs at $G<5.6$, which should not be used without a check. We first added the low-RUWE stars at all separations. In the test with held-out nulls the number of stars with small orbits accepted below 40\mas{} at $G<11$ then rose from 7 to 27,
and we kept the v1 rule below 60\mas.

\paragraph{Injection tests of v1.}
We had tested v1 with companions in six bright template stars, eight stars with $G=11$--13 and 170 in-sample nulls. Of six companions injected at 350\mas{} with $f=0.1$, the default search recovered three separations
to within 1\mas. It placed two companions near 100\mas{} and one at 285\mas. Searching out to the edge of the window recovered
all 120 test companions at 90--500\mas, and we adopted this search for faint preliminary companions.

The v1 catalogue contained 183\,277 pairs at 40--250\mas{} and 9693 closer ones, with an estimated false-discovery rate of 0.73\,\% for the former and 4.3\,\% for the latter.
Of all these, 99.2\,\% are also detected in v2, where the separation typically differs by 1.2\mas.

Version 2 adds 31\,796 detections. We had excluded 2334 of these stars from v1, mostly because of their windows or colour. The others had missed the threshold, 66\,\% of them
narrowly ($q<0.1$), and in 65\,\% the best fit of v1 already had the companion at the same separation. The better LSF did not move these companions but made them significant. Of the new companions, 69\,\% are
fainter than $f=0.05$ and farther than 40\mas. For those we trust the detection more than the position (Sect.~\ref{sec:errors}).

In proportion, the detections below 40\mas{} grew most, from 9693 to 14\,792. They are mostly stars of similar brightness, which only broaden the image. The bound on false pairs there is 3.8\,\%, no higher than in v1. But it rests on few
nulls with an $A_\mathrm{h}$ as large as that of these stars, and an error in the width of the LSF that both versions share would go unnoticed. We therefore still count them apart from the main sample.

\section{Comparison with the DPAC PSF}
\label{app:dpac}

DPAC has not released its PSF, but its residual images show how well it works. DR4 contains them for about seven million
sources that look like isolated points. In each transit the star is subtracted with the PSF of \citet{Rowell2026}, and the
residuals of all windows are drizzled into one image \citep{Harrison2026}. We stacked the residuals of our LSF on the same grid
for 448 single stars of the control sample. For each star we used an LSF derived without it.

Our LSF describes the along-scan direction only. We therefore spread the along-scan residual of each window across scan like
its light. Errors of a model across scan are included in the DR4 images but not in ours, and we centre
each window, whereas DPAC fits one position per transit. Both favour our LSF.

\begin{figure*}
  \centering
  \includegraphics[width=\textwidth]{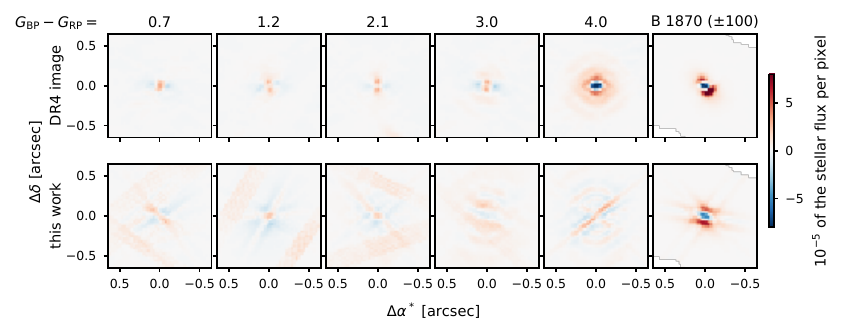}
  \caption{Residuals of typical single stars of five colours and of the pair B~1870. Top: DR4 residual images. Bottom: stacked
  along-scan residuals of our LSF. The colour scale of B~1870 runs to $\pm100$.}
  \label{fig:dpac}
\end{figure*}

\begin{table}
  \caption{Residuals of single stars.}
  \label{tab:dpac}
  \centering
  \begin{tabular}{lrcccc}
  \hline\hline
  $G_\mathrm{BP}-G_\mathrm{RP}$ & $N$ & \multicolumn{2}{c}{0--150\mas} & \multicolumn{2}{c}{150--400\mas} \\
   & & DPAC & LSF & DPAC & LSF \\
  \hline
  0.5--0.8 & 100 & 1.1 & 1.0 & 0.14 & 0.38 \\
  0.9--1.3 & 99 & 1.0 & 1.0 & 0.14 & 0.39 \\
  1.8--2.3 & 100 & 0.9 & 0.8 & 0.14 & 0.42 \\
  2.7--4 & 100 & 1.2 & 0.9 & 0.21 & 0.49 \\
  4--7 & 49 & 3.3 & 1.2 & 0.76 & 0.57 \\
  \hline
  \end{tabular}
  \tablefoot{Median over the stars of the rms in a ring around the star, in $10^{-5}$ of the stellar flux per pixel of
  30\mas. The brightest pixel of a star contains about $10^{-2}$. Photon noise is below 0.1.}
\end{table}

Within 150\mas{} our residuals equal those of DPAC for normal colours and are smaller for red stars, most of all for the reddest, for which \citet{Harrison2026} report large
residuals (Table~\ref{tab:dpac}). At 150--400\mas{} they are about three times as large, but much of this is the error of the core, which our stacking
spreads across scan into this ring. The samples beyond 150\mas{} along scan alone leave 0.20, against 0.13 for DPAC. The wings limit the search for faint companions farther out.

The DR4 image of B~1870 shows its companion at 88\mas{} in the direction we find.

\section{Tests and orbits of the planet candidates}
\label{app:candidates}

This appendix gives the details behind Sect.~\ref{sec:planets}. We call the candidates with $G_\mathrm{BP}-G_\mathrm{RP}>1.7$, $13<G<17$ and an expected maximum projected separation above 16\mas{} the red group.

\subsection{Thresholds for stars fainter than $G=13$}
\label{app:faintthr}

The injection test of Sect.~\ref{sec:valid_faint} needs a threshold on the gain. After removing 59 pairs that reproduced in both halves of the mission, we used 2810 nulls to set it by magnitude and colour.
We allowed up to 1.5\,\% of the nulls to pass in each of the two regimes of fitted $f$, below and above 0.1. In many bins so few fits landed at 40--250\mas{} that the threshold was zero.
Leaving each null out in turn, 34 of 2810 passed (1.2\,\%). The sample includes stars used to calibrate the LSF.

We drew $\rho=40$--250\mas{} and $f=0.05$--1 uniformly in their logarithms and required the fitted separation to lie in the same range. A third of the 711 stars are redder than $G_\mathrm{BP}-G_\mathrm{RP}=1.7$.
Recovery is between 96 and 99\,\% in the six magnitude and colour groups. For $f<0.1$ at 40--50\mas{} we recovered six of nine companions at $G=19$ and six of 14 among the red stars.

\subsection{The orbit test}
\label{app:candtest}

\paragraph{Sample.}
We use one orbit per source, the most significant two-body solution with a known orientation.
For $G<13$ we retrieved images only if the expected apastron separation exceeded 12\mas{},
which leaves the sample above 16\mas{} unaffected.

\paragraph{Expected size.}
We estimate the relative semi-major axis from the period, the parallax and a rough main-sequence mass relation. In solar units we take the total mass to be $1.9$ times $10^{-0.095(M_G-4.7)}$, clipping the latter factor to 0.09--1.3.
We treat stars with both $M_G>9$ and $M_G>10+2.6\,(G_\mathrm{BP}-G_\mathrm{RP})$ as candidate white dwarfs. For these we assume two stars of $0.65\,\mathrm{M}_\odot$ each and report the results separately.
We scale the DR4 orbit to this axis and take the largest separation on the sky. We cap the eccentricity at 0.95 (eight candidates).

\paragraph{Search.}
We sample 60 maximum separations from 4 to 250\mas{} and $f=0.2$, 0.4, 0.7 and 1. These flux ratios serve to detect companions and give only a rough measure of their brightness. The 18 alternatives are 11 rotations on the sky and seven shifts in phase.
They test whether the broadening follows the DR4 orbit. Since the astrometry and the image shapes come from the same observations, errors that depend on the scan could affect both.

\paragraph{Calibration.}
We assign candidate orbits to null stars and inject companions with $0.3<f<1$ on these orbits. The test recovers four of 295 below 12\mas. For separations above 80\mas{} we use the recovery rate at 45--80\mas.
The injections supply the correct orbit and expected separation, so these rates omit losses from errors in either.

\paragraph{Counts.}
Of the 6095 candidates outside the white-dwarf sequence, 702 pass all three cuts, including 603 redder than $G_\mathrm{BP}-G_\mathrm{RP}=1.7$.
The ranges in Sect.~\ref{sec:candshare} come from varying the gain cut, the allowed separation ratio and the predicted scale (by 15\,\%).
In the red group the share falls beyond 45\mas{}. The rejection of distorted images by the NSS processing may contribute \citep{Arenou2026}.

\paragraph{Consistency.}
Among 705 red candidates passing just the gain and orbit tests, the robust scatter in the logarithm of fitted to expected separation is 0.20, compared with 0.59 after shuffling the predictions.
Above 16\mas{} the flagged stars lie a median 0.32\,mag (bluer stars) and 0.13\,mag (red stars) above the low-gain candidates of the same colour.
Both offsets are smaller than the 0.75\,mag for equal pairs, as expected after selection near the main sequence. All 36 double-lined stars above 16\mas{} pass the cut on the gain.

\subsection{Improved orbits}
\label{app:candorbits}

The scaled DR4 orbit gives the semi-major axis of the relative orbit and hence the total mass, but the errors of the DR4 elements then enter the scale. For the 707 flagged stars, white dwarfs included, we therefore fit all elements and the light fraction to the images,
with the DR4 elements and their covariance as a prior. A second fit uses the images alone.

We injected 450 pairs, perturbing the DR4 elements according to their covariance.
We calibrated the fits on the 396 pairs that passed the gain cut. With the prior the semi-major
axis scatters by 7\,\% at $G<13$ and 12\,\% at $13<G<17$, compared with 14\,\% and 17\,\% for fixed elements.
We multiply the formal image errors by 2 at $G<13$ and by 4 at $13<G<16$, decreasing to 1 at $G=19$. No injected pair is fainter than $G=17$.

In 49 stars the best orbit lies further from that of DR4 than its errors suggest (prior term above 16.8). This happens in 3\,\% of the injected pairs, so about 20 cases are expected even if all DR4 orbits are right. We call these stars discrepant. None of the 39 flagged stars with double lines is among them.

In 43 stars the companion has $f<0.4$ (by $3\,\sigma$), surprisingly faint for a main-sequence
pair with so little photocentre motion. Some may be false alarms, unrelated stars or tertiaries.
We list all 43 separately and give orbits for the 37 that agree with DR4. Six of the 43 pass all
our other cuts. An example is Gaia-ASOI-08011 with $f=0.09$, $q_\mathrm{M}=0.26\pm0.03$ and a total mass of $0.80\pm0.13\,\mathrm{M}_\odot$.

This leaves 621 improved orbits. We mark 355 as well determined: errors below 15\,\% in the semi-major axis, $e<0.8$ and a mass within a factor of 3 of the assumed one. The ratio of fitted to assumed mass has 16th and 84th percentiles of 0.82 and 1.49.
For injected pairs that pass the same cuts, the ratio of fitted to true mass has a median of 1.01 (0.86--1.28).
Flux ratios come out too high by 0.05 on average even above 40\mas{}, since real images depart from the LSF, and are poorly determined below. We give mass ratios for sizes above 40\mas{} only.

For the fits without a prior we require $e<0.9$, a period shorter than the observing span and
errors below 5\,\% in period and 10\,\% in semi-major axis. Of the 135 injected pairs that pass
these cuts and agree with DR4 in the fit with a prior, 130 recover the true period to within 10\,\%.

\subsection{One orbit or two?}
\label{app:candtwo}

\paragraph{Sample.}
The 69 stars of Sect.~\ref{sec:candwrong} gain more than 5 per window with a freely moving companion at most twice as far out as expected. Only 2.4\,\% of the single stars do. None of the companions moves like a background star.
We have not examined unflagged candidates with a smaller gain. Among bluer stars at $G<13$ only three candidates exceed it.

\begin{figure}
  \centering
  \includegraphics[width=\columnwidth]{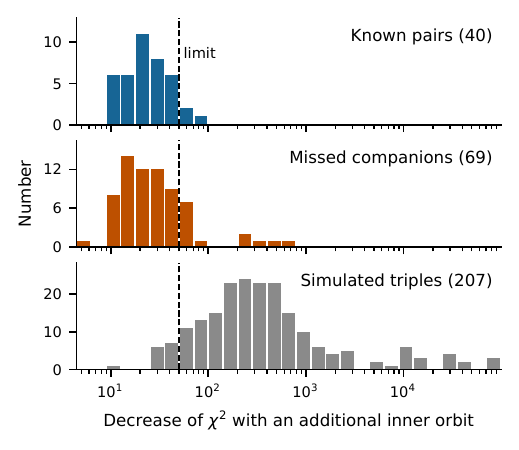}
  \caption{One orbit or two? Decrease of the scaled $\chi^2$ of images and epoch astrometry when we add an inner orbit to that of the companion in the images. Top: flagged pairs that agree with DR4. Middle: strong companions that the orbit test misses. Bottom: simulated hierarchical triples, three for each star of the middle panel.
  Below the limit of 50 (dashed) one shared orbit suffices. One of the 56 missed companions below it fails the condition on the total mass.}
  \label{fig:candidate_companions}
\end{figure}

\paragraph{Method.}
We fit one relative orbit to the images and the epoch astrometry together. It moves the photocentre in proportion to the difference of light and mass fraction (Eq.~\ref{eq:photo}), with a mass fraction between 0 and 1 and a total mass within a factor of 3 of the assumed one.
We then ask by how much an additional inner orbit improves the scaled $\chi^2$, and accept a single orbit if the improvement is below 50 (Fig.~\ref{fig:candidate_companions}).

The centroid of a partly resolved pair needs care. In the 40 control pairs below, it departs from the centre of light by $48\pm8\,\%$ of what we expect from fitting a single star with our mean LSF. We adopt this value and repeat the fits with 0 and 100\,\%.

\paragraph{Calibration.}
Of 40 flagged pairs drawn from those that agree with DR4, 37 stay below the limit. We also simulate three hierarchical triples for each of the 69 stars. The companion of the images is the outer star, and the inner orbit has the amplitude found by DR4, but the period and shape of a random candidate
and a random orientation and phase. Of these, 14 of 207 stay below the limit, all with inner periods above 3\,yr. Without the motion of the outer star, 10 of 207 do.

\paragraph{Result.}
Of the 69 stars 55 are consistent with a single orbit, or 45 and 52 with the two extreme centroid models. Corrected for the pass rates of the controls this corresponds to 59 pairs.
In 52 of the 55 the fitted period exceeds the length of the data. The periods are poorly determined and we do not list them.
The five stars that clearly require a second orbit improve by more than 200. In \gdr{} 6034241519750043136 it has a period of 0.40\,yr. In \gdr{} 5007011889437256192 and 6442237608681598080 it is close to the DR4 orbit, as expected for a triple.

\paragraph{Share of pairs.}
The completeness correction already allows for 28 missed pairs. Comparing counts in bins of
separation, at most 19 of these can overlap with the 55. Counting only the 44 stars that pass
for all three centroid models gives a share of 58\,\%, or 56\,\% with maximum overlap.

\subsection{Orbits from the images alone}
\label{app:candblind}

We search without a DR4 prior for the 49 discrepant stars and 81 unflagged ones, the 69 above
and 12 others of any colour, magnitude and expected size that meet the same condition on the gain.
We use the DR4 orbit as one starting point and random elements at 12 periods as the others.
We accept solutions that are significantly better than a constant acceleration, with $e<0.9$, $f>0.25$, errors below 15\,\% in period and semi-major axis,
and a mass within a factor of 3 of the assumed one. A solution is ambiguous if another period, more than 20\,\% away, is worse by less than 9 in the scaled $\chi^2$.

We test this search on 150 injected pairs with periods of 1--30\,yr. It accepts 57, of which four are ambiguous. The other 53 all have the true period within 20\,\%, and 81\,\% of the masses lie within 10\,\% of the true one. The scatter in period is 1.2--1.3 times the error for periods below 8\,yr.
Of the pairs with true periods of 8--30\,yr it accepts few, and none with a fitted period above 9.5\,yr. Among the double-lined stars it accepts 11 orbits, all with the DR4 period. Two of 87 single stars selected by a strong free fit pass as well and may be pairs themselves.

Among the candidates we accept 27 orbits, 16 of discrepant stars and 11 of unflagged ones. One is ambiguous:
Gaia-ASOI-01288 has a period of 5.4 or 29\,yr. We mark the unambiguous ones below 8\,yr as well determined.
Of the 103 stars without an accepted orbit, six are already listed among the faint companions
(Appendix~\ref{app:candorbits}).

\subsection{White dwarfs and black holes}
\label{app:candwd}

The three blue candidate white dwarfs have $G_\mathrm{BP}-G_\mathrm{RP}<0$ and land at the lowest flux ratio tested ($f=0.2$). The sample is too small for a population fraction.

For Gaia-ASOI-02560 we predict a maximum projected separation of 34\mas. Refining the scale and flux ratio on the individual windows gives 38.4\mas{} and $f=0.90$, consistent with equal brightness ($\Delta\chi^2=2.7$ for $f=1$).
Fitting all orbital elements to the image shapes alone gives a period of 3.12\,yr, close to the DR4 value of 3.15\,yr.

Gaia-ASOI-03036 passes the orbit test only marginally, with three rotations fitting better. The scaled DR4 orbit gives $\chi^2=36\,997$ for 5119 degrees of freedom. Freeing the orbital elements gives $\chi^2=4774$ for 5113 degrees of freedom, $f=0.90$ and a period of 7.15\,yr against 4.18\,yr in DR4.
Fitting alternate transits separately gives 7.13 and 7.31\,yr, with $f=0.91$ and 0.89. The observations span only 5.1\,yr, less than one fitted revolution, so the period remains uncertain.

Of the 126 black-hole candidates, 119 have the orientation needed to predict a maximum projected separation. Only two exceed 13\mas. For Gaia~BH26 it is 28.6\mas.
The limit on its flux ratio is formal ($\Delta\chi^2=9$) and conditional on the adopted masses, orbit and image noise model.

\section{Details of the validation}
\label{app:valid}

\subsection{Visual orbits}
\label{app:orb6}

Table~\ref{tab:calib} compares the 14 pairs with their orbits in ORB6. Of these, 13 lie outside the template fields. We chose 16 by hand from the 133
orbits of grade 3 or better with $\rho(2017.5)=50$--200\mas, primary magnitude $V_1<11.5$,
magnitude difference $\Delta m<2.5$, period $P>10$\,yr and measurements after 2018, to span a range
of separations, favouring grades 1 and 2 and periods above 25\,yr. One lacked a DR4 match and for
RST~4499BC the match was probably to component A. For three nearly equal pairs we took the
orientation (quadrant) that agreed better with the ephemeris, since the brighter star in $V$ need
not be brighter in $G$.

For HU~1320, forcing the companion to follow the published orbit increases $\chi^2$ by
68\,000. A Keplerian fit to the images still misses the published track by 18--32\mas.
As an independent check we fitted a quadratic track to the normalised Fourier amplitudes
of the AF1 profiles, allowing a separate transfer amplitude for each spatial frequency,
CCD row and field of view. At the mean epoch this gives $\rho=86.0\mas$ and
$\mathrm{PA}=77.0\degr$ in the quadrant of the ephemeris.

We also measured the absolute AL separation at $f=0.90$ in each of 103 distinct visits,
counting transits less than a second apart only once. We fitted these separations together
with the six positions from 1991--2007 in the
\href{https://www.astro.gsu.edu/wds/int4/int4_22.html}{Fourth Catalog of Interferometric Measurements of Binary Stars}
(INT4), giving equal weight to each AL separation and each sky coordinate.
With the period fixed at 64.15\,yr, the median absolute AL residual falls from
19.5 to 0.6\mas{} while the rms position difference for INT4 remains 10.4\mas.

For the other 13 pairs the rms difference in
position angle is 1.1\degr. HU~445AB passes periastron during the observations and still agrees to
6\mas.
For 11 of the 14 pairs the fitted magnitude difference agrees with
the catalogued $|\Delta V|$ to 0.2\,mag, about the accuracy of speckle magnitudes. Nine of the 14
would fail our multi-peak cut.

Of the 15 red binaries nine have periods of 5.9--20\,yr. In six of these the published orbit fits
the images better than our track. A Keplerian fit follows most of them (Appendix~\ref{app:kepler}).

\begin{table*}
  \caption{Comparison of the 14 visual binaries with their ORB6 ephemerides at the
  mean epoch of observation $t_\mathrm{ref}$.}
  \label{tab:calib}
  \centering
  \begin{tabular}{lccccccccccccc}
  \hline\hline
  Pair & $G$ & $P$ & $\Delta V$ & $N_\mathrm{tr}$ & $f$ & $t_\mathrm{ref}$ & model & gain & $\rho$ & $\rho_\mathrm{ORB6}$ & $\Delta\rho/\rho$ & $\Delta$PA & $|\Delta\mathrm{pos}|$ \\
       & mag & yr & mag & & & yr & & & mas & mas & & deg & mas \\
  \hline
  A 2244AB  & 7.8 & 44.8 & $+0.22$ & 67 & 0.83 & 2017.1 & q & 3.35 & 69.3 & 69.6 & $0.00$ & $+0.8$ & 1.0 \\
  A 730     & 6.4 & 90.4 & $+0.69$ & 78 & 0.52 & 2017.4 & q & 0.53 & 65.8 & 71.8 & $-0.08$ & $-3.2$ & 7.1 \\
  B 1870    & 8.3 & 111.3 & $+0.20$ & 59 & 0.63 & 2017.4 & l & 0.04 & 88.4 & 88.3 & $0.00$ & $-0.3$ & 0.5 \\
  HU 1320   & 7.6 & 64.2 & $-0.11$ & 105 & 0.90 & 2017.5 & q & 7.18 & 86.9 & 106.4 & $-0.18$ & $+10.2$ & 25.9 \\
  FIN 348   & 6.0 & 41.7 & $+0.37$ & 122 & 0.70 & 2017.5 & q & 0.87 & 119.8 & 119.7 & $0.00$ & $+0.1$ & 0.2 \\
  HU 445AB  & 8.6 & 83.2 & $-0.87$ & 27 & 0.57 & 2017.7 & q & 122.26 & 120.2 & 124.7 & $-0.04$ & $+1.9$ & 6.1 \\
  A 2700    & 9.4 & 30.1 & $+0.14$ & 32 & 0.96 & 2016.6 & q & 10.34 & 133.1 & 130.1 & $+0.02$ & $-0.4$ & 3.1 \\
  A 883AB   & 7.5 & 81.3 & $+0.84$ & 52 & 0.45 & 2017.5 & q & 0.50 & 132.4 & 136.2 & $-0.03$ & $-0.7$ & 4.2 \\
  HU 1335   & 8.1 & 43.8 & $+1.21$ & 89 & 0.62 & 2017.1 & q & 26.60 & 157.1 & 154.4 & $+0.02$ & $0.0$ & 2.7 \\
  BU 367AB  & 8.2 & 104.0 & $+0.69$ & 117 & 0.57 & 2017.5 & l & 0.05 & 162.7 & 163.1 & $0.00$ & $+0.7$ & 2.1 \\
  A 431AB   & 8.0 & 53.3 & $+0.11$ & 44 & 0.88 & 2017.2 & l & 0.09 & 164.4 & 167.1 & $-0.02$ & $-0.7$ & 3.3 \\
  A 570AB   & 6.3 & 29.9 & $+0.47$ & 124 & 0.72 & 2018.2 & q & 11.23 & 170.6 & 171.0 & $0.00$ & $0.0$ & 0.4 \\
  HDS2445   & 8.3 & 44.4 & $+1.39$ & 136 & 0.33 & 2018.1 & q & 1.00 & 180.5 & 179.4 & $+0.01$ & $-0.4$ & 1.6 \\
  A 1789    & 9.1 & 143.4 & $+0.25$ & 51 & 0.94 & 2017.3 & l & 0.02 & 191.8 & 193.1 & $-0.01$ & $-0.1$ & 1.3 \\
  \hline
  \end{tabular}
  \tablefoot{ORB6 gives $\Delta V=V_2-V_1$. $N_\mathrm{tr}$ counts transits.
  The model is linear (l) or quadratic (q).
  Gain is the decrease in $\chi^2$ per window on adding acceleration. For HU~445AB
  the component labelled secondary is brighter in $V$ and fainter in $G$, so the
  identification of the components is uncertain.}
\end{table*}

\subsection{Pairs resolved by DR4}
\label{app:dr4pairs}

The DR4 resolved-pair list gives relative positions and motions at J2017.5
\citep{Dsilva2026}, with a median position error of 0.24\mas{} for the pairs used here. Such pairs fail our
target selection because the IPD sees both peaks, so we chose them separately. From a random tenth of the catalogue we selected 71 pairs at
160--250\mas{}, sampling in bins of $G$ and $\Delta G$ to cover a range of contrasts
at both bright and faint magnitudes. We fitted the windows of the brighter star without using the
catalogued separation or position angle, then propagated the DR4 positions to the
mean epoch of the fit.

\begin{figure*}
  \centering
  \includegraphics[width=\textwidth]{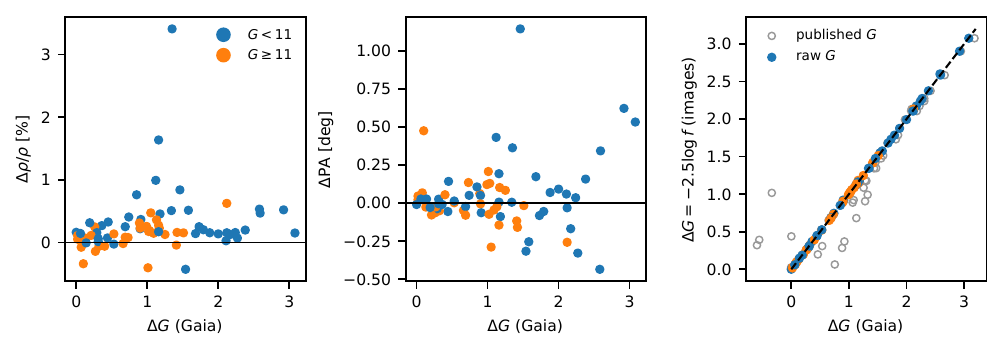}
  \caption{Comparison with 71 pairs resolved by DR4 at 160--250\mas. From left to
  right we show fractional separation error, position angle error and the magnitude
  difference inferred from the fitted flux ratio, all against the difference of the raw $G$ magnitudes. Open circles in the last panel use the published $G$, negative where it reverses the order of the two stars.
  Blue and orange denote $G<11$ and $G\geq11$, respectively.}
  \label{fig:resolved_calib}
\end{figure*}

The median position difference is 0.53\mas{}, with
robust scatters of 0.16\,\% in separation and 0.10\degr{} in position angle (Table~\ref{tab:calib_dr4}, Fig.~\ref{fig:resolved_calib}). For the
12 companions with $\Delta G\geq2$ it is 1.0\mas. The quadrant is right for all pairs, except for one with two equal stars, where it has no meaning.

\paragraph{Magnitudes.}
The published $G$ of DR4 (\texttt{phot\_g\_mean\_mag}) is a poor reference for such pairs. When the two stars are close along scan, a transit gives the light of both, and the photometry assigns it to one of them \citep{Fabricius2026,Babusiaux2026}.
In 22 of the 71 pairs at least one star is too bright by more than 0.1\,mag, and in four the wrong star is listed as the brighter one.
We therefore use \texttt{raw\_g\_mean\_mag} from the table \texttt{all\_source\_astrometry}, which leaves out transits flagged as blended. The magnitude differences then agree with our fits to 0.008\,mag rms, and to 0.024\,mag in the worst case.
The light in the images, measured without a fit, confirms these magnitudes: that of the pair agrees with the sum of the two stars with a scatter of 0.009\,mag.

We compared the two magnitudes for 26 million stars in 24 random fields, subtracting the rate of
discrepancies among isolated stars of the same magnitude. At $G<19$ we estimate that blending makes the
published $G$ too bright by more than 0.1\,mag for 0.6\,\% of stars and by more than 0.3\,mag
for 0.35\,\%. We find no excess for stars without a neighbour within 1.5\arcsec.
Among pairs of similar stars below 0.3\arcsec{}, however, it is the rule for $G>13$ (Table~\ref{tab:blended_g}). There it is mostly the fainter star that is wrong. In the epoch photometry of 36 such pairs, about half of its clean measurements were left out of the mean, but hardly any of the blended ones.
At $G>13$ even the raw magnitude of the fainter star can be too bright by 0.1--0.2\,mag.

\begin{table}
  \caption{Comparison with 71 DR4 pairs at 160--250\mas.}
  \label{tab:calib_dr4}
  \setlength{\tabcolsep}{3.5pt}
  \centering
  \begin{tabular}{lrcccc}
  \hline\hline
  & $N$ & $|\Delta\mathrm{pos}|$ & $\Delta\rho/\rho$ & $\Delta\mathrm{PA}$ & $\Delta(\Delta G)$ \\
  &     & mas & med (rob.) [\%] & rob. [\degr] & rms [mag] \\
  \hline
  $\Delta G < 1$   & 34 & 0.32 & $+0.11$ (0.18) & 0.06 & 0.007 \\
  $\Delta G = 1$--2 & 25 & 0.73 & $+0.20$ (0.11) & 0.18 & 0.008 \\
  $\Delta G \ge 2$ & 12 & 1.03 & $+0.16$ (0.09) & 0.38 & 0.010 \\
  \hline
  $G < 11$          & 40 & 0.70 & $+0.20$ (0.19) & 0.11 & 0.008 \\
  $G \ge 11$        & 31 & 0.47 & $+0.13$ (0.17) & 0.09 & 0.008 \\
  \hline
  \end{tabular}
  \tablefoot{The third column gives the median position difference.
  Robust scatters are 1.4826 times the median absolute deviation. The last column
  compares the fitted magnitude differences with those of the raw $G$ magnitudes.}
\end{table}

\begin{table}
  \caption{Pairs resolved by DR4 with a wrong published $G$ [\%].}
  \label{tab:blended_g}
  \centering
  \begin{tabular}{lccc}
  \hline\hline
  Separation & $G<13$ & $G=13$--17 & $G=17$--19 \\
  \hline
  160--200\mas  & $57\pm11$ & $82\pm3$ & $66\pm3$ \\
  200--250\mas  & $28\pm4$ & $75\pm2$ & $69\pm2$ \\
  250--300\mas  & $16\pm5$ & $56\pm1$ & $55\pm2$ \\
  300--400\mas  & $6\pm2$ & $33\pm1$ & $31\pm1$ \\
  400--500\mas  & $3\pm1$ & $9\pm1$ & $9\pm1$ \\
  500--1000\mas & $1\pm1$ & $2\pm1$ & $2\pm1$ \\
  \hline
  \end{tabular}
  \tablefoot{Pairs with $\Delta G<2$ in 24 random fields, by the raw $G$ of the brighter star. Wrong means that the published $G$ is brighter than the raw one by more than 0.1\,mag for the brighter star or 0.3\,mag for the fainter one.
  The errors come from the scatter between the fields.}
\end{table}

\subsection{Speckle interferometry at SOAR}
\label{app:soar}

Following \citet{Ziegler2026}, we took the measurement of each pair closest
to J2017.5. We matched primaries to our fitted targets within 2\arcsec{}
of the Hipparcos position \citep{vanLeeuwen2007} propagated to J2017.5,
requiring $G-H_\mathrm{p}<2.5$\,mag. Without Hipparcos astrometry we
matched at J2000, using the \gaia{} proper motion where available.
We kept the closest SOAR companion in the range 40--250\mas{} per target,
irrespective of the fitted position. Of 535 matched targets, 468 enter the main
sample, most of them with a speckle separation below 150\mas. This fraction
depends on the selection of both surveys. A second selection, with SOAR companions below
40\mas, tests the detections near the floor (Sect.~\ref{sec:close}).

We propagated each fitted relative position to the SOAR epoch with the
adopted linear or quadratic model. Since speckle interferometry can leave
the quadrant ambiguous, we took the smaller distance to the measured
position or its reflection through the primary. For the errors of the speckle positions we use successive measurements of the same pair within three months. Along the separation they scatter by 2\mas{} for equal stars, by 4\mas{} at 60--100\mas{} for a contrast of 2\,mag,
and by 8\mas{} for such pairs below 60\mas. In the triple WSI~54, with a SOAR companion below 40\mas, we fitted the wider companion.

\subsection{False alarms}
\label{app:bound}

In each of five folds we omitted one fifth of the nulls of both kinds from
the null counts in Eq.~(\ref{eq:qvalue}). They remained in the target counts.
The test therefore measures the effect of withholding the null labels only.
Table~\ref{tab:thr} gives the resulting rates for different cuts, without the upper separation limit and before matching the distribution of IPD
amplitudes to that of the targets. The bright library has too few nulls to constrain
the rate at the strictest cuts. Figure~\ref{fig:thresholds}
shows where the rule accepts pairs.

\begin{table}
  \caption{Detections and all-null FDR against the cut on $q$.}
  \label{tab:thr}
  \centering
  \begin{tabular}{lrrrr}
  \hline\hline
   & \multicolumn{2}{c}{$G < 11$} & \multicolumn{2}{c}{$G \ge 11$} \\
  $q$ cut & detected & FDR & detected & FDR \\
  \hline
  0.01 & 32\,264 & 0.6\,\% & 171\,838 & 0.4\,\% \\
  0.02 & 33\,534 & 1.3\,\% & 186\,452 & 0.7\,\% \\
  0.03 & 34\,661 & 1.8\,\% & 194\,736 & 1.0\,\% \\
  0.04 & 35\,611 & 2.3\,\% & 200\,729 & 1.3\,\% \\
  0.05 & 36\,304 & 2.7\,\% & 205\,324 & 1.6\,\% \\
  \hline
  \end{tabular}
  \tablefoot{Counts precede the removal of other suspect fits than \emph{bad\_windows}. We scale the rates from
  five folds of held-out nulls to all targets before weighting by $A_\mathrm{h}$.}
\end{table}

\paragraph{Upper bound.}
In a bin of $T$ targets let $D$ pass the statistical and
quality cuts at any separation. Let $p$ be the probability that a null
enters the main sample and $u$ the probability that it fails the cuts.
For $N_0$ true nulls, the expected number of failures is at least $N_0 u$,
since genuine binaries can also fail. Thus an estimate of the upper
limit on the expected number of false main-sample pairs is
\begin{equation}
  \widehat F_\mathrm{max} = \sum_\mathrm{bins} (T-D)\,\frac{k}{m},
\end{equation}
where $k$ held-out nulls enter the main sample and $m$ fail the cuts,
so $k/m$ estimates $p/u$.

The sum is 0.35\,\% of the main sample, with a counting uncertainty of 0.35--0.43\,\% (68\,\%). This is a sample estimate
of a population bound, not a confidence limit. The bins of $A_\mathrm{h}$ are divided at 1.2, 1.5, 2, 3 and 5 times
the selection threshold. For the counting uncertainty
we draw the probability behind each $k/m$ from
$\mathrm{Beta}(k+1/2,m+1/2)$, a Jeffreys prior, holding the detection
maps and target counts fixed.

\subsection{Tests of the nulls}
\label{app:nulls}

\paragraph{Do the nulls represent the targets?}
We compared 900 stars with small orbits with 900 low-RUWE stars of the same magnitudes, half of them with $A_\mathrm{h}$ above the 90th percentile. For normal colours one star
in ten has a gain above 0.28 per window among the stars with orbits, above 0.18 among those with a low RUWE, and above 0.27 among the latter with a high $A_\mathrm{h}$.
None of the low-RUWE stars resembles a pair at 40--250\mas{} with a gain above 3, and two of the others do.

\paragraph{Third stars.}
We took the 139 stars with small orbits that passed the cuts at 40--250\mas{} when all of them served as nulls, and repeated their fits with another version of the
LSF (Appendix~\ref{app:v1}) and in the two halves of the mission. The companion stayed in place for 65\,\% of them. It did so for 74\,\% of ordinary detections with the same $G$, $\rho$, $f$ and gain, but for only
5\,\% of the low-RUWE stars with the most similar fits. About 87\,\% (at least 73\,\% at 95\,\% confidence) are thus real.
Below 40\mas{} and at $G<11$ the opposite holds: one companion in seven stayed.

\paragraph{Additional detections.}
We tested 148 of the pairs beyond 60\mas{} that only the combined nulls admit in the same way.
The companion stayed for 53\,\%, against 40\,\% for synthetic companions of the same kind in low-RUWE stars and 4\,\% for the low-RUWE stars themselves. Between 40 and 60\mas{} only about 70\,\% would be real,
and closer in the low-RUWE stars let four times as many of the bright stars with small orbits pass, so we do not use them there.

\paragraph{The brightest stars.}
The 16 low-RUWE stars with $G<5.6$ are best fitted by pairs at 23--49\mas, with gains of 2--25 per window.
When we change the LSF, 5 of 45 detected companions stay in place at $G<5.4$ and 6 of 19 at $G=5.4$--5.6, but 41 of 58 at $G=5.6$--6.

\end{appendix}

\end{document}